\documentclass{WileyMSP-template}
\usepackage{ragged2e}
\usepackage{array}
\usepackage{siunitx}
\usepackage{tabularx}
\usepackage{cancel}
\usepackage{mathtools}
\usepackage[utf8]{inputenc}
\usepackage{epsf}
\usepackage{latexsym,amssymb,euscript}
\usepackage{widetext}
\usepackage[
  backend=biber,
  style=numeric-comp,
  sorting=none,
  maxbibnames=99,
  giveninits=true,
  doi=true,
  eprint=true,
  url=false
]{biblatex}

\usepackage{comment}
\usepackage{amsmath}
\usepackage{nicefrac}
\usepackage{slashed}
\usepackage{booktabs}
\usepackage{hyperref}
\usepackage{braket}
\usepackage{chngcntr}
\usepackage{bm}
\usepackage{bbold}
\usepackage{graphics}
\usepackage{graphicx}
\usepackage{bbold}
\usepackage{pdfpages}
\usepackage[titletoc]{appendix}
\usepackage{etoolbox}
\usepackage{titlesec}

\usepackage{microtype} 

\graphicspath{{./figures/}}
\hypersetup{
 linktocpage = true,
 urlcolor = urlblue,
 colorlinks = true,
 linkcolor = urlblue,
 anchorcolor = citegreen,
 citecolor = citegreen,
 pdfstartview = {XYZ null null 1.25} 
           }
\usepackage{pstricks}
\usepackage{color}
\usepackage{xcolor}
\definecolor{dgreen}{rgb}{0,0.325,0}
\definecolor{urlblue}{rgb}{0.2,0.4,0.7}
\definecolor{citegreen}{rgb}{0,0.4,0.2}
\definecolor{linkred}{rgb}{0.9,0.2,0.1}
\usepackage{float}
\usepackage{academicons}
\definecolor{orcidlogocol}{HTML}{A6CE39}

\newcommand{\drv}{{\rm d}}

\newcommand{\LQCD}{\Lambda_{\rm QCD}}

\newcommand{\LL}{{\rm LL/LO}}

\newcommand{\NLLp}{{\rm NLL/NLO^+}}

\newcommand{\HENLOp}{{\rm HE}\mbox{-}{\rm NLO^+}}

\newcommand{\DY}{\Delta Y}

\newcommand{\vqTTa}{\langle {\vec q}_T^{\;2} \rangle}

\newcommand{\Jpsi}{J/\psi}

\newcommand{\BCs}{B_c(^1S_0)}
\newcommand{\Bss}{B_c(^3S_1)}

\newcommand{\QXQq}{X_{Q\bar{Q}q\bar{q}}}

\newcommand{\TQQ}{T_{4Q}}
\newcommand{\TQc}{T_{4c}}

\newcommand{{\HFNRevo}}{\tt HF-NRevo}

\newcommand{{\Jethad}}{\tt JETHAD}
\newcommand{{\symJethad}}{\tt symJETHAD}
\newcommand{{\psymJethad}}{\tt (sym)JETHAD}
\newcommand{{\Hell}}{\tt HELL}
\newcommand{{\RadISH}}{\tt RadISH}
\newcommand{{\Pegasus}}{\tt QCD-PEGASUS}
\newcommand{{\HOPPET}}{\tt HOPPET}
\newcommand{{\QCDNUM}}{\tt QCDNUM}
\newcommand{{\APFEL}}{\tt APFEL}
\newcommand{{\APFELpp}}{\tt APFEL++}
\newcommand{{\APFELppp}}{\tt APFEL(++)}
\newcommand{{\EKO}}{\tt EKO}
\newcommand{{\FeynCalc}}{\tt FeynCalc}

\newcommand{{\HCFF}}{{\tt HCFF1.0}}
\newcommand{{\NRFF}}{{\tt NRFF1.0}}

\newcommand{\tarr}{
\begin{array}}
\newcommand{\earr}{\end{array}}

\newcommand{\orcidFGC}{\href{https://orcid.org/0000-0003-3299-2203}{\includegraphics[scale=0.1]{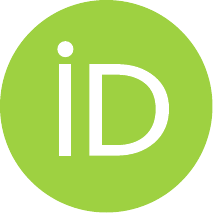}}}

\newcolumntype{M}{>{\raggedleft}S}
\newcolumntype{R}{>{\raggedleft\arraybackslash}r}

\begin{document}
\justifying

\pagestyle{fancy}
\rhead{\includegraphics[width=2.5cm]{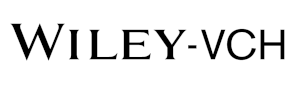}}

\title{\textbf{Multimodal Fragmentation of Hidden-Heavy Scalar \vskip 1pt Tetraquarks
with HF-NRevo}}

\maketitle


\author{Francesco Giovanni Celiberto {\orcidFGC}}




\begin{affiliations}
\setlength{\parindent}{0pt}
\hspace{0.40cm} Departamento de F\'isica y Matem\'aticas, 
Universidad de Alcal\'a (UAH), \vskip 1pt
\hspace{.40cm} E-28805 Alcal\'a de Henares, Madrid, Spain \vskip 1pt
\hspace{.40cm} Email Address: francesco.celiberto@uah.es
\end{affiliations}



\begin{abstract}

Heavy-flavor fragmentation provides a quantitative framework for investigating the production of hidden-heavy tetraquarks at large transverse momentum. 
A new generation of multimodal fragmentation functions for hidden-heavy scalar tetraquarks, denoted {\tt TQHL2.0}, is introduced within the heavy-flavor nonrelativistic evolution ({\tt HF-NRevo}) scheme. 
Two complementary microscopic production mechanisms, direct and scalar-diquark fragmentation, are embedded into a common perturbative description together with a replica-based treatment of perturbative and nonperturbative fragmentation uncertainties. 
The resulting phenomenology shows that the relative importance of the two fragmentation mechanisms depends strongly on the internal structure of the produced tetraquark, establishing a state-driven fragmentation paradigm that naturally distinguishes hidden-charm and hidden-bottom systems. 
Rapidity-differential observables remain sensitive to these microscopic formation mechanisms after perturbative evolution and convolution with proton parton distributions. {\tt TQHL2.0} provides a systematically improvable basis for precision studies of exotic-hadron production at present and future colliders, indicating that the microscopic fragmentation mechanism is itself a state-dependent property of hidden-heavy tetraquarks.

\end{abstract}



\setcounter{tocdepth}{3}

\makeatletter
\begingroup
\renewcommand{\baselinestretch}{0.9}
\small
\let\@mkboth\@gobbletwo
\tableofcontents
\endgroup
\makeatother

\section{Introduction}
\label{sec:intro}

Can precision Quantum Chromodynamics (QCD) establish a quantitative connection between the rapidly evolving spectroscopy of hidden-heavy exotic hadrons and their production at modern high-energy colliders? 
Although remarkable advances have been achieved over the past two decades, this question remains only partially answered. 
Experimental discoveries have revealed an increasingly rich spectrum of unconventional hadronic resonances, opening new perspectives on the dynamics of the strong interaction beyond the conventional quark model~\cite{Esposito:2016noz,Olsen:2017bmm,Brambilla:2019esw,Karliner:2017qhf,Lebed:2016hpi}. 

At the same time, sustained progress in perturbative QCD, factorization theorems, and all-order resummation techniques has considerably expanded the predictive power of collider phenomenology~\cite{Collins:2011zzd,Marzani:2019hun}. 
Yet, these two directions have largely evolved in parallel. 
While spectroscopy has revealed an increasingly diverse landscape of exotic hadrons, their production mechanisms remain significantly less understood. 
Bridging this gap has therefore emerged as one of the central challenges in contemporary hadron physics and a necessary step toward connecting modern exotic spectroscopy with collider phenomenology.

QCD imposes no fundamental restriction on the number of valence constituents that may combine into a color-singlet hadron. 
Beyond conventional mesons and baryons, the theory therefore naturally accommodates more intricate bound configurations, including multiquark states, hybrids, and glueballs~\cite{Gell-Mann:1964ewy,Jaffe:1976ig,Ader:1981db,Maiani:2015vwa,Kou:2005gt,Braaten:2013boa,Berwein:2015vca,Minkowski:1998mf,Mathieu:2008me,Chen:2021cjr,D0:2020tig}. 
For many years these states remained largely hypothetical. 
Today, they represent one of the most vibrant frontiers of hadron spectroscopy, driven by a continuous interplay between increasingly precise experimental measurements and rapidly evolving theoretical interpretations.

The modern era of exotic spectroscopy was inaugurated by the discovery of the hidden-heavy exotic state $X(3872)$ by the Belle Collaboration in 2003~\cite{Belle:2003nnu}, later confirmed by several experiments~\cite{CDF:2003cab,LHCb:2013kgk,CMS:2021znk}. 
This discovery is widely regarded as the beginning of the ``Second Quarkonium Revolution'', following the ``First Quarkonium Revolution’’ initiated by the observation of the $\Jpsi$ meson in 1974~\cite{SLAC-SP-017:1974ind,E598:1974sol,Bacci:1974za}. 
Since then, an expanding spectrum of unconventional resonances has been reported across different flavor sectors, considerably enriching our understanding of strong-interaction dynamics beyond the conventional quark model.
Although the internal organization of many of these states remains under active debate---ranging from compact multiquark configurations to hadronic molecules and hybrid scenarios~\cite{Chen:2016qju,Liu:2019zoy,Esposito:2020ywk,Esposito:2025hlp}---their experimental evidence has firmly established exotic hadrons as a genuine component of the hadronic spectrum.

Recent observations have further strengthened this picture. 
The discovery of the doubly charmed tetraquark $T_{cc}^+$~\cite{LHCb:2021vvq,LHCb:2021auc}, the observation of all-charm structures in the di-$\Jpsi$ spectrum~\cite{LHCb:2020bwg}, and, more recently, the spin-parity analysis of all-charm tetraquark candidates by the CMS Collaboration, favoring a compact $J^{PC}=2^{++}$ interpretation~\cite{CMS:2023owd,CMS:2025fpt,CMS:2026tiu}, collectively suggest that exotic spectroscopy is entering a new stage, progressively evolving from the discovery of isolated resonances toward the identification of entire multiquark families. 
This evolution naturally shifts the emphasis from establishing the existence of exotic hadrons to developing quantitative frameworks capable of describing their formation and production.

Among the exotic families emerging from modern spectroscopy, hidden-heavy tetraquarks occupy a particularly distinctive position. 
Their combination of a hidden heavy-quark pair with additional quark degrees of freedom places these systems at the interface between conventional heavy quarkonia and genuinely multiquark configurations. 
While heavy quarkonia are often regarded as the ``hydrogen atoms'' of QCD~\cite{Pineda:2011dg}, hidden-heavy tetraquarks naturally extend this paradigm toward more intricate multiquark systems, where additional color and flavor degrees of freedom enrich the underlying strong-interaction dynamics. 
Their intermediate character provides a unique laboratory for investigating how confinement, hadronization, and heavy-quark dynamics cooperate in the formation of complex hadronic matter.

Within this rapidly evolving landscape, hidden-heavy scalar tetraquarks have recently emerged as a particularly promising sector. 
The early years of the Second Quarkonium Revolution were largely shaped by the discovery of vector hidden-heavy states, which revealed the richness of the so-called $XYZ$ spectrum of unconventional hidden-heavy resonances and stimulated extensive experimental and theoretical activity.
More recently, the observation of scalar candidates has considerably broadened this picture. 
The non-strange $X(3860)$~\cite{Belle:2017egg}, the heavy-strange $X(3960)$~\cite{LHCb:2022aki,LHCb:2022vje}, and the theoretically expected bottom counterpart $X_b(s)$~\cite{Ebert:2007nw,Chen:2013aba,Chen:2016spr} now define a coherent set of benchmark systems spanning complementary flavor sectors. 
Collectively, these states provide an ideal laboratory for exploring hidden-heavy scalar tetraquark formation across different quark-mass regimes and competing structural scenarios.

The emergence of this coherent family naturally shifts the emphasis from the identification of individual resonances toward the quantitative description of their production mechanisms. 
Understanding how hidden-heavy scalar tetraquarks are formed in high-energy collisions has therefore become a central objective of contemporary hadron physics, providing the natural interface between the rapidly evolving field of exotic spectroscopy and precision collider phenomenology.

Despite the remarkable progress achieved in exotic spectroscopy, understanding how these states are produced in high-energy collisions remains a considerably more challenging problem.
While their masses, quantum numbers, and decay properties have been investigated extensively, the dynamical mechanisms governing their formation are still far from being fully established. 
A variety of theoretical descriptions have been proposed, ranging from color evaporation and hadron-quark duality to effective field theories, multiparton interactions, and exclusive production mechanisms~\cite{Maciula:2020wri,Berezhnoy:2011xy,Karliner:2016zzc,Becchi:2020mjz,Carvalho:2015nqf,Abreu:2023wwg,Feng:2020qee,Feng:2023ghc}. 
Nevertheless, these approaches typically address specific production environments or structural hypotheses, and a systematic description capable of connecting alternative formation mechanisms with high-transverse-momentum production observables remains an open phenomenological challenge.

The clearest illustration of this challenge is provided by the state that inaugurated the Second Quarkonium Revolution, the $X(3872)$. 
Its unexpectedly large prompt production rates at high transverse momentum, measured by the ATLAS, CMS, and LHCb Collaborations~\cite{CMS:2013fpt,ATLAS:2016kwu,LHCb:2021ten}, are difficult to reconcile with production mechanisms based exclusively on loosely bound molecular configurations. Instead, these observations strongly suggest that energetic partons produced in the underlying hard scattering play a central role in the formation of the observed hadron.
These observations naturally motivate fragmentation-based descriptions of exotic-hadron production.

Within this perspective, parton \emph{fragmentation} provides a well-established QCD description of hadron production at sufficiently large transverse momentum and can be extended to increasingly complex bound systems through hadron-specific fragmentation inputs. 
This makes it possible to investigate different hadron-formation mechanisms within a common factorized perturbative-QCD description, while preserving the specific non-perturbative dynamics associated with each hadronic system.

This viewpoint has motivated a systematic heavy-hadron fragmentation program in which heavy quarkonia and a broad spectrum of exotic hadrons are treated within the same perturbative and computational infrastructure.
A recurring element of this program is that the production of a given hadronic system need not be assigned \emph{a priori} to a unique microscopic formation mechanism.
Instead, alternative formation mechanisms can be encoded through dedicated initial-scale fragmentation inputs and subsequently evolved within the same QCD factorization setup.
In this way, the perturbative evolution is common to the different formation scenarios, while their specific non-perturbative content is retained in the corresponding initial conditions.
We refer to this organization of alternative fragmentation inputs as a \emph{multimodal} description of heavy-hadron fragmentation. 
This strategy has already enabled the construction of publicly available collinear fragmentation-function (FF) sets for heavy quarkonia, all-heavy tetraquarks, all-heavy pentaquarks, and rare triply heavy baryons~\cite{Celiberto:2025euy,Celiberto:2024mab,Celiberto:2025dfe,Celiberto:2025ziy,Celiberto:2025vra,Celiberto:2026kks,Celiberto:2025ipt,Celiberto:2026ooh,Celiberto:2025ogy,Celiberto:2026qiz}.

The present work extends this line of fragmentation studies to a state-driven description of hidden-heavy scalar tetraquarks.
The progression from the earlier {\tt TQHL1.x} releases to the present
{\tt TQHL2.0} construction is summarized in \textbf{Table~\ref{tab:TQHL_evolution}}.
The {\tt TQHL1.0} and {\tt TQHL1.0$^{+}$} studies introduced direct constituent-heavy-quark fragmentation inputs for the hidden-charm and hidden-bottom sectors, respectively, while {\tt TQHL1.1} combined these developments into a common hidden-heavy description with an improved treatment of the non-perturbative parameters.
Building upon this progression, {\tt TQHL2.0} introduces two additional ingredients: a state-driven organization around specific experimentally established or phenomenologically motivated scalar tetraquark states, and a multimodal treatment in which direct-multiquark and scalar-diquark formation mechanisms are implemented as distinct initial-scale FF inputs and evolved within the same perturbative setup.
A systematic treatment of the corresponding perturbative and non-perturbative variations is included as part of this construction.

\begin{table*}[t]
\caption{
Evolution of the {\tt TQHL} fragmentation-function developments
leading to the present {\tt TQHL2.0} construction.
All releases employ constituent-heavy-quark FFs as initial inputs.
}
\label{tab:TQHL_evolution}

\begin{tabularx}{\linewidth}{l l l X l}
\toprule
\textbf{Release} &
\textbf{Flavor sector} &
\textbf{Formation mode} &
\textbf{Main development} &
\textbf{Reference}
\\
\midrule
\addlinespace[3pt]

{\tt TQHL1.0} &
Hidden charm &
Direct &
First hidden-charm implementation &
\cite{Celiberto:2023rzw}
\\[2pt]

{\tt TQHL1.0$^+$} &
Hidden bottom &
Direct &
Extension to the hidden-bottom sector &
\cite{Celiberto:2024mrq}
\\[2pt]

{\tt TQHL1.1} &
Hidden heavy &
Direct &
Improved treatment of non-perturbative parameters &
\cite{Celiberto:2024beg}
\\[2pt]

{\tt TQHL2.0} &
Hidden heavy &
Direct $+$ scalar diquark &
State-driven multimodal inputs with uncertainties &
This work
\\

\addlinespace[3pt]
\bottomrule
\end{tabularx}

\end{table*}

This organization brings the fragmentation description into closer contact with modern exotic spectroscopy.
It permits different microscopic formation hypotheses to be compared for the same physical hadron and their distinctive features to be subsequently propagated to collider observables.

Within this state-driven approach, FFs acquire a broader role than that of predicting production rates alone. 
They provide a common quantitative language for comparing alternative microscopic formation mechanisms of the same physical state, thereby establishing a direct bridge between competing spectroscopic interpretations and experimentally measurable collider signatures.

Building upon these multimodal and state-driven  ingredients, the present work develops {\tt TQHL2.0}, a set of collinear FFs for hidden-heavy scalar tetraquarks. 
They are constructed around representative benchmark states spanning complementary hidden-heavy flavor sectors, namely the non-strange $X(3860)$, the heavy-strange $X(3960)$, and the theoretically motivated bottom counterpart $X_b(s)$. 
By constructing the fragmentation inputs for specific benchmark hadrons, the resulting description can be directly connected with modern exotic spectroscopy while retaining the flexibility required to investigate alternative microscopic formation mechanisms.

The {\tt TQHL2.0} functions are formulated within a variable-flavor-number scheme and consistently evolved through the {\HFNRevo} scheme~\cite{Celiberto:2025euy,Celiberto:2024mex}. 
Following the multimodal strategy, distinct initial-scale fragmentation configurations associated with direct and diquark-assisted formation mechanisms are embedded into a common perturbative QCD framework, where they undergo the same heavy-flavor evolution. 
This construction is complemented by a systematic assessment of both perturbative and non-perturbative uncertainties, providing a quantitatively documented baseline for future phenomenological analyses and, ultimately, for data-driven studies of hidden-heavy tetraquark production.

To explore the phenomenological implications of the proposed setup in a realistic collider environment, we investigate the production of hidden-heavy scalar tetraquarks in association with a light jet. 
Differential predictions are presented for the High-Luminosity Large Hadron Collider (HL-LHC)~\cite{Apollinari:2015wtw} and the Future Circular Collider (FCC)~\cite{FCC:2025lpp,FCC:2025uan,FCC:2025jtd} within the Hybrid High-Energy and Collinear Factorization (HyF) formalism~\cite{Celiberto:2015yba,Celiberto:2017ptm,Celiberto:2020wpk}, implemented at next-to-leading logarithmic accuracy in the {\psymJethad} computational framework~\cite{Celiberto:2020wpk,Celiberto:2022rfj}. 
Particular emphasis is placed on rapidity-dependent observables, which provide a sensitive probe of the interplay between high-energy QCD dynamics and multimodal exotic-hadron fragmentation.

The paper is organized as follows. 
Section~\ref{sec:FFs} introduces the theoretical construction of the {\tt TQHL2.0} FFs and discusses their implementation within the {\HFNRevo} evolution scheme. 
Section~\ref{sec:pheno} presents the phenomenological analysis of hidden-heavy scalar tetraquark production at the HL-LHC and FCC. 
Finally, Section~\ref{sec:conclusions} summarizes our main findings and discusses future developments of the multimodal, state-driven fragmentation strategy toward data-constrained studies of experimentally accessible exotic hadrons.



\section{State-driven fragmentation of hidden-heavy scalar tetraquarks}
\label{sec:FFs}

This section introduces the \emph{multimodal} approach underlying the {\tt TQHL2.0} FFs for hidden-heavy scalar tetraquarks.
We begin by outlining the phenomenologically relevant hidden-heavy scalar tetraquark candidates that serve as benchmark states throughout this work.
Their FFs are then constructed by reviewing the general principles of heavy-flavor fragmentation and discussing the direct and diquark initial-scale configurations adopted in the {\tt TQHL2.0} sets.
The resulting {\tt TQHL2.0} functions are presented together with their {\HFNRevo}~\cite{Celiberto:2025euy,Celiberto:2024mex} evolution and the associated perturbative and non-perturbative uncertainty estimates.
All symbolic calculations are performed with {\symJethad}, a \textsc{Mathematica}~\cite{Mathematica_V14-2} plugin of {\Jethad}~\cite{Celiberto:2020wpk,Celiberto:2022rfj}, developed for analytic calculations in hadronic structure and precision QCD.

\subsection{Hidden-heavy scalar tetraquark benchmark states}
\label{ssec:FFs-states}

The {\tt TQHL2.0} construction is designed to provide a unified fragmentation description of phenomenologically relevant hidden-heavy scalar tetraquarks. 
Rather than attempting an exhaustive coverage of the rapidly expanding scalar spectrum, the present release focuses on three representative benchmark states spanning the non-strange, heavy-strange, and bottom sectors. 
This choice provides a balanced set of case studies probing complementary flavor configurations, different heavy-quark mass regimes, and alternative microscopic formation scenarios, while remaining closely connected to current experimental knowledge and theoretical expectations.

The benchmark states considered throughout this work are summarized in \textbf{Table~\ref{tab:shortlist}}. 
Together, they define a representative subset of the hidden-heavy scalar sector suitable for investigating how the fragmentation formalism responds to changes in flavor content, threshold dynamics, and internal structure. 
The chosen set combines experimentally observed resonances with a theoretically well-motivated bottom counterpart, thereby enabling a coherent exploration of hidden-heavy scalar tetraquark fragmentation across the charm and bottom sectors.

\begin{table}[t]
\centering
\caption{Scalar ($0^{++}$) hidden-heavy-flavor tetraquark candidates considered as representative benchmark states within the multimodal \texttt{TQHL2.0} sets.
Masses are quoted as central values with uncertainties in parentheses.
Inline references indicate key experimental observations and phenomenological interpretations relevant to each state.}

\begin{tabularx}{\linewidth}{l M l c X}
\toprule
\textbf{State} & \textbf{Mass [MeV]} & \textbf{Status} & \textbf{Leading Fock} & \textbf{Comments} \\
\midrule
\addlinespace[5pt]

$X(3860)$ & 3862(44) & Candidate & $|c\bar c\, q\bar q\rangle$ &
Non-strange $0^{++}$ candidate close to the $D\bar D$ threshold~\cite{Belle:2017egg}.
Useful as a controlled test case for assessing $[u \leftrightarrow d]$ quark mixing effects
in hidden-heavy tetraquarks, with $q=u,d$. \\[2pt]

$X(3960)$ & 3960(40) & Observed & $|c\bar c\, s\bar s\rangle$ &
Observed in the $D_s^+D_s^-$ channel by LHCb~\cite{LHCb:2022aki,LHCb:2022vje}.
Its flavor structure is clean, with no $[u \leftrightarrow d]$ quark mixing.
Compatible with both compact~\cite{Agaev:2022pis} and molecular~\cite{Wang:2022jmb} interpretations. \\[2pt]

$X_b(s)$ & 10700(100) & Hypothetical & $|b\bar b\, s\bar s\rangle$ &
Bottom counterpart of $X(3960)$ with clean heavy--strange content.
Predicted in several tetraquark models~\cite{Ebert:2007nw,Chen:2013aba,Chen:2016spr}.
Additional constraints may arise from studies of $X_0(4140)$~\cite{Li:2023wxm}. \\
\addlinespace[5pt]

\bottomrule
\end{tabularx}

\label{tab:shortlist}
\end{table}

The $X(3860)$ is one of the lightest scalar hidden-charm candidates.  
Belle reported it in $[e^+ e^- \to J/\psi\, D\bar{D}]$ as a broad enhancement near threshold, with a mass of $3862 \pm 44$ MeV and quantum numbers compatible with $J^{PC}=0^{++}$~\cite{Belle:2017egg}.  
Because its light-quark content involves $q=u,d$, the state is suitable for exploring isospin effects and potential $[u \leftrightarrow d]$ mixing in four-quark wavefunctions.  
In heavy-light fragmentation, $X(3860)$ serves as a clean non-strange benchmark where threshold dynamics may compete with compact configurations.

The $X(3960)$ is a well-established heavy-strange scalar state.  
LHCb measurements in $[D_s^+ D_s^- K^+]$ and in the direct $[D_s^+ D_s^-]$ spectrum place it at $3960 \pm 40$ MeV~\cite{LHCb:2022aki,LHCb:2022vje}.  
Its unambiguous $|c\bar{c}\, s\bar{s}\rangle$ content avoids light-quark mixing and makes the state particularly well suited for heavy-strange fragmentation studies.  
Phenomenological analyses support both compact interpretations~\cite{Agaev:2022pis} and molecular mechanisms tied to $[D_s^{(*)}\bar{D}_s^{(*)}]$ thresholds~\cite{Wang:2022jmb}.  
Its stability across channels motivates its role as a reference point in the scalar sector \texttt{TQHL2.0}.

The $X_b(s)$ is the hypothetical bottom-sector analogue of $X(3960)$.  
Relativistic quark models~\cite{Ebert:2007nw}, QCD sum rules~\cite{Chen:2013aba}, and heavy-quark symmetry arguments~\cite{Chen:2016spr} suggest a compact scalar $|b\bar{b}\, s\bar{s}\rangle$ state around $10.7 \pm 0.1$ GeV.  
Although unobserved, it provides a theoretically clean extension of the heavy-strange tetraquark program, with reduced non-perturbative uncertainties relative to charm.  
Further qualitative constraints may be inferred from the better studied heavy-strange sector near 4.1 GeV~\cite{Li:2023wxm}.

A long-standing reference point in this context is the $X/Y(4140)$ puzzle.  
CDF first reported a narrow structure in $[B^+ \to J/\psi\, \phi\, K^+]$ near 4.14 GeV, labeled $Y(4140)$.  
Later analyses by CMS, D0, and LHCb showed that the 4.1--4.3 GeV region contains multiple overlapping components rather than a single resonance.  
Among them, the scalar $X_0(4140)$ with $J^{PC}=0^{++}$ is a prominent contribution~\cite{Li:2023wxm}, possibly reflecting compact $c\bar{c}\, s\bar{s}$ dynamics or threshold effects involving $[D_s^{(*)}\bar{D}_s^{(*)}]$.  
This region remains a valuable benchmark for distinguishing compact from molecular mechanisms and provides indirect guidance for the expected properties of $X_b(s)$.

The benchmark states introduced above constitute the physical foundation of the state-driven fragmentation paradigm developed in this work. 
In the following sections, their FFs are constructed within the multimodal {\tt TQHL2.0} approach, where alternative microscopic formation mechanisms are consistently implemented through distinct initial-scale fragmentation inputs and evolved according to a common perturbative QCD description.

\subsection{General fragmentation framework}
\label{ssec:FFs-intro}

Heavy-flavor fragmentation occupies an intermediate regime between perturbative and non-perturbative QCD.
Because heavy-quark masses remain well above $\Lambda_{\rm QCD}$, the lowest Fock configurations of heavy-flavored hadrons retain a perturbative imprint, allowing the construction of FFs with calculable short-distance inputs supplemented by long-distance hadronization effects.

For singly heavy hadrons, such as $D$, $B$, and $\Lambda_{c,b}$ states, fragmentation is commonly described through a two-stage mechanism~\cite{Cacciari:1996wr,Cacciari:1993mq,Helenius:2023wkn,Generet:2023vte}.
A high-energy parton first generates a heavy quark $Q$ through a short-distance process computable in perturbative QCD, defining the corresponding short-distance coefficient (SDC) for the transition $[i\to Q]$.
The first next-to-leading order (NLO) calculations of these SDCs were presented in~\cite{Mele:1990yq,Mele:1990cw}, followed by next-to-NLO extensions in~\cite{Mitov:2004du,Mitov:2006wy,Biello:2024zti}.
At larger distances, the heavy quark hadronizes into an observed bound state through non-perturbative dynamics described either by phenomenological models~\cite{Bowler:1981sb,Peterson:1982ak,Colangelo:1992kh} or effective-theory approaches~\cite{Georgi:1990um,Eichten:1989zv,Neubert:1993mb}.
A consistent zero-mass variable-flavor number-scheme (ZM-VFNS) description is then obtained through (Dokshitzer--Gribov-Lipatov--Altarelli--Parisi) DGLAP evolution, which resums the logarithmic scale dependence of the initial conditions.

The same factorized picture extends to heavy quarkonia, although the simultaneous presence of $Q$ and $\bar Q$ in the lowest Fock state introduces additional dynamical structure.
Modern descriptions are largely based on NRQCD~\cite{Caswell:1985ui,Thacker:1990bm,Bodwin:1994jh}, where production is factorized into perturbative SDCs and non-perturbative long-distance matrix elements (LDMEs)~\cite{Grinstein:1998xb,Kramer:2001hh,Lansberg:2005aw}.
Quarkonium states are represented as a hierarchy of Fock components organized through a double expansion in $\alpha_s$ and in the relative velocity $v_{\cal Q}$.

The relevance of different production mechanisms depends strongly on the transverse momentum.
At moderate transverse momentum, quarkonia can receive sizeable contributions from short-distance production of the $(Q\bar Q)$ pair, whereas at sufficiently large transverse momentum single-parton fragmentation becomes increasingly important.
The former contributes beyond the leading-power single-parton fragmentation description and can be treated within an fixed-flavor-number-scheme approach~\cite{Alekhin:2009ni,Kang:2014tta,Boer:2023zit,Celiberto:2025euy}, while the latter naturally fits within a ZM-VFNS framework driven by DGLAP evolution.

Although single-parton fragmentation can start at a higher perturbative order in $\alpha_s$ than short-distance production, it corresponds to the leading-power contribution in the large-transverse-momentum expansion and becomes increasingly important as the transverse momentum grows~\cite{Braaten:1996pv,Artoisenet:2009zwa,Kang:2014tta}.
Conversely, contributions in which the heavy constituents participating in the bound-state formation are produced directly in the hard scattering are relatively power suppressed in this regime.
The numerical transition between the two production regimes is, however, process dependent and can occur at comparatively large transverse momenta~\cite{Ma:2013yla,Ma:2014eja,Kang:2014tta}.

An analogous distinction applies to the hidden-heavy tetraquark production considered in this work.
The {\tt TQHL2.0} construction specifically describes the leading-power single-parton fragmentation component and is therefore designed for the large-transverse-momentum regime.
At lower transverse momenta, additional short-distance production mechanisms, in which multiple heavy constituents subsequently forming the tetraquark are produced directly in the hard scattering, can provide sizeable or even dominant contributions.
Such contributions lie outside the present ZM-VFNS fragmentation description.
Accordingly, our predictions should be understood as describing the single-parton fragmentation component in this kinematic regime, rather than providing a complete description of hidden-heavy tetraquark production over the entire transverse-momentum spectrum.

Initial conditions for gluon and heavy-quark fragmentation into $S$-wave vector quarkonia were first derived at leading order (LO) in~\cite{Braaten:1993rw,Braaten:1993mp} and later extended to NLO in Reference~\cite{Zheng:2019gnb}.
These results enabled the construction of the first DGLAP-evolved quarkonium FF grids, {\tt ZCW19$^+$}~\cite{Celiberto:2022dyf,Celiberto:2023fzz}, subsequently generalized to $\BCs$ and $\Bss$ mesons through the {\tt ZCFW22} release~\cite{Celiberto:2022keu,Celiberto:2024omj}.
Phenomenological studies based on {\tt ZCFW22} reproduced the observed suppression of $\BCs$ production relative to singly bottomed $B$ mesons, in agreement with LHCb measurements~\cite{LHCb:2014iah,Celiberto:2024omj}.

More recently, these ideas have been extended beyond conventional hadrons.

The double-$\Jpsi$ structures observed at the LHC~\cite{LHCb:2020bwg,ATLAS:2023bft,CMS:2023owd} have stimulated their interpretation as compact all-charm tetraquark candidates within NRQCD-based production approaches.
Within this picture, $\TQc$ formation originates from the short-distance production of two charm and two anticharm quarks, followed by non-perturbative binding into a compact multiquark state.
The first NRQCD-based initial condition for gluon fragmentation into color-singlet $S$-wave $\TQc$ states was derived in Reference~\cite{Feng:2020riv}.
Subsequent studies extended the fragmentation description to charm-quark~\cite{Bai:2024ezn} and light-quark~\cite{Bai:2024flh} channels.
Complementary studies of compact all-charm tetraquark production at the LHC have also been developed within perturbative-QCD approaches matched to non-perturbative multiquark wave functions~\cite{Belov:2024qyi}.
More recently, the theoretical description has been pushed to NLO QCD accuracy in electromagnetic production and decay~\cite{Liu:2025mxv}, in hadronic production including gluon-radiation effects~\cite{Wang:2025hex}, and in hadronic decays~\cite{Wang:2026asl}.

Building on these developments, the first ZM-VFNS FF family for hidden-heavy scalar tetraquarks, {\tt TQHL1.0}, was introduced in Reference~\cite{Celiberto:2023rzw} (see Reference~\cite{Celiberto:2024mrq} for a review).
Subsequent releases, including {\tt TQ4Q1.1} and {\tt TQHL1.1}~\cite{Celiberto:2024beg}, incorporated NRQCD-inspired inputs for the $[Q\to\TQc]$ channel~\cite{Bai:2024ezn}, improved treatments of doubly heavy systems, and bottomoniumlike tetraquarks.
These FFs have since been employed in studies of all-heavy tetraquark production~\cite{Celiberto:2025ziy,Celiberto:2025dfe,Celiberto:2026zed}, indirect searches through electroweak and Higgs decays~\cite{Ma:2025ryo}, forward-rapidity analyses sensitive to intrinsic charm~\cite{Celiberto:2025vra}, and dedicated investigations of gluon-induced mechanisms~\cite{Nakhaei:2025zty}.

The program has recently expanded through the {\tt NRFF1.0} framework~\cite{Celiberto:2025euy}, which provides a systematic determination of pseudoscalar-quarkonium FFs based on consistent NRQCD inputs, and through {\tt TQ4Q2.0}, which extends the description of all-heavy tetraquark fragmentation by including additional production channels and a refined treatment of theoretical uncertainties~\cite{Celiberto:2026kks}.
Within the same effort, dedicated FF sets for all-charm pentaquarks and rare $\Omega$ baryons have also been developed~\cite{Celiberto:2025ipt,Celiberto:2026rdk,Celiberto:2025ogy,Celiberto:2026qiz}.

\subsection{Initial-scale fragmentation inputs: Direct and diquark modes}
\label{ssec:FFs-Q-comp}

The multimodal fragmentation picture implemented in {\tt TQHL2.0} is realized through two complementary mechanisms describing the non-perturbative formation of hidden-heavy scalar tetraquarks at the fragmentation scale. Rather than relying on a single production mechanism for all physical states, the setup incorporates both a direct multiquark transition and a sequential scalar-diquark process, allowing the fragmentation dynamics to be selected according to the current structural interpretation of the individual tetraquark under investigation. 
This state-driven approach extends the flexibility of previous hidden-heavy fragmentation studies while preserving a common perturbative framework.

\begin{figure*}[!t]
\centering
\includegraphics[width=0.475\textwidth]{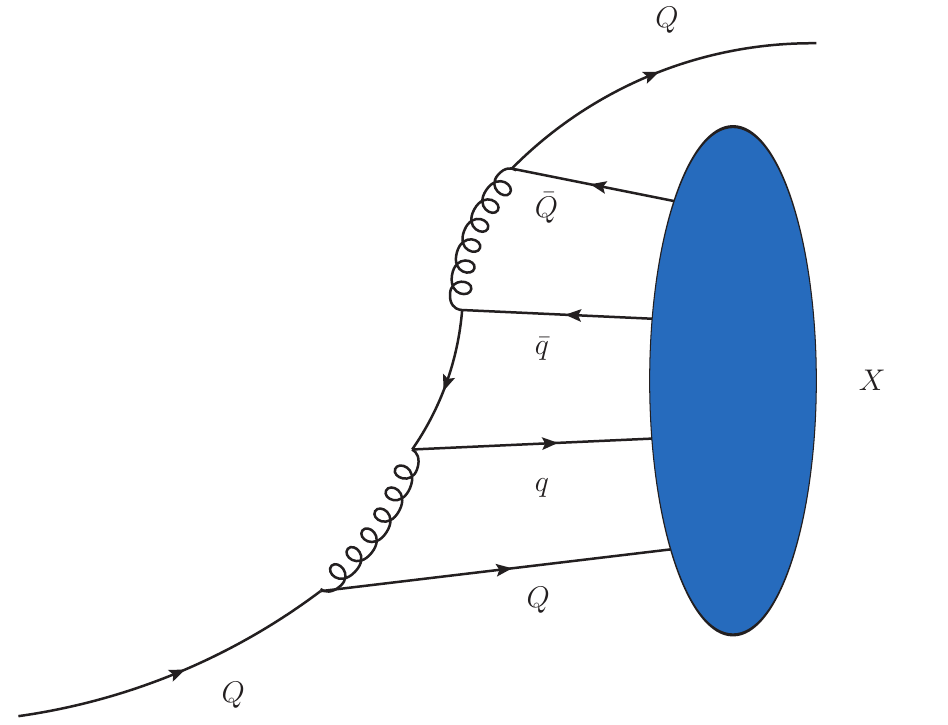}
\hspace{0.00cm}
\includegraphics[width=0.475\textwidth]{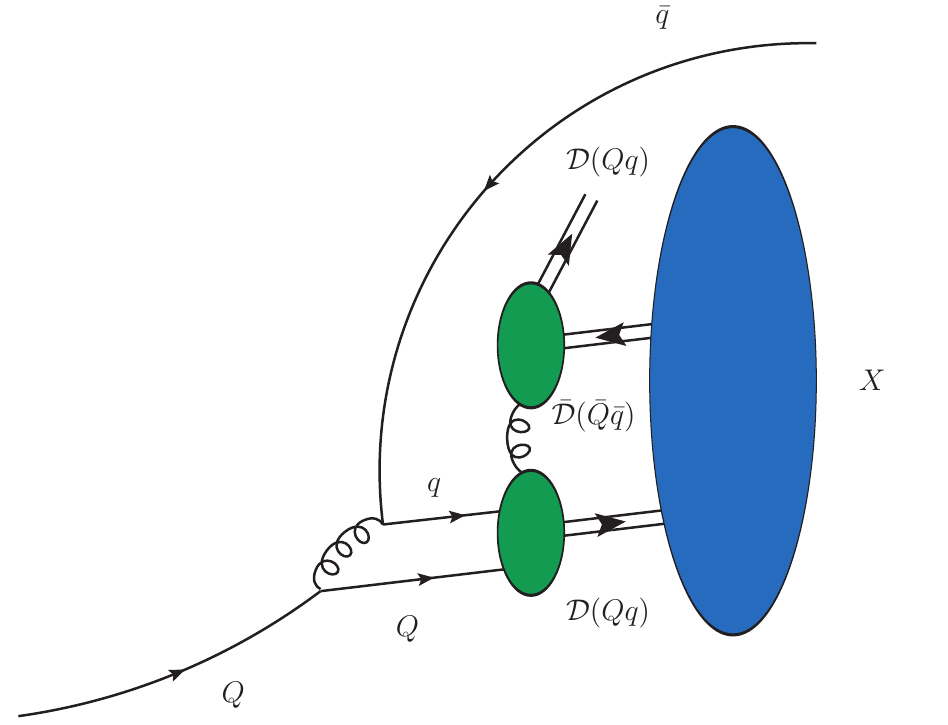}

\caption{Representative LO fragmentation diagrams for the production of a hidden-heavy scalar tetraquark $X$ from a constituent heavy quark $Q$ in the direct-multiquark (left) and scalar-diquark (right) modes.
The blue blob represents the non-perturbative hadronization component entering the corresponding FF.
In the scalar-diquark configuration, the green blobs denote effective non-perturbative diquark building blocks participating in the sequential formation of the tetraquark state, while the double fermion lines indicate the associated compact diquark and antidiquark configurations.
Feynman diagrams were generated with {\tt JaxoDraw 2.0}~\cite{Binosi:2008ig}.}
\label{fig:XQq_FF_Q}
\end{figure*}

The two production modes are schematically illustrated in \textbf{Figure~\ref{fig:XQq_FF_Q}}. 
In the direct mechanism (left diagram), the constituent heavy quark fragments into the physical tetraquark through the perturbative production of its constituent partons followed by their non-perturbative recombination into a color-singlet bound state. 
Conversely, the scalar-diquark mechanism (right diagram) proceeds through the formation of an intermediate compact diquark configuration, whose subsequent hadronization into the physical tetraquark is described as a sequential fragmentation process. 
Although both mechanisms share the same perturbative factorization framework, they encode different assumptions on the dominant long-distance dynamics governing tetraquark formation.

The corresponding initial-scale FFs are summarized below, while their complete analytical expressions and the associated non-perturbative parameterizations are collected in the Appendix~\ref{app:analytic_FFs}.

\begin{figure*}[!t]
\centering
\includegraphics[width=0.475\textwidth]{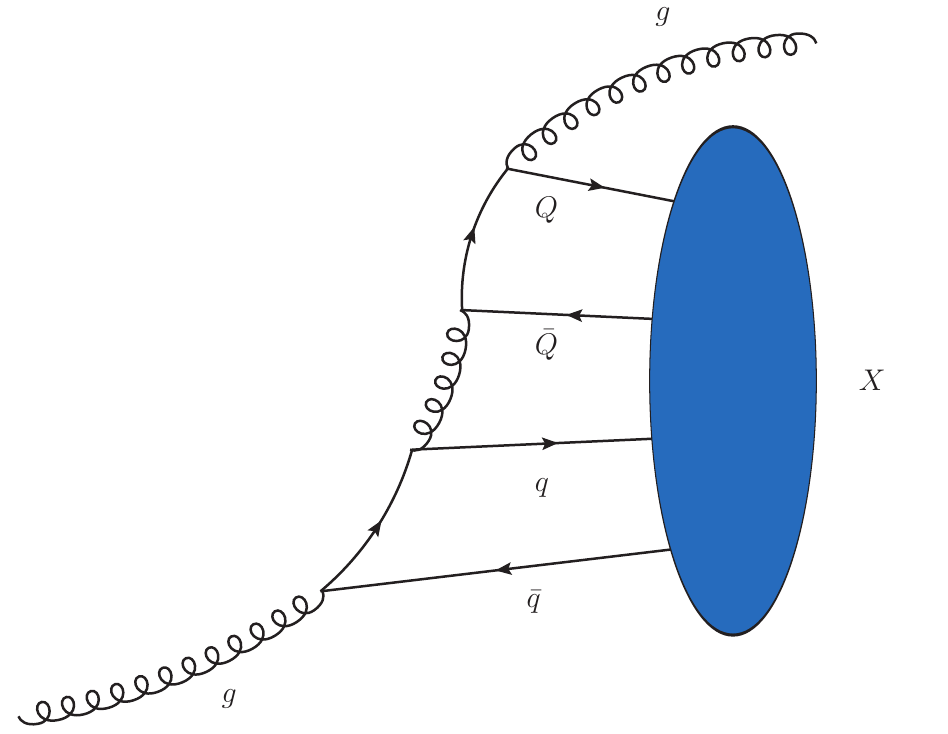}
\hspace{0.00cm}
\includegraphics[width=0.475\textwidth]{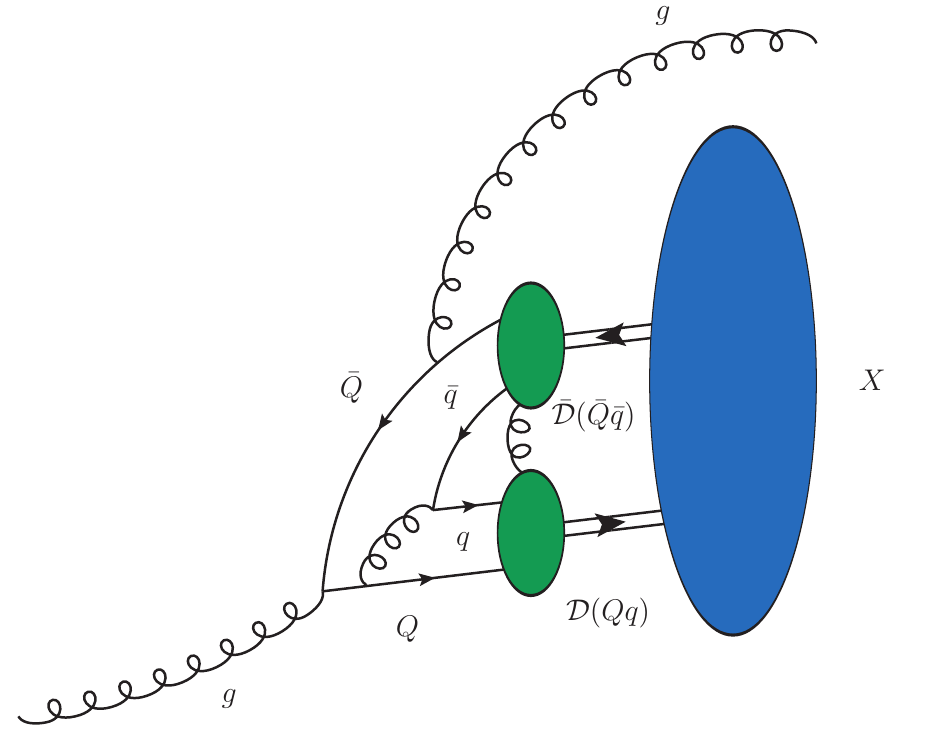}

\caption{
Representative LO fragmentation diagrams for the production of a hidden-heavy scalar tetraquark $X$ from a gluon in the direct-multiquark (left) and scalar-diquark (right) modes.
In the {\tt TQHL2.0} implementation, the gluon FF is not independently modeled at the starting scale, but is perturbatively generated through evolution; the diagrams shown here therefore provide a schematic representation of the corresponding lowest-order gluon-initiated fragmentation topologies.
The blue blob represents the non-perturbative hadronization component entering the corresponding FF.
In the scalar-diquark configuration, the green blobs denote effective non-perturbative diquark building blocks participating in the sequential formation of the tetraquark state, while the double fermion lines indicate the associated compact diquark and antidiquark configurations.
Feynman diagrams were generated with {\tt JaxoDraw 2.0}~\cite{Binosi:2008ig}.
}
\label{fig:XQq_FF_g}
\end{figure*}

\medskip
\noindent\textbf{Direct mode.}
The direct-fragmentation component of the {\tt TQHL2.0} functions follows the theoretical construction originally proposed in Reference~\cite{Nejad:2021mmp} for constituent heavy-quark fragmentation into hidden-heavy tetraquarks. 
The same formalism was subsequently employed in the {\tt TQHL1.0} case~\cite{Celiberto:2023rzw,Celiberto:2024mrq}, where the first FFs for hidden-heavy tetraquark states were constructed.
In the present work, it is consistently extended to the multimodal {\tt TQHL2.0} construction as one of the two complementary initial-scale fragmentation mechanisms entering the state-driven description of hidden-heavy scalar tetraquarks.

The theoretical construction is based on the Suzuki fragmentation formalism~\cite{Suzuki:1977km,Suzuki:1985up,Amiri:1986zv}, originally developed to describe spin-dependent heavy-flavor fragmentation while preserving the explicit dependence on the intrinsic transverse momentum of the constituent partons. The corresponding collinear limit is recovered by neglecting the relative motion of the constituent quarks inside the bound state~\cite{Lepage:1980fj,Brodsky:1985cr,Amiri:1986zv}. 
Within this framework, the perturbative production amplitude is convoluted with an effective bound-state wave function describing the non-perturbative formation of the physical tetraquark, thereby providing a factorized description of short- and long-distance dynamics. 
This mechanism naturally extends the Suzuki formalism from conventional heavy hadrons to hidden-heavy multiquark systems.

Assuming charge-conjugation symmetry between heavy-quark and heavy-antiquark fragmentation, the corresponding initial-scale FF is given by
\begin{equation}
 \label{XQq_FF_initial-scale_Q_drt}
D_{Q,\,{\rm [direct]}}^{X}(z,\mu_{F,0}^{(Q)}) \,=\,
{\mathcal N^{(Q)}_{\rm [direct]}}
\frac{(1-z)^5}
{\left[\Xi^{(Q)}_{\rm [direct]}(z)\right]^2}
\sum_{l=0}^{3}
z^{2(l+2)}
\rho^{(Q)}_{l,\,{\rm [direct]}}(z)
\left(\frac{\vqTTa}{m_Q^2}\right)^{\!\!l} \;.
\end{equation}
Here, $Q=c,b$ denotes the fragmenting heavy quark, while $\mu_{F,0}^{(Q)}$ is the corresponding initial fragmentation scale. 
Within the Suzuki fragmentation formalism, the average transverse-momentum parameter $\vqTTa$ governs the intrinsic transverse-momentum profile entering the fragmentation non-perturbative wave-function (F-NPWF) component. 
Throughout the present analysis, we adopt the central value $\vqTTa_{\QXQq}=4~{\rm GeV}^2$, while its variations are employed to assess the impact of F-NPWF uncertainties (see Section~\ref{ssec:FFs-TQHL20}).

Although larger than the typical hadronic scale, this value should be interpreted as an effective phenomenological parameter rather than as a genuinely soft non-perturbative scale. In hidden-heavy tetraquarks, the simultaneous presence of both heavy and light constituents prevents the intrinsic momentum distribution from being characterized by a single soft scale directly associated with $\Lambda_{\rm QCD}$. 
Instead, $\vqTTa$ effectively parametrizes the intrinsic momentum spread entering the F-NPWF component and should not be interpreted as a direct measure of low-scale non-perturbative dynamics.

The explicit expressions of the normalization factor, the auxiliary functions, and the coefficient functions $\rho^{(Q)}_{l,\,{\rm [direct]}}(z)$ entering Equation~\eqref{XQq_FF_initial-scale_Q_drt}, together with the phenomenological treatment of the F-NPWF parameter $\vqTTa$, are presented in Appendix~\ref{app:direct-FF} and~\ref{app:hadronic-parameters}.

\medskip
\noindent\textbf{Diquark mode.}
The second initial-scale fragmentation mechanism implemented in {\tt TQHL2.0} is based on the scalar-diquark picture, in which a correlated heavy-quark pair is treated as an effective colored constituent of the tetraquark configuration~\cite{Gell-Mann:1964ewy}. 
This approach provides an alternative description of tetraquark formation and has been widely used in hadron spectroscopy and heavy-flavor phenomenology~\cite{Maiani:2004vq,Jaffe:2003sg,Guo:2013xga}, as well as in phenomenological studies of exotic multiquark systems~\cite{Faustov:2020qfm,Maiani:2015vwa}. 
Throughout the present work, we restrict the analysis to scalar diquarks, consistent with the assumed $J^{PC}=0^{++}$ quantum numbers of the hidden-heavy scalar tetraquarks considered here.

Extending the Suzuki fragmentation formalism~\cite{Suzuki:1977km} to the scalar-diquark picture, the leading fragmentation configuration is described as a compact diquark–antidiquark system.
At LO, heavy-quark fragmentation proceeds through the perturbative transition
\begin{equation}
\label{eq:splitting_sdq}
[Q \,\to\, | {\cal D}(Qq) \, \bar{\cal D}(\bar{Q}\bar{q}) \rangle \,+\, {\cal D}(Qq) \,+\, \bar{q}] \;,
\end{equation}
schematically illustrated in the right diagram of Figure~\ref{fig:XQq_FF_Q}. 
Within QCD, two quarks can combine into either a color-antitriplet or a color-sextet configuration, $3_c \otimes 3_c = \bar{3}_c \oplus 6_c$\,.

Since the one-gluon-exchange interaction is attractive in the color-antitriplet channel~\cite{Gell-Mann:1964ewy,Jaffe:1976ig,Maiani:2004vq}, the constituent heavy diquark is assumed to transform as a $\bar{3}_c$ state, while the corresponding antidiquark belongs to the conjugate triplet representation. 
Their combination, $\bar{3}_c \otimes 3_c = 1_c \oplus 8_c$\,,
naturally contains the color-singlet component identified with the physical tetraquark state.

Within this picture, fragmentation is described as a sequential mechanism, in which a perturbatively produced compact diquark subsequently undergoes non-perturbative hadronization into the physical tetraquark through the formation of a diquark–antidiquark bound state. 
To model the corresponding initial-scale FF, we adopt the scalar-diquark construction proposed in Reference~\cite{MoosaviNejad:2025leh}. 
As in the direct-fragmentation case, the relative motion of the tetraquark constituents is neglected within the collinear approximation, so that the non-perturbative bound-state dynamics is entirely encoded in the wave function at the origin. 
Under the assumption of charge-conjugation symmetry between heavy-quark and heavy-antiquark fragmentation, the leading-power initial-scale FF is given by
\begin{equation}
\label{XQq_FF_initial-scale_Q_sdq}
D_{Q\,,{\rm [diquark]}}^{X}(z,\mu_{F,0}^{(Q)}) \,=\,
\int_{z}^{1}\frac{\drv y}{y}\,
D_{Q}^{\mathcal D}\!\left(\frac{z}{y}\right)
D_{\mathcal D}^{X}(y)
\;.
\end{equation}
Here, $y$ denotes the longitudinal momentum fraction transferred from the intermediate scalar diquark to the produced tetraquark, while $z/y$ is the corresponding momentum fraction carried by the diquark with respect to the fragmenting heavy quark.

Equation~\eqref{XQq_FF_initial-scale_Q_sdq} follows the same factorization pattern introduced in Section~\ref{ssec:FFs-intro}. 
The perturbative function $D_{Q}^{\mathcal D}$ describes the short-distance production of the intermediate colored diquark, whereas $D_{\mathcal D}^{X}$ parametrizes its subsequent non-perturbative transition into the physical color-singlet tetraquark. 
Their convolution therefore provides the leading-power initial condition for heavy-quark fragmentation within the scalar-diquark picture.

The sequential nature of the fragmentation mechanism is schematically illustrated in the right diagram of Figure~\ref{fig:XQq_FF_Q}. 
In the charm-initiated channel, the fragmenting $Q$ quark first produces the intermediate scalar diquark ${\cal D}(Qq)$ through the perturbative subprocess described by $D_{Q}^{\mathcal D}$. 
The resulting colored diquark subsequently fragments according to $D_{\mathcal D}^{X}$ through the formation of a compact diquark–antidiquark bound state, giving rise to the physical tetraquark. 

The complete analytical formulation of the scalar-diquark fragmentation mechanism, together with the adopted phenomenological parameterization, is presented in Appendix~\ref{app:diquark-FF} and~\ref{app:hadronic-parameters}.

\subsection{The multimodal {\tt TQHL2.0} functions}
\label{ssec:FFs-TQHL20}

The multimodal {\tt TQHL2.0} construction is completed by evolving the direct- and scalar-diquark FFs from their natural starting scales up to arbitrary factorization scales through perturbative DGLAP evolution.
This final step consistently bridges the hadron-structure picture developed in the previous sections with the perturbative description required for collider phenomenology.

The evolution starts from the characteristic kinematic thresholds associated with the two fragmentation mechanisms.
For the direct mode, the minimum invariant mass of the
$[Q\to |Q\bar Q q\bar q\rangle + Q]$
splitting (see Figure~\ref{fig:XQq_FF_Q}, left diagram) defines the initial scale
$\mu_{F,0}^{\rm [direct]}=3m_Q+2m_q$.
In the scalar-diquark mode, the corresponding
$[Q\to |{\cal D}(Qq)\,\bar{\cal D}(\bar Q\bar q)\rangle
+{\cal D}(Q)+\bar q]$
configuration (see Figure~\ref{fig:XQq_FF_Q}, right diagram) instead leads to
$\mu_{F,0}^{\rm [diquark]}=3m_Q+4m_q$.
These thresholds provide the boundary conditions for the perturbative evolution of the two fragmentation components.

For the non-strange $X(3860)$ state, the physical tetraquark is expected to receive contributions from both the $|c\bar c\,u\bar u\rangle$ and $|c\bar c\,d\bar d\rangle$ configurations (see Table~\ref{tab:shortlist}). 
Within the present framework, these isospin-mixing effects are effectively incorporated by defining the initial-scale (anti)charm FF as the arithmetic average of the corresponding $|c\bar c\,u\bar u\rangle$ and $|c\bar c\,d\bar d\rangle$ fragmentation channels. 
The same prescription is consistently applied to both the direct and scalar-diquark mechanisms.

The evolution is carried out within the {\it Heavy-Flavor Non-Relativistic evolution} ({\HFNRevo}) framework~\cite{Celiberto:2025euy,Celiberto:2024mex}.
Introduced for the first time in the {\tt NRFF1.0} analysis~\cite{Celiberto:2025euy}, {\HFNRevo} provides a general scheme for hadron-structure-inspired fragmentation models.
Its evolution strategy combines the semianalytic {\it expanded and decoupled evolution} ({\tt EDevo}), which accounts for threshold effects across partonic species, with the fully numerical {\it all-order evolution} ({\tt AOevo}) implementing DGLAP evolution above the corresponding matching scales.
Applications include all-heavy tetraquarks~\cite{Celiberto:2024mab,Celiberto:2024beg,Celiberto:2025dfe,Celiberto:2025ziy,Celiberto:2026kks}, hidden-heavy tetraquarks~\cite{Celiberto:2023rzw,Celiberto:2024beg}, all-heavy pentaquarks~\cite{Celiberto:2025ipt,Celiberto:2026rzi}, and triply heavy baryons~\cite{Celiberto:2025ogy,Celiberto:2026qiz}.

As in the previous {\tt TQHL1.0} and {\tt TQHL1.1} releases, only the constituent heavy-quark fragmentation channel is available at the initial scale.
Consequently, the semianalytic {\tt EDevo} stage is not required in the present implementation.
The initial FFs are therefore evolved directly through {\tt AOevo}, while gluons, light quarks, and the remaining heavy-flavor species are generated radiatively during the evolution.

To provide a diagrammatic interpretation of the radiatively generated gluon channel, \textbf{Figure~\ref{fig:XQq_FF_g}} shows representative lowest-order gluon-initiated fragmentation topologies for the direct (left) and scalar-diquark (right) modes.
These diagrams do not define independent gluon initial conditions:
within {\tt TQHL2.0}, the gluon FF vanishes at the starting scale and is generated perturbatively through DGLAP evolution from the constituent heavy-quark input.
They should therefore be regarded as schematic representations of the lowest-order partonic topologies associated with the evolution-generated gluon fragmentation component.
In the scalar-diquark case, the topology displayed in the right panel corresponds to a representative lowest-threshold configuration, in which the produced heavy and light constituents are incorporated into the $|{\cal D}(Qq)\bar{\cal D}(\bar Q\bar q)\rangle$ system forming the tetraquark.

The perturbative evolution is performed within the ZM-VFNS with $n_f=5$, where all active partons are treated as massless degrees of freedom.
This approximation is standard in heavy-flavor fragmentation phenomenology~\cite{Cacciari:2024kaa} and becomes increasingly accurate at sufficiently large factorization scales.
Heavy-quark masses therefore enter exclusively through the initial-scale FFs, where they determine both the kinematic thresholds and the multimodal hadron-structure modeling, whereas the subsequent DGLAP evolution proceeds without additional threshold crossings.

The {\tt TQHL2.0} release is distributed as a replica-like ensemble designed to propagate the dominant perturbative and non-perturbative uncertainties directly at the FF level.
Perturbative fragmentation missing higher-order uncertainties (F-MHOUs) are estimated through independent variations of the direct- and scalar-diquark matching scales, implemented by rescaling the corresponding thresholds by a factor $K_\mu\in[1/2,2]$.
Non-perturbative F-NPWF uncertainties are instead modeled through variations of the transverse-momentum parameter $\vqTTa$, which controls the intrinsic momentum distribution entering the Suzuki-inspired initial conditions. 
The corresponding uncertainty is estimated by varying $\vqTTa$ around its reference value,
$\vqTTa = 4.0 \pm 0.5~{\rm GeV}^2$,
as reported in Equation~\eqref{eq:vqTTa_variation}.
The combined scan over these perturbative and non-perturbative inputs defines the complete {\tt TQHL2.0} replica ensemble.

As in the previous FF releases, these replicas should not be interpreted as a Monte Carlo statistical sample, but rather as a structured exploration of physically motivated model variations.
Their purpose is to provide a transparent and systematically improvable estimate of the dominant theoretical uncertainties while preserving the practical advantages of replica-based uncertainty propagation.
The correspondence between replica labels and input parameters is reported in \textbf{Table~\ref{tab:TQHL20_replicas}} of Appendix~\ref{app:replica_structure}.

\begin{figure*}[!t]
\centering

   \hspace{-0.00cm}
   \includegraphics[scale=0.410,clip]{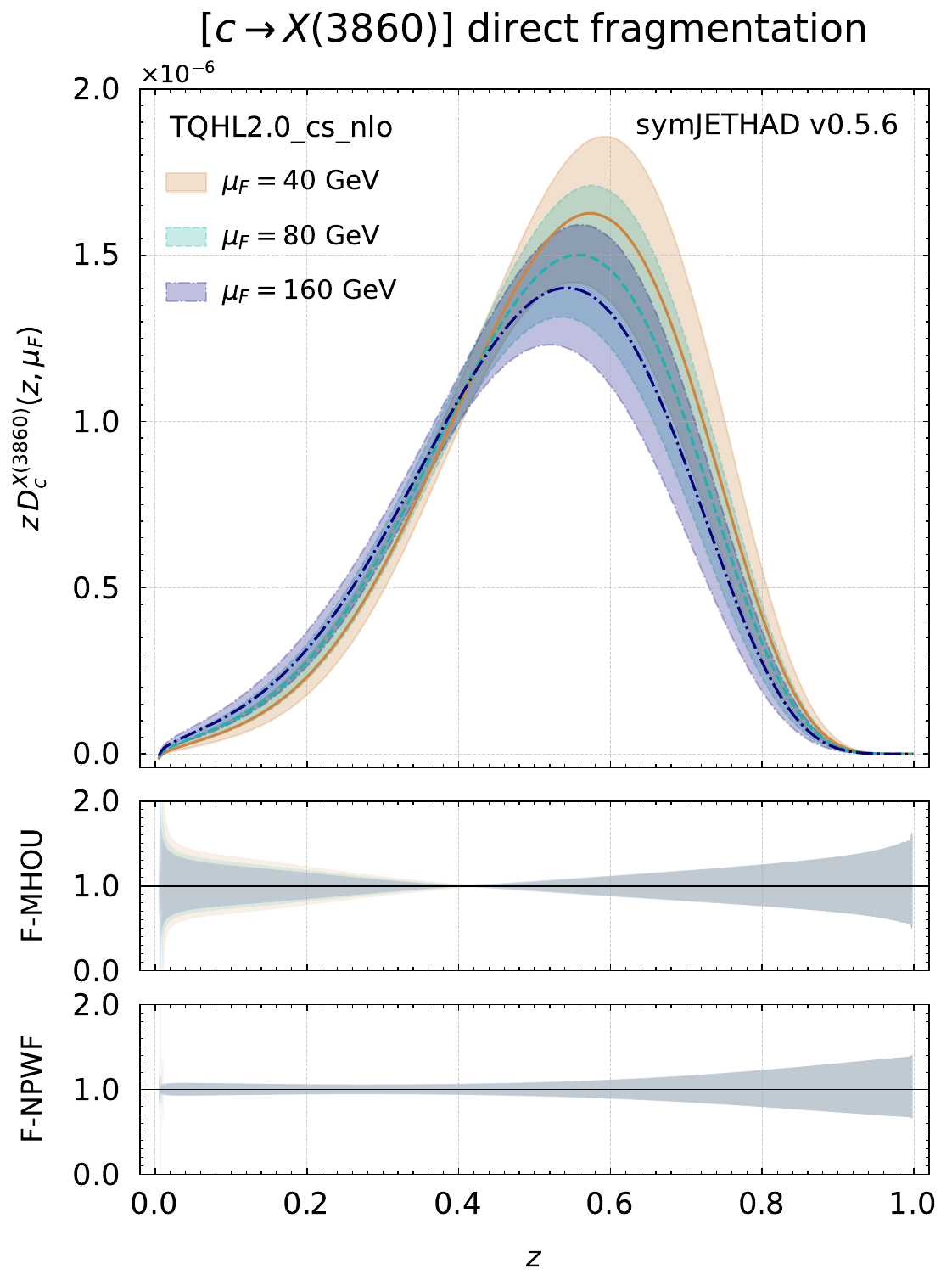}
   \hspace{0.90cm}
   \includegraphics[scale=0.410,clip]{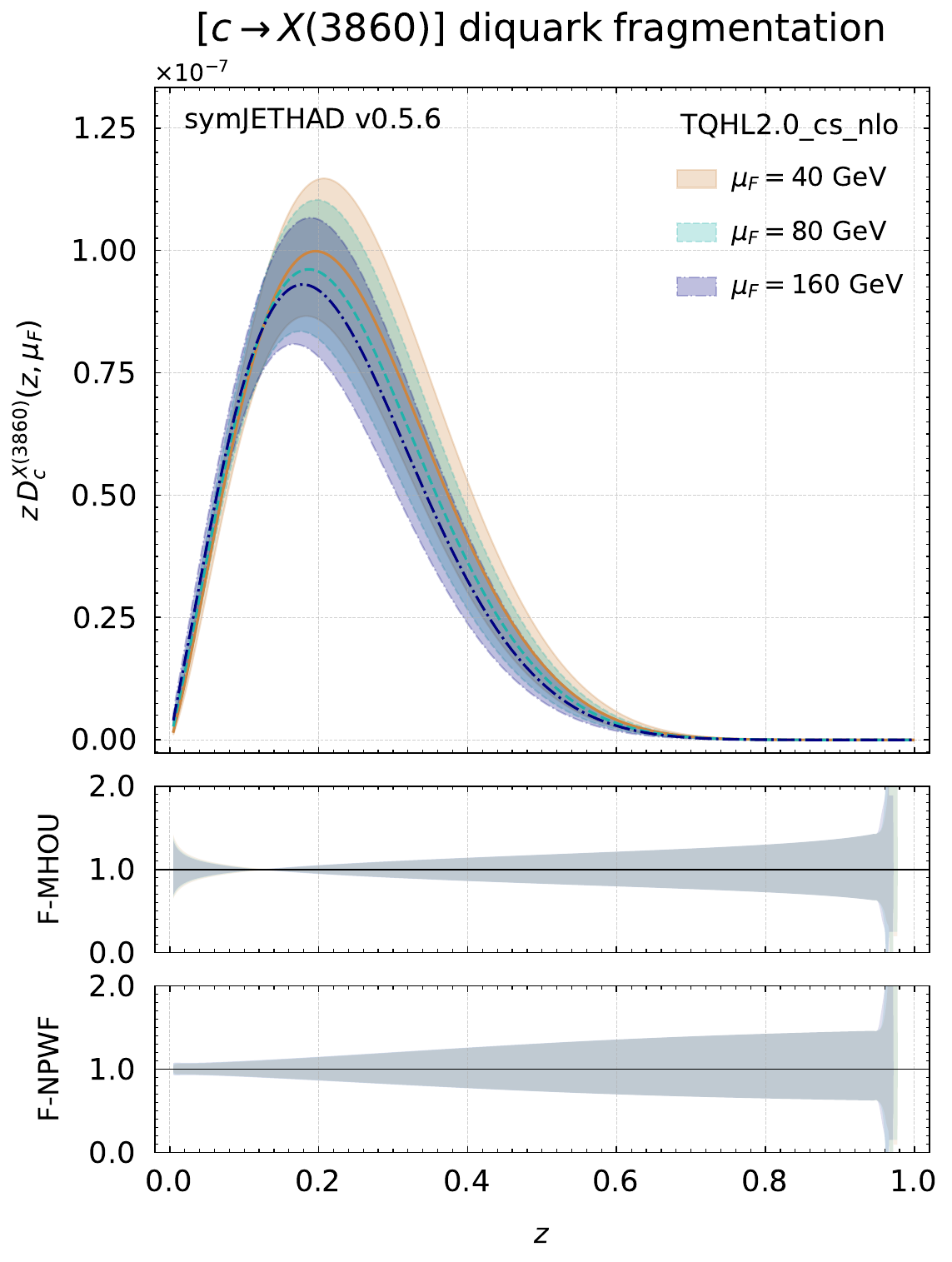}

   \hspace{-0.00cm}
   \includegraphics[scale=0.410,clip]{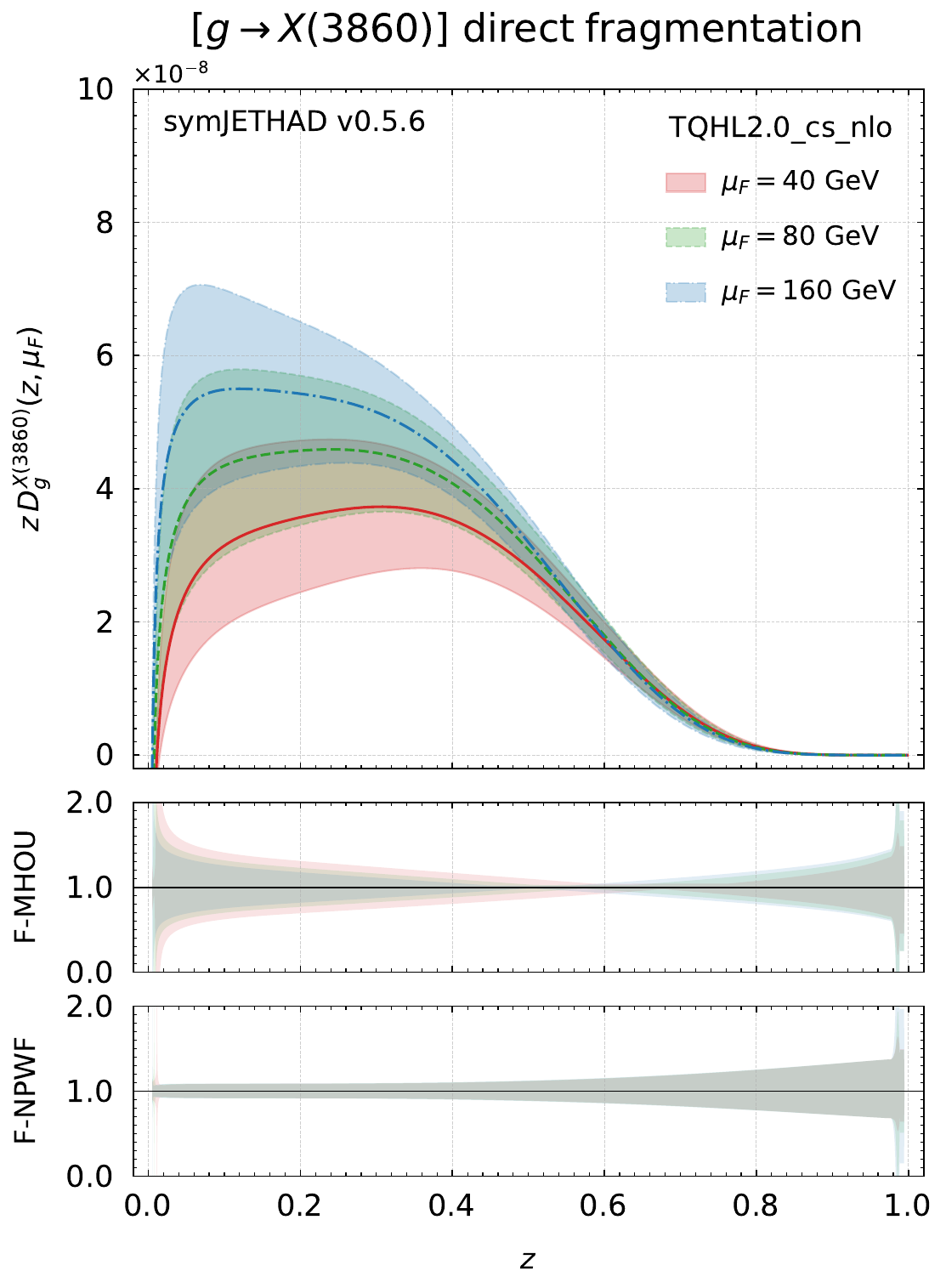}
   \hspace{0.90cm}
   \includegraphics[scale=0.410,clip]{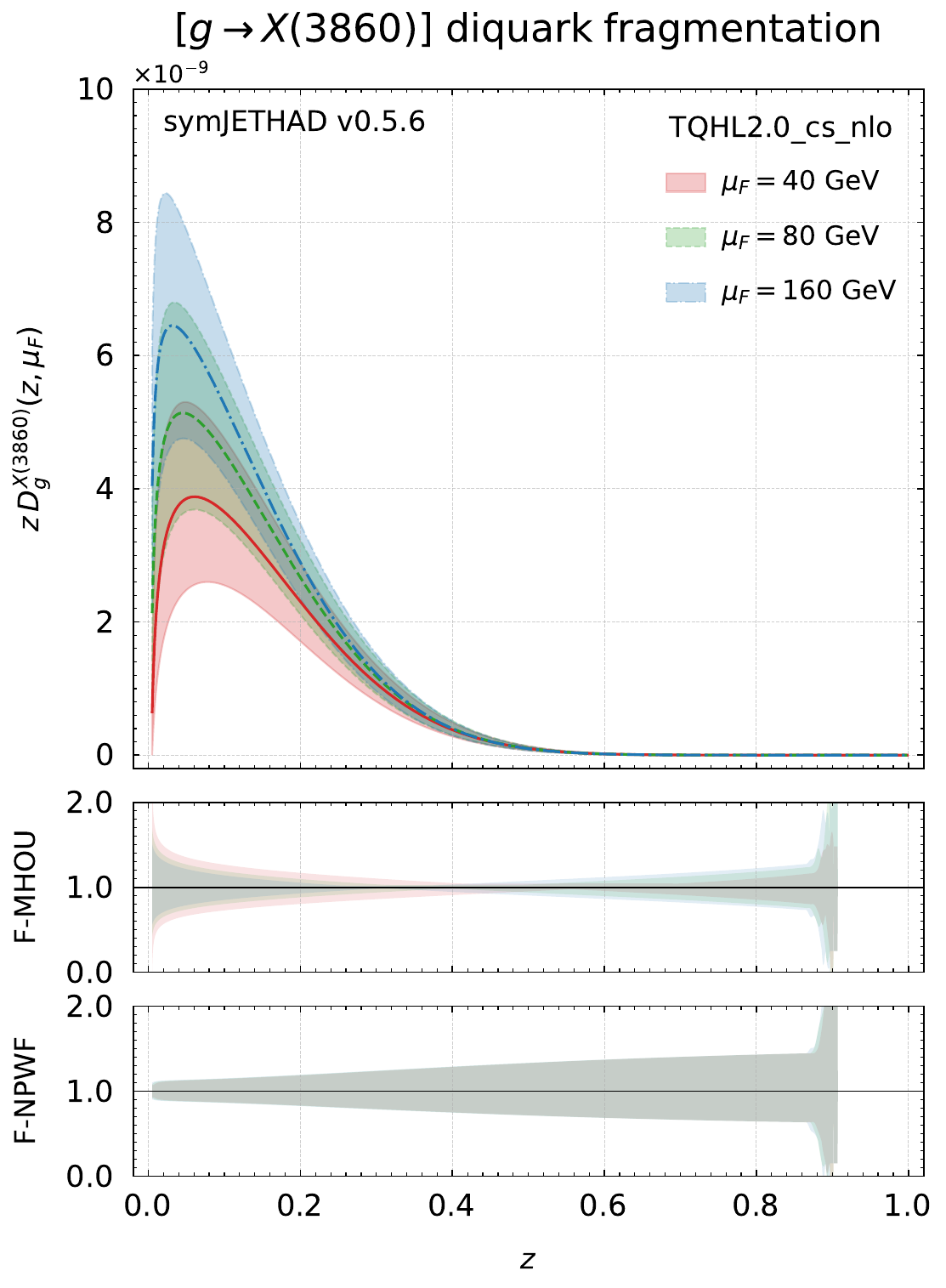}

\caption{
Initial-scale {\tt TQHL2.0} functions for the production of the hidden-heavy scalar tetraquark $X(3860)$ from charm-quark (upper panels) and gluon (lower panels) fragmentation.
Results obtained with the direct and scalar-diquark initial configurations are displayed in the left and right columns, respectively.
The colored bands in the main panels represent the combined fragmentation uncertainty arising from perturbative (F-MHOU) and non-perturbative (F-NPWF) variations at three representative factorization scales.
The first ancillary panel quantifies the impact of perturbative scale variations in the FF construction, whereas the second isolates the uncertainty associated with the non-perturbative wave-function model.
The correspondence between replica labels and parameter configurations is summarized in Table~\ref{tab:TQHL20_replicas} of Appendix~\ref{app:replica_structure}.}
\label{fig:FFs-z_X36}
\end{figure*}

\begin{figure*}[!t]
\centering

   \hspace{-0.00cm}
   \includegraphics[scale=0.410,clip]{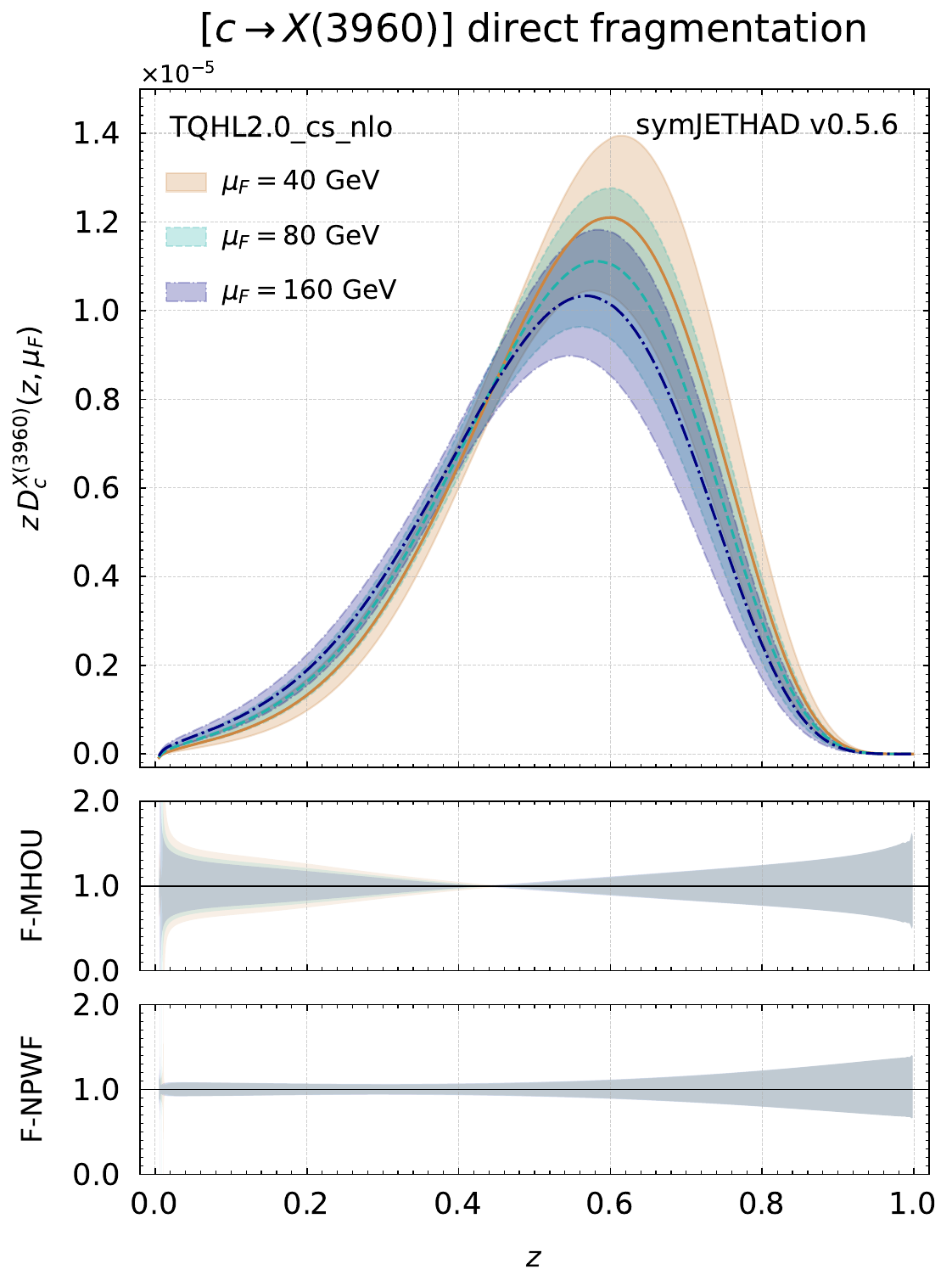}
   \hspace{0.90cm}
   \includegraphics[scale=0.410,clip]{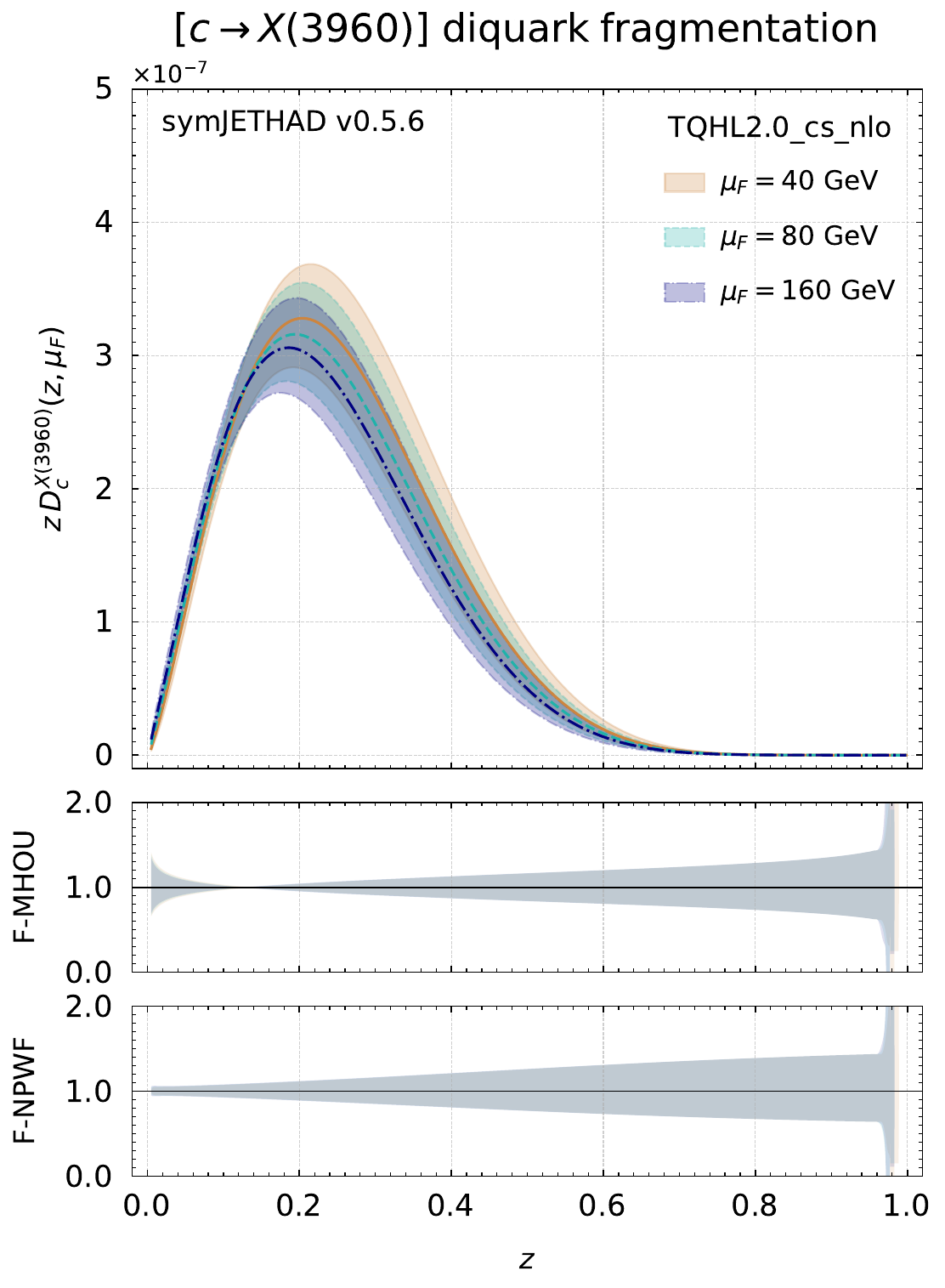}

   \hspace{-0.00cm}
   \includegraphics[scale=0.410,clip]{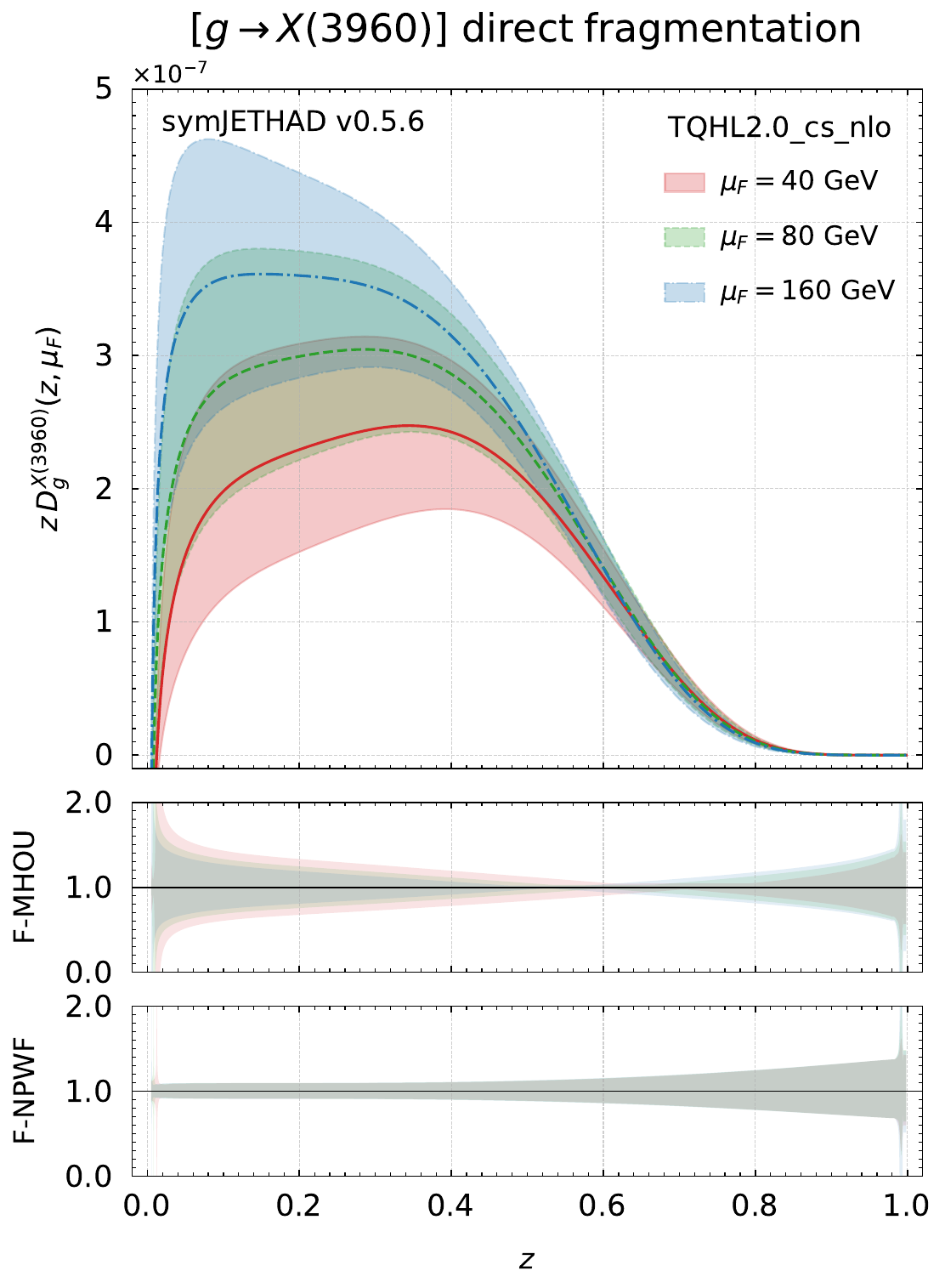}
   \hspace{0.90cm}
   \includegraphics[scale=0.410,clip]{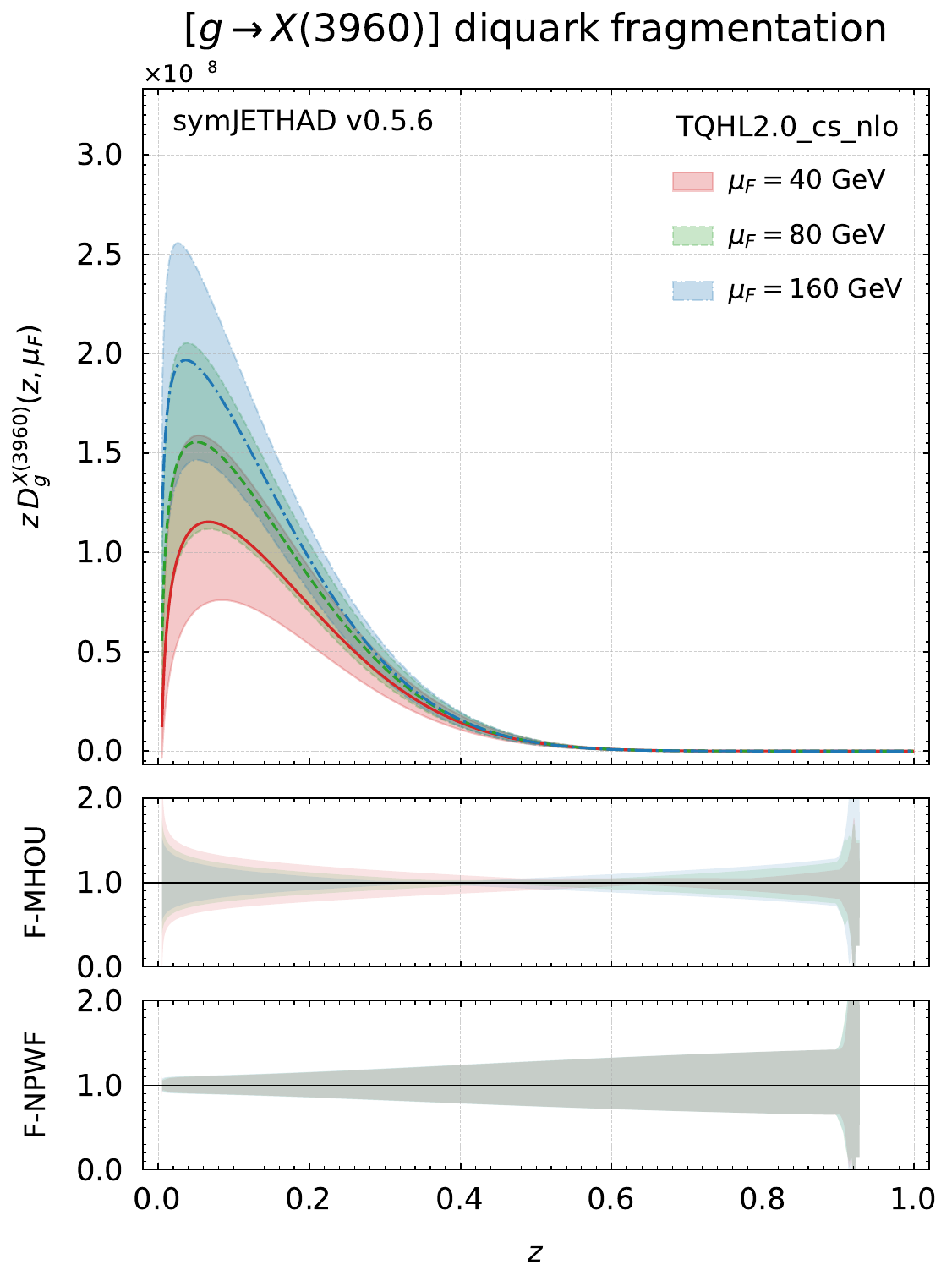}

\caption{
Initial-scale {\tt TQHL2.0} functions for the production of the hidden-heavy scalar tetraquark $X(3960)$ from charm-quark (upper panels) and gluon (lower panels) fragmentation.
Results obtained with the direct and scalar-diquark initial configurations are displayed in the left and right columns, respectively.
The colored bands in the main panels represent the combined fragmentation uncertainty arising from perturbative (F-MHOU) and non-perturbative (F-NPWF) variations at three representative factorization scales.
The first ancillary panel quantifies the impact of perturbative scale variations in the FF construction, whereas the second isolates the uncertainty associated with the non-perturbative wave-function model.
The correspondence between replica labels and parameter configurations is summarized in Table~\ref{tab:TQHL20_replicas} of Appendix~\ref{app:replica_structure}.}
\label{fig:FFs-z_X39}
\end{figure*}

\begin{figure*}[!t]
\centering

   \hspace{-0.00cm}
   \includegraphics[scale=0.410,clip]{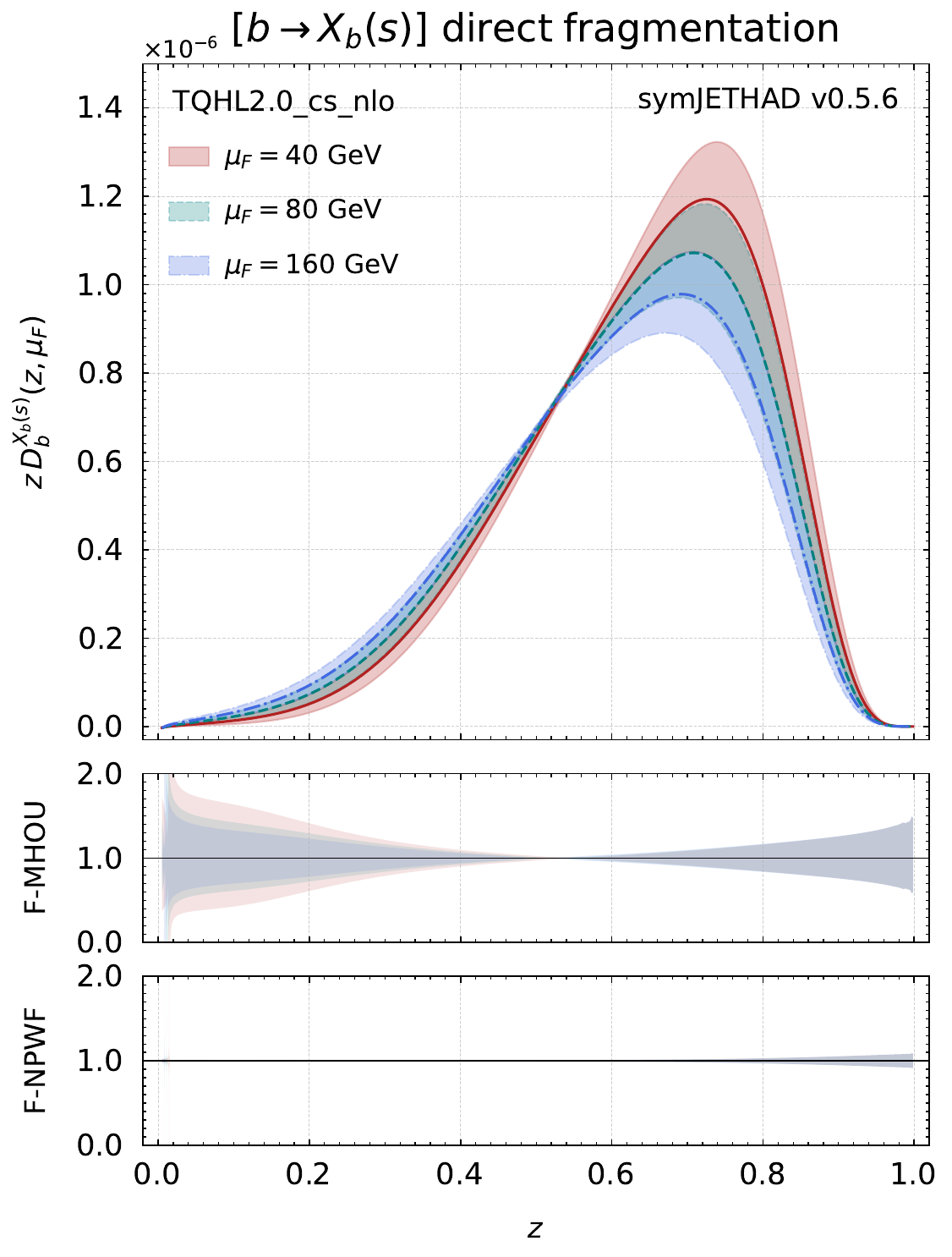}
   \hspace{0.90cm}
   \includegraphics[scale=0.410,clip]{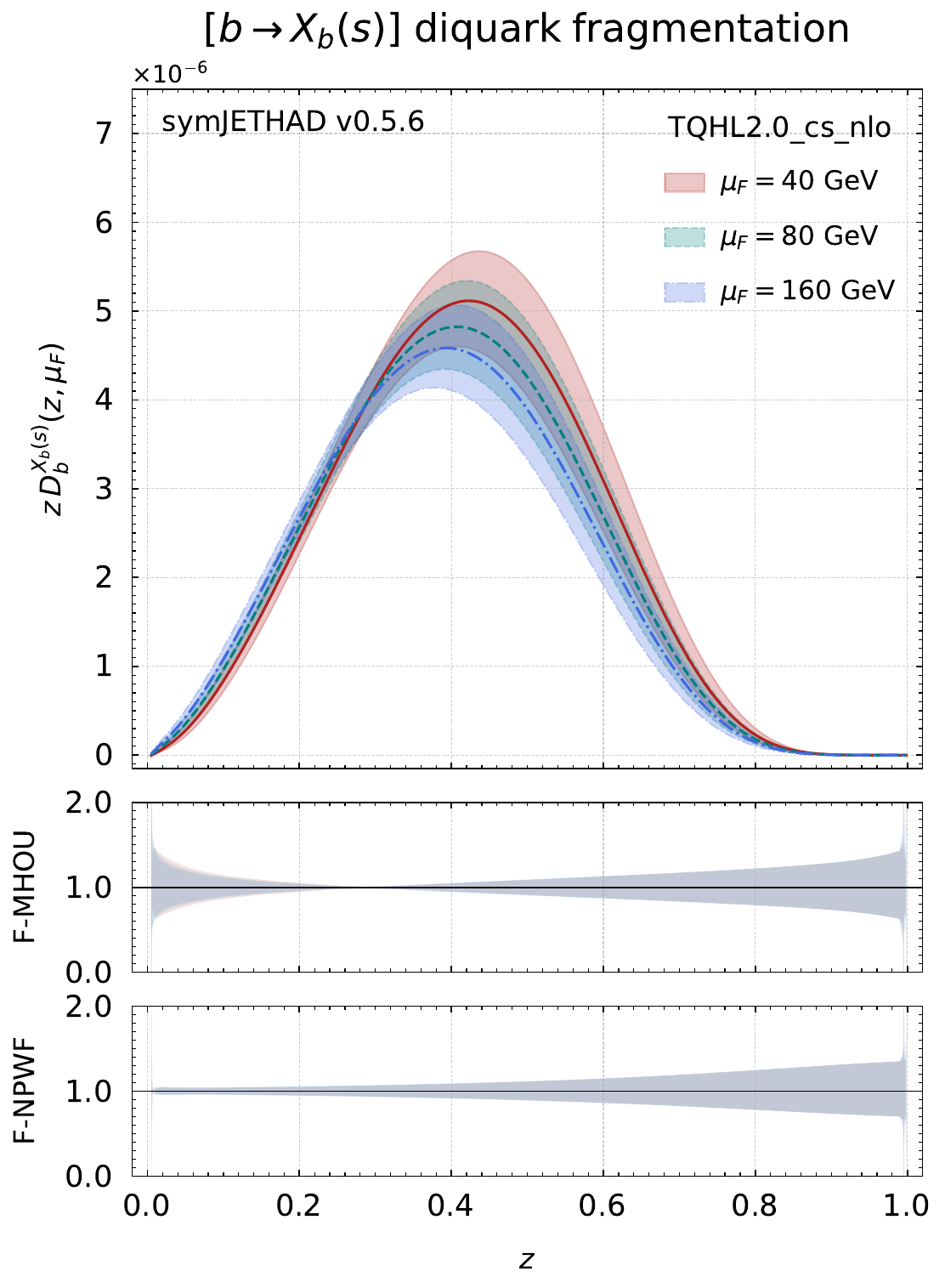}

   \hspace{-0.00cm}
   \includegraphics[scale=0.410,clip]{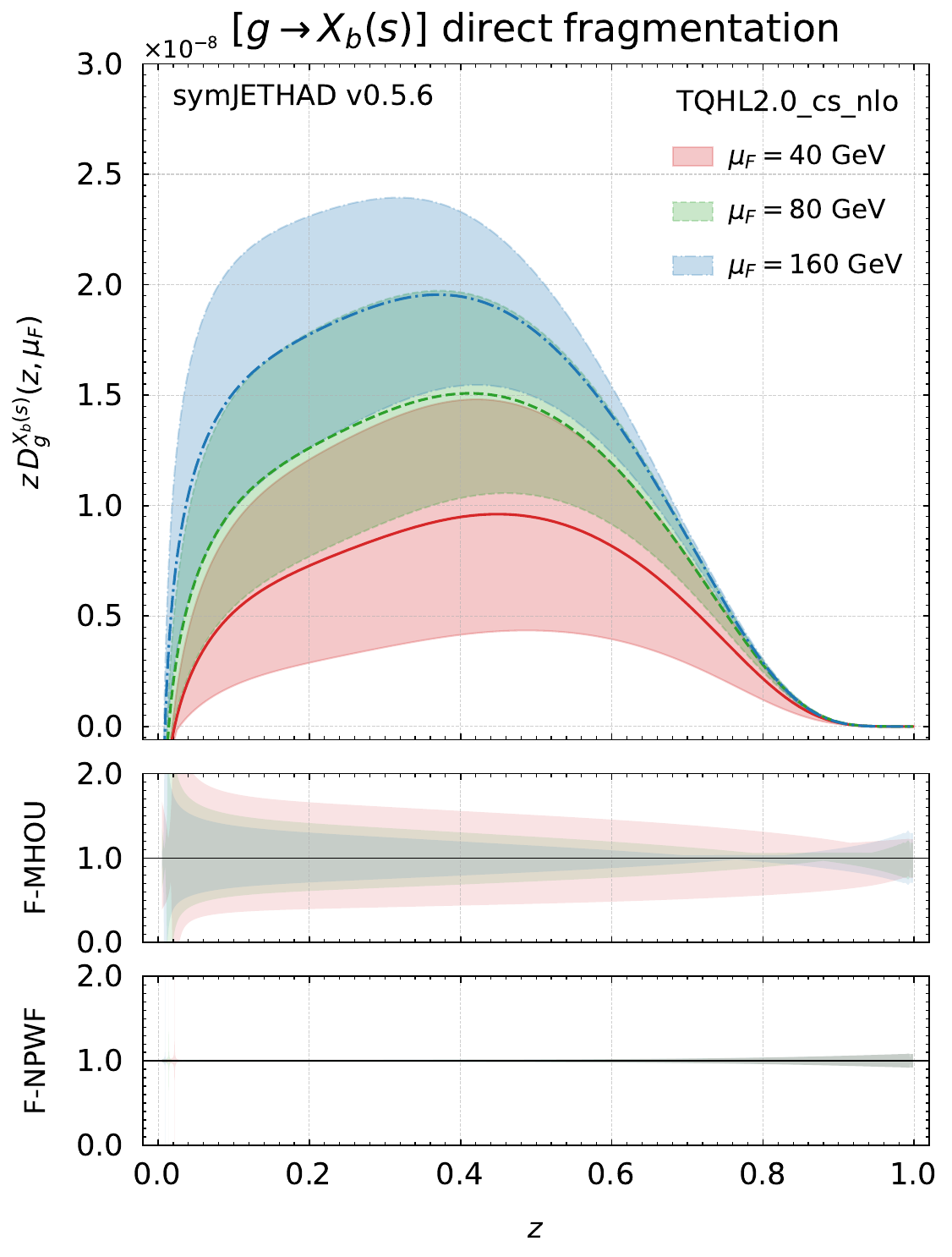}
   \hspace{0.90cm}
   \includegraphics[scale=0.410,clip]{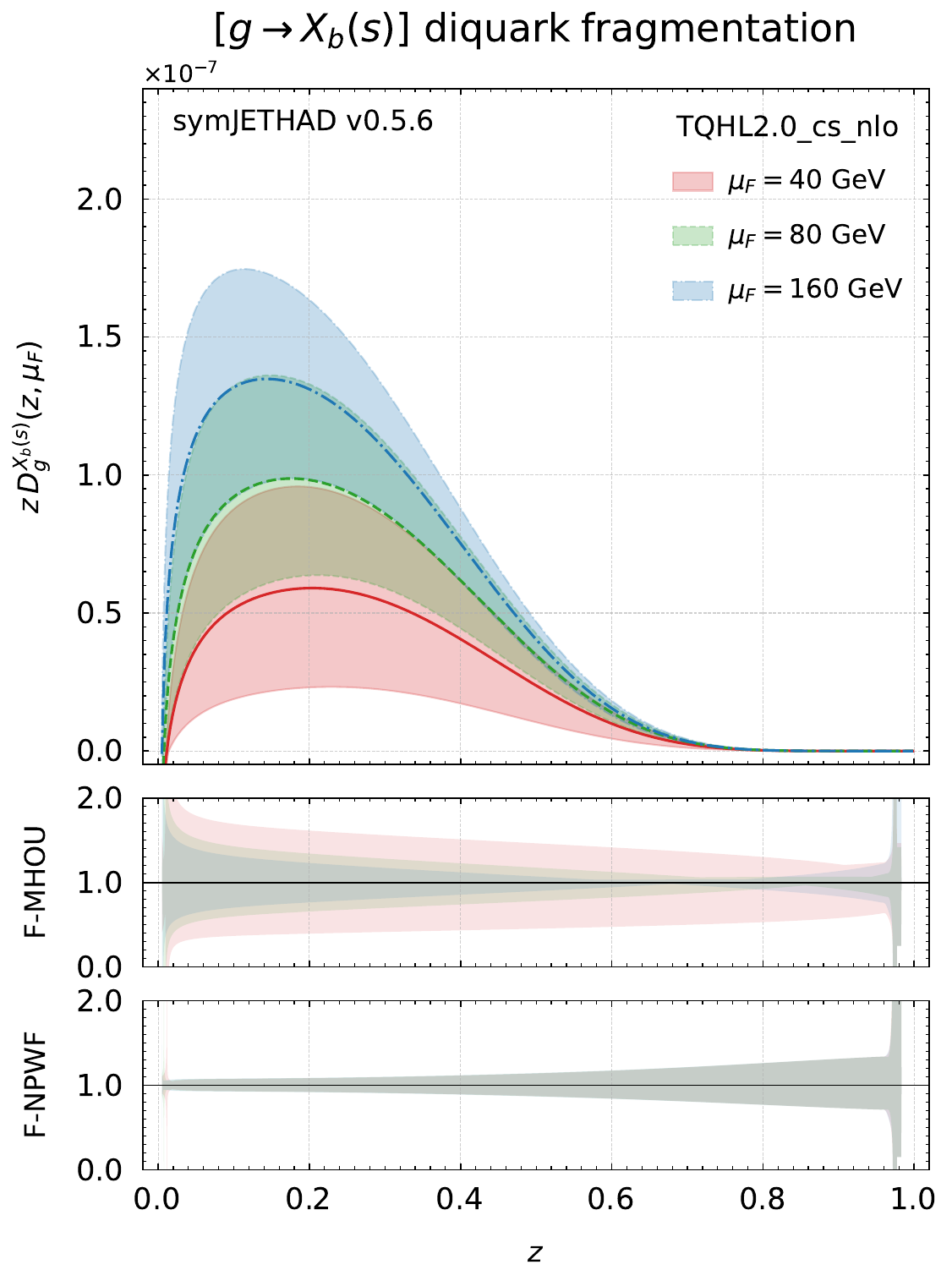}

\caption{
Initial-scale {\tt TQHL2.0} functions for the production of the hidden-heavy scalar tetraquark $X_b(s)$ from bottom-quark (upper panels) and gluon (lower panels) fragmentation.
Results obtained with the direct and scalar-diquark initial configurations are displayed in the left and right columns, respectively.
The colored bands in the main panels represent the combined fragmentation uncertainty arising from perturbative (F-MHOU) and non-perturbative (F-NPWF) variations at three representative factorization scales.
The first ancillary panel quantifies the impact of perturbative scale variations in the FF construction, whereas the second isolates the uncertainty associated with the non-perturbative wave-function model.
The correspondence between replica labels and parameter configurations is summarized in Table~\ref{tab:TQHL20_replicas} of Appendix~\ref{app:replica_structure}.}
\label{fig:FFs-z_Xb7}
\end{figure*}

\textbf{Figure~\ref{fig:FFs-z_X36}} shows the $z$ dependence of the {\tt TQHL2.0} FFs for the hidden-heavy scalar tetraquark $X(3860)$. 
The upper panels display the charm-quark FFs, while the lower ones correspond to the gluon channel. 
For each partonic species, the direct and scalar-diquark fragmentation mechanisms are shown in the left and right columns, respectively. 
The central prediction in each panel is defined as the average over the complete replica ensemble, whereas the shaded bands represent the total uncertainty obtained by combining perturbative F-MHOUs and nonperturbative F-NPWF effects. 
The perturbative component is estimated through correlated variations of the renormalization scale entering the initial-scale FFs and of the initial factorization scale defining the starting point of the {\tt HF-NRevo} evolution, both varied by a common factor $K_\mu$ between $1/2$ and $2$. 
Nonperturbative effects are instead quantified through variations of the transverse-momentum parameter $\vqTTa$, controlling the intrinsic momentum distribution entering the Suzuki-inspired wave-function model, according to the benchmark values reported in Equation~\eqref{eq:vqTTa_variation}. 
Since both sources of uncertainty are incorporated into the replica ensemble, the uncertainty bands shown in the main panels directly represent their combined impact. 
The two ancillary panels separately display the F-MHOU and F-NPWF contributions as ratios to the corresponding central prediction.

The charm FFs are shown at the representative factorization scales $\mu_F=40$, $80$, and $160~\mathrm{GeV}$. 
In both fragmentation modes, the FFs exhibit a smooth and stable dependence on $\mu_F$, characterized by the gradual DGLAP redistribution of momentum toward lower values of $z$ and by a moderate suppression of the peak height as the evolution proceeds. 
Within {\tt TQHL2.0}, gluon FFs are generated entirely through DGLAP evolution from the charm-quark input, providing a direct illustration of the perturbatively induced mixing among partonic species.

The overall behavior of the FFs is strongly physics-driven and clearly reflects the different microscopic fragmentation mechanisms encoded in the multimodal construction. 
The direct channel exhibits a relatively hard fragmentation pattern, characterized by a broad maximum around $z\simeq0.6$, indicating that the produced tetraquark retains a large fraction of the longitudinal momentum carried by the fragmenting charm quark. 

By contrast, the scalar-diquark mechanism gives rise to a considerably
softer distribution, peaking around $z\simeq0.2$.
This behavior follows naturally from the sequential two-step structure of the scalar-diquark fragmentation mechanism encoded in Equation~\eqref{XQq_FF_initial-scale_Q_sdq}.
There, $y$ denotes the longitudinal momentum fraction transferred from the intermediate scalar diquark to the tetraquark, whereas $z/y$ is the fraction carried by the diquark with respect to the fragmenting heavy quark.
Consequently, the final momentum fraction $z$ results from two successive momentum-sharing steps, and the effective heavy-quark-to-tetraquark FF is obtained through the convolution of the [$Q\to{\cal D}$] and [${\cal D}\to X$] fragmentation components.
For the model inputs adopted here, this convolution redistributes the longitudinal momentum toward lower $z$ with respect to the single-step direct mechanism, thereby producing the softer profile and lower-$z$ maximum observed in Figures~\ref{fig:FFs-z_X36} and~\ref{fig:FFs-z_X39}.

Besides their markedly different shapes, the two charm-initiated FFs also exhibit a pronounced hierarchy in normalization. 
Throughout the phenomenologically relevant $z$ region, the direct contribution exceeds the scalar-diquark one by approximately one order of magnitude. 
This suppression reflects the combined effect of the sequential production mechanism and of the phenomenological normalization entering the scalar-diquark channel. 
Nevertheless, the latter remains a genuine and physically distinct production mode, characterized by its own longitudinal-momentum profile rather than representing a simple normalization correction to the direct contribution.

The evolution-generated gluon FFs naturally inherit the qualitative hierarchy established by the charm-quark initial conditions. Consequently, the direct configuration remains systematically larger than the scalar-diquark one also in the gluon channel, while both distributions are shifted toward smaller momentum fractions as a consequence of the DGLAP evolution. Their smooth bell-shaped profiles and the absence of endpoint enhancements further reflect the purely radiative origin of gluon fragmentation within the present framework.

This behavior markedly differs from that observed in the scalar and tensor all-charm tetraquark FFs recently released within {\tt TQ4Q2.0}~\cite{Celiberto:2026kks}. 
For the $0^{++}$ and $2^{++}$ states, the gluon channel is already present at the initial scale through the corresponding NRQCD short-distance coefficients and develops the characteristic small-$z$ enhancement associated with the perturbative input. 
By contrast, the gluon FFs of {\tt TQHL2.0} vanish identically at the initial scale and are generated exclusively through DGLAP evolution from the charm-quark input. 
As a result, they retain a smooth bell-shaped profile, providing a clear example of how the structure of the initial conditions shapes the evolved fragmentation pattern.

A closer qualitative analogy is instead found with the axial-vector $1^{+-}$ all-charm channel, for which the leading-order gluon contribution is suppressed by the Landau-Yang theorem. 
In that case, as in the present hidden-charm construction, the absence of a leading gluon input leads to a smoother evolved distribution, although the detailed shape still reflects the different heavy-quark initial conditions and the distinct bound-state dynamics encoded in the two frameworks.

The uncertainty pattern is remarkably stable for both fragmentation mechanisms. 
The combined uncertainty bands remain relatively narrow around the peak region, where the FFs are largest and least sensitive to parameter variations, and gradually widen toward the kinematic endpoints. 
The ancillary panels show that perturbative F-MHOU effects provide the dominant contribution over most of the $z$ range, whereas nonperturbative F-NPWF variations induce smoother and generally smaller deformations of the distributions. 
The latter become progressively more visible toward large values of $z$, consistently with the increasing sensitivity of the endpoint region to the intrinsic momentum distribution encoded in the nonperturbative wave function.

Overall, the $X(3860)$ results provide a first physics-driven illustration of the multimodal structure encoded in {\tt TQHL2.0}. The direct and scalar-diquark mechanisms lead to clearly distinguishable fragmentation patterns, both in normalization and in their longitudinal-momentum dependence, while preserving a stable evolution and a controlled uncertainty behavior. 
We now turn to the corresponding evolved FFs for the remaining hidden-heavy scalar tetraquark states, namely $X(3960)$ and $X_b(s)$.

\textbf{Figure~\ref{fig:FFs-z_X39}} presents the corresponding {\tt TQHL2.0} FFs for the hidden-heavy scalar tetraquark $X(3960)$. 
The general features closely resemble those observed for the $X(3860)$ state. 
Both the direct and scalar-diquark fragmentation mechanisms exhibit a smooth DGLAP evolution, stable uncertainty bands, and the same hierarchy between the perturbative F-MHOU and nonperturbative F-NPWF contributions discussed above. 
Likewise, the gluon channel is generated entirely through DGLAP evolution from the charm-quark initial condition and, therefore, inherits the qualitative features of the corresponding charm FFs.

From a physics-driven perspective, the most significant differences with respect to the $X(3860)$ case are found in the magnitude of the FFs, while their characteristic longitudinal-momentum distributions remain essentially unchanged.
The direct fragmentation channel is considerably enhanced, while preserving essentially the same hard longitudinal-momentum profile with a maximum around $z\simeq0.6$. 
This behavior is fully consistent with the {\tt TQHL1.0} and {\tt 1.1} studies~\cite{Celiberto:2023rzw,Celiberto:2024mrq,Celiberto:2024beg}, where the direct Suzuki-type FFs were shown to exhibit a strong dependence on the mass of the light constituent quark. 
The replacement of the non-strange constituent by a strange quark therefore naturally increases the normalization of the direct FF without substantially modifying its overall shape.

The scalar-diquark contribution displays a qualitatively similar momentum dependence to that found for the $X(3860)$ state, remaining substantially softer than the direct mechanism and peaking around $z\simeq0.2$. 
In this case, however, the enhancement of the overall normalization is largely driven by the phenomenological prescriptions on hadronic parameters introduced in Section~\ref{app:hadronic-parameters}. 
Indeed, the strange-sector normalization parameter $f_{\rm[diquark]}^{(X)}$ scales according to the heavy-light meson decay constants through Equation~\eqref{eq:fX_diquark_strange}, while the corresponding scalar-diquark normalization $f_{\mathcal D}$ also increases owing to the larger strange heavy-light decay constant. 
These combined effects naturally enhance the scalar-diquark FF with respect to the non-strange case, while preserving its characteristic soft fragmentation pattern.

Overall, the $X(3960)$ results confirm the robustness of the multimodal {\tt TQHL2.0} construction and illustrate how the transition from non-strange to strange hidden-heavy tetraquarks modifies the relative normalization of the fragmentation mechanisms through well-defined physical ingredients, while leaving their characteristic longitudinal-momentum distributions essentially unchanged.

Finally, \textbf{Figure~\ref{fig:FFs-z_Xb7}} displays the corresponding {\tt TQHL2.0} FFs for the hidden-bottom scalar tetraquark $X_b(s)$. 
As in the previous cases, the perturbative evolution remains stable, the uncertainty pattern is well controlled, and the gluon channel is generated entirely through DGLAP evolution from the bottom-quark initial condition. 
The characteristic separation between perturbative F-MHOU and nonperturbative F-NPWF contributions closely follows the behavior already discussed for the hidden-charm states.

From a physics-driven perspective, the hidden-bottom system exhibits a distinctive fragmentation pattern. 
While the direct mechanism preserves its characteristic hard longitudinal-momentum distribution, its maximum is shifted toward significantly larger momentum fractions, reaching $z\simeq0.75$. 
This behavior reflects the much heavier fragmenting bottom quark, which naturally transfers a larger fraction of its longitudinal momentum to the produced tetraquark. 
The present results therefore reinforce the expectation that future measurements of hidden-bottom tetraquark production may provide direct experimental evidence for this distinctive kinematic signature.

The scalar-diquark contribution exhibits a qualitatively similar longitudinal-momentum dependence, remaining softer than the direct mechanism and peaking around $z\simeq0.4$.
As for the hidden-charm states, this softer profile reflects the sequential two-step momentum sharing intrinsic to the scalar-diquark construction discussed above.
However, in contrast to the hidden-charm states, the hierarchy between the two production mechanisms becomes substantially less pronounced. 
The scalar-diquark FF approaches the direct one in magnitude over a broad region of longitudinal momentum fractions, indicating a much more competitive role of the sequential fragmentation mechanism in the hidden-bottom sector. 
This behavior is qualitatively consistent with the stronger binding generally expected in bottom-containing heavy-diquark systems, which naturally favors the formation of the intermediate scalar diquark entering the sequential production mechanism.

The evolution-generated gluon FFs inherit the same qualitative hierarchy from the bottom-quark initial conditions. 
Consequently, the scalar-diquark gluon contribution also becomes significantly closer to the corresponding direct one than in the hidden-charm sector, while preserving the smooth bell-shaped distributions characteristic of evolution-generated gluon fragmentation. 
This provides additional evidence that the observed evolution of the hierarchy between the two production modes is an intrinsic property of the underlying fragmentation dynamics rather than an artifact of perturbative evolution.

Overall, the $X_b(s)$ results complete the physics-driven picture emerging from {\tt TQHL2.0}. 
While the direct mechanism remains the dominant production channel throughout the hidden-heavy scalar tetraquark spectrum, the relative importance of the scalar-diquark contribution increases substantially when moving from the hidden-charm to the hidden-bottom sector. 
This state-dependent evolution of the interplay between the two fragmentation mechanisms constitutes one of the characteristic predictions of the multimodal fragmentation approach and may become experimentally testable once sufficiently precise measurements of hidden-bottom tetraquark production become available.

These results establish the first state-driven analysis of multimodal fragmentation within the {\tt TQHL2.0} model description. 
By investigating three representative hidden-heavy scalar tetraquark states, namely the non-strange $X(3860)$, the strange $X(3960)$, and the hidden-bottom $X_b(s)$, we find that the relative importance of the direct and scalar-diquark fragmentation mechanisms depends sensitively on the internal quark composition of the produced hadron. 
While the direct channel remains dominant throughout the present study, the scalar-diquark contribution evolves from a strongly suppressed production mode in the hidden-charm sector to a much more competitive one for hidden-bottom tetraquarks. 
This state-dependent hierarchy naturally emerges from the multimodal construction and highlights that no single fragmentation mechanism can provide a universal description of hidden-heavy tetraquark production. 
{\tt TQHL2.0} therefore demonstrates that a multimodal, state-driven fragmentation approach constitutes a natural and physically motivated paradigm for the phenomenology of hidden-heavy exotic hadrons.

\section{Hadron-collider phenomenology}
\label{sec:pheno}

The {\tt TQHL2.0} fragmentation description is applied to collider phenomenology to investigate how the multimodal fragmentation mechanisms propagate to measurable observables.
The analysis provides quantitative predictions for hidden-heavy scalar tetraquark production, assesses the dominant theoretical uncertainties, and examines the sensitivity of rapidity-differential observables to the direct and scalar-diquark production modes.

The phenomenological study considers the semi-inclusive process
\begin{equation}
\label{process}
{\rm p}(p_1)+{\rm p}(p_2)
\to X(\kappa_1,y_1)+{\cal X}+{\rm jet}(\kappa_2,y_2)\,,
\end{equation}
where $X$ denotes the $X(3860)$, $X(3960)$, or hypothetical $X_b(s)$ state (see Table~\ref{tab:shortlist}), and ${\cal X}$ represents the accompanying undetected hadronic radiation.
Predictions are presented for the HL-LHC at $\sqrt{s}=13$ TeV and for the nominal FCC energy of $\sqrt{s}=100$ TeV.
Particular attention is devoted to configurations where both tagged final-state objects are produced at large transverse momentum and separated by a wide rapidity interval, a kinematic regime that maximizes the sensitivity to high-energy QCD dynamics.

The theoretical predictions are obtained within the $\NLLp$ HyF framework~\cite{Celiberto:2015yba,Celiberto:2017ptm,Celiberto:2020wpk}, combining NLO collinear ingredients with NLL high-energy resummation through the NLO Balitsky--Fadin--Kuraev--Lipatov (BFKL) kernel~\cite{Fadin:1975cb,Balitsky:1978ic} and NLO forward-production hard factors. 
The `$+$' prescription additionally retains subleading terms generated by products of NLO hard-factor corrections. Technical details of the HyF formulation for hidden-heavy tetraquark-plus-jet production can be found, \emph{e.g.}, in Section~III.B of Reference~\cite{Celiberto:2024beg}.

The BFKL formalism~\cite{Fadin:1975cb,Balitsky:1978ic} and the HyF approach have been extensively applied to semihard reactions, including Mueller--Navelet jets~\cite{Mueller:1986ey,Ducloue:2013hia,Celiberto:2015yba,Celiberto:2016ygs,Celiberto:2017ius,deLeon:2021ecb,Celiberto:2022gji,Baldenegro:2024ndr,Wang:2026nap}, dihadron production~\cite{Celiberto:2016hae,Celiberto:2017ptm,Celiberto:2017ius,Celiberto:2020rxb,Celiberto:2022rfj}, hadron--jet correlations~\cite{Bolognino:2018oth,Celiberto:2020wpk,Celiberto:2020rxb,Celiberto:2022kxx}, forward Higgs production~\cite{Hentschinski:2020tbi,Celiberto:2022fgx,Celiberto:2020tmb,Mohammed:2022gbk,Celiberto:2022zdg,Celiberto:2024bbv}, Drell--Yan processes~\cite{Golec-Biernat:2018kem,Celiberto:2018muu}, and heavy-flavor emissions~\cite{Bolognino:2019yls,Bolognino:2021mrc,Celiberto:2021dzy,Celiberto:2021fdp,Celiberto:2022dyf,Celiberto:2022grc,Celiberto:2022keu,Celiberto:2024omj}.

Heavy-flavor final states are particularly suitable for these studies because of their enhanced perturbative stability relative to analogous light-hadron channels~\cite{Celiberto:2022grc,Bolognino:2018oth,Celiberto:2020wpk}.
The corresponding fragmentation-based description has been applied to heavy mesons and quarkonia~\cite{Celiberto:2022dyf,Celiberto:2023fzz,Celiberto:2022keu,Celiberto:2024omj} and extended to exotic states, including tetraquarks~\cite{Celiberto:2023rzw,Celiberto:2024beg,Celiberto:2024mab,Celiberto:2025dfe}, pentaquarks~\cite{Celiberto:2025ipt,Celiberto:2026rdk}, and triply heavy baryons~\cite{Celiberto:2025ogy,Celiberto:2026qiz}.

All numerical calculations are performed within the {\Jethad} framework~\cite{Celiberto:2020wpk,Celiberto:2022rfj}.
The proton structure is modeled through the {\tt NNPDF4.0} NLO collinear parton-distribution-function (PDF) set~\cite{NNPDF:2021uiq}, accessed via the {\tt LHAPDF6} library~\cite{Buckley:2014ana}.

\subsection{Uncertainty budget}
\label{ssec:uncertainty}

A meaningful interpretation of collider predictions requires a quantitative assessment of the theoretical uncertainties affecting the calculation.
Within {\tt TQHL2.0}, the dominant sources of uncertainty originate from both the perturbative description of the hard-scattering process and the modeling of the fragmentation mechanism.
The following contributions are taken into account.

\begin{itemize}

\item[$(i)$]
\textbf{High-energy perturbative uncertainties (H-MHOUs).}
These arise from the residual dependence on the renormalization and factorization scales entering the hybrid-factorization cross section.
Their magnitude is estimated through the conventional scale-variation procedure, in which the relevant scales are independently varied around their central values by a factor of two.
This provides a proxy for the impact of higher-order corrections beyond the perturbative accuracy considered here.

\item[$(ii)$]
\textbf{Fragmentation-scale uncertainties (F-MHOUs).}
The perturbative component of the FFs introduces an additional source of uncertainty associated with the choice of the initial evolution scales.
As discussed in Section~\ref{sec:FFs}, these effects are incorporated through the replica structure of the {\tt TQHL2.0} set, where alternative perturbative configurations are consistently evolved within the {\tt HF-NRevo} scheme.

\item[$(iii)$]
\textbf{Fragmentation-model uncertainties (F-NPWF).}
A further uncertainty originates from the non-perturbative description of the tetraquark wave function entering the initial-scale FFs.
Within the Suzuki-inspired formulation adopted in this work, this effect is parametrized through variations of the transverse-momentum parameter $\vqTTa$, which controls the characteristic momentum distribution of the constituent system.

\item[$(iv)$]
\textbf{Parton-distribution functions.}
The dependence on the proton structure constitutes an additional source of uncertainty.
Previous studies of heavy-flavor and exotic-hadron production have shown that PDF-induced variations remain significantly smaller than those associated with the fragmentation sector in the kinematic regime explored here.
For this reason, all predictions are obtained using the central replica of the {\tt NNPDF4.0} NLO set~\cite{NNPDF:2021uiq}.

\item[$(v)$]
\textbf{Numerical integration.}
The evaluation of the cross section requires multidimensional integrations over the final-state phase space and over the Mellin variable entering the high-energy representation of the observable.
These integrations are performed using the native numerical routines of {\Jethad}.
The corresponding numerical uncertainty is systematically maintained below the percent level and is therefore negligible with respect to the dominant theoretical contributions discussed above.

\end{itemize}

The F-MHOU and F-NPWF components are encoded directly in the replica ensemble, providing a unified framework for the propagation of fragmentation-related uncertainties (see Section~\ref{sec:FFs} and Appendix~\ref{app:replica_structure}).
Their combined effect is subsequently merged with the H-MHOU contribution at the observable level, yielding the uncertainty bands shown in the phenomenological analysis.

\subsection{Rapidity-differential rates}
\label{ssec:I}

The phenomenological study presented in this work is based on a single observable, namely the rapidity-interval distribution.
This quantity measures the dependence of the production rate on the rapidity separation,
$\DY = y_1-y_2$,
between the tagged hidden-heavy scalar tetraquark and the accompanying light jet.

The rapidity-interval distribution is obtained by integrating the azimuthally averaged coefficient $C_0$ over the accessible phase space at fixed $\DY$.
Its definition reads
\begin{equation}
 \label{obs:I}
 \frac{\drv \sigma(\DY, s)}{\drv \DY} =
 \int_{|\vec \kappa_1|^{\rm min}}^{|\vec \kappa_1|^{\rm max}} 
 \!\!\drv |\vec \kappa_1|
 \int_{|\vec \kappa_2|^{\rm min}}^{|\vec \kappa_2|^{\rm max}} 
 \!\!\drv |\vec \kappa_2|
 \int_{\max \, (y_1^{\rm min}, \, \DY + y_2^{\rm min})}^{\min \, (y_1^{\rm max}, \, \DY + y_2^{\rm max})} \drv y_1
 \, \,
 {\cal C}_0^{\rm [res]}
\Bigm \lvert_{y_2 \;=\; y_1 - \DY}
 \;,
\end{equation}
where ${\rm [res]}$ denotes the perturbative accuracy adopted in the calculation, namely $\NLLp$, $\HENLOp$, or $\LL$.
The remaining rapidity integration is determined by the constraint $\DY=y_1-y_2$, which fixes one of the two longitudinal variables.

The tagged tetraquark is required to satisfy
$60 < |\vec\kappa_1|/{\rm GeV} < 120$,
while the associated jet is selected within
$30 < |\vec\kappa_2|/{\rm GeV} < 120$.
These cuts ensure that all characteristic scales remain safely above the heavy-flavor thresholds relevant to the fragmentation process, thereby supporting the applicability of the ZM-VFNS framework.
They also target the large-transverse-momentum regime in which the leading-power single-parton fragmentation description becomes increasingly appropriate, consistently with the discussion of its domain of validity in Section~\ref{ssec:FFs-intro}.
The jet selection follows kinematic configurations commonly employed in LHC analyses of semi-inclusive processes~\cite{Khachatryan:2016udy}.

For the rapidity acceptance, an LHC-inspired setup is adopted.
The tetraquark is assumed to be reconstructed in the central region,
$-2.5<y_1<2.5$,
while the accompanying jet is allowed to populate a broader interval,
$-4.7<y_2<4.7$,
consistent with the forward coverage currently achieved by the major LHC experiments~\cite{Chatrchyan:2012xg,Khachatryan:2016udy}.

For all predictions presented below, the rapidity spectra are evaluated in uniform bins of width $\Delta Y = 0.5$. 
This choice is motivated by prospective experimental measurements and is intended to maintain a direct connection with realistic detector-level analyses.

To establish a phenomenological baseline, the discussion in this subsection is restricted to the direct fragmentation mode. 
The corresponding predictions for the diquark fragmentation mode, together with a detailed comparison between the two fragmentation mechanisms and their phenomenological implications, are deferred to the following subsection.

\begin{figure*}[!t]
\centering

   \hspace{0.00cm}
   \includegraphics[scale=0.395,clip]{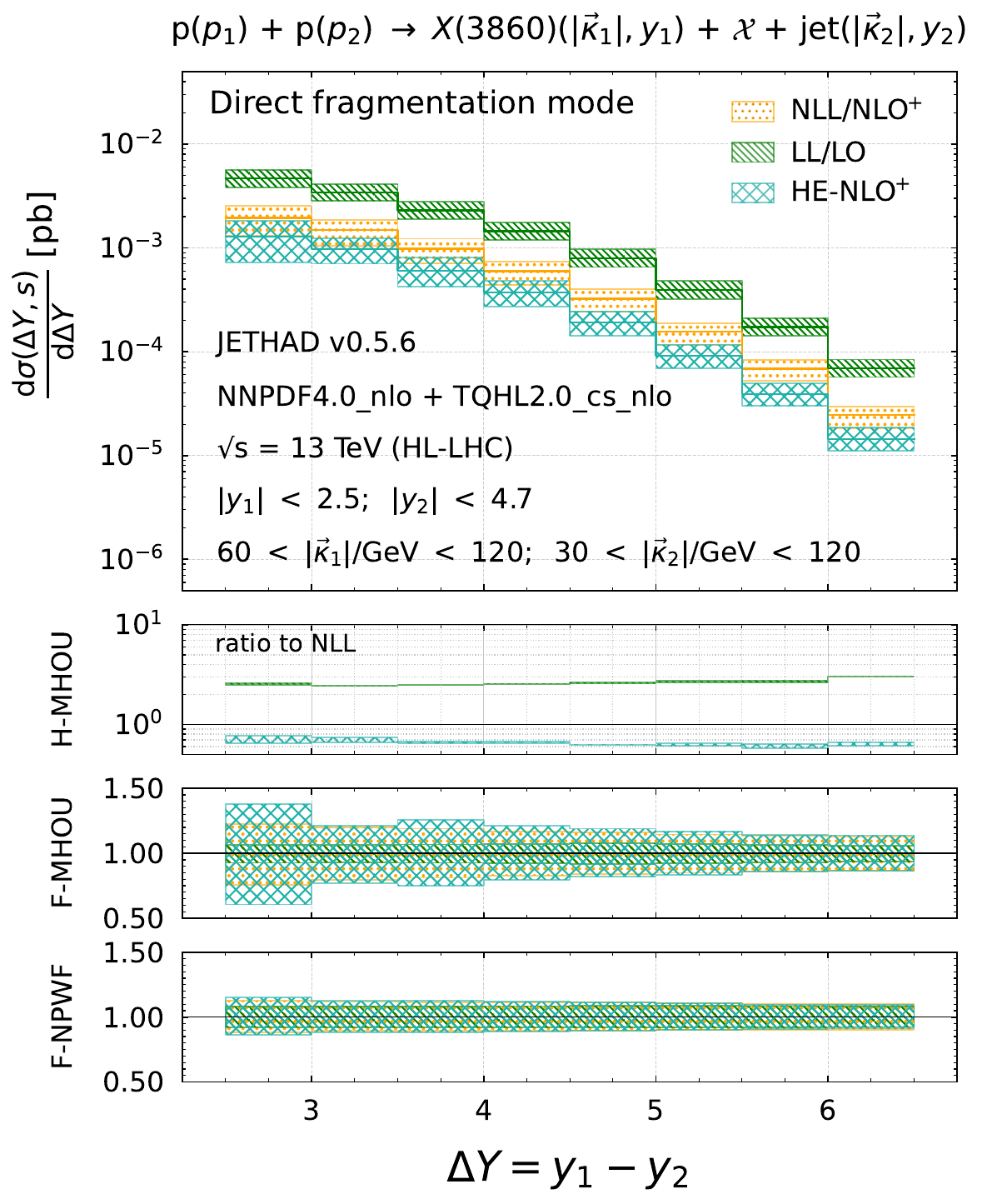}
   \hspace{0.30cm}
   \includegraphics[scale=0.395,clip]{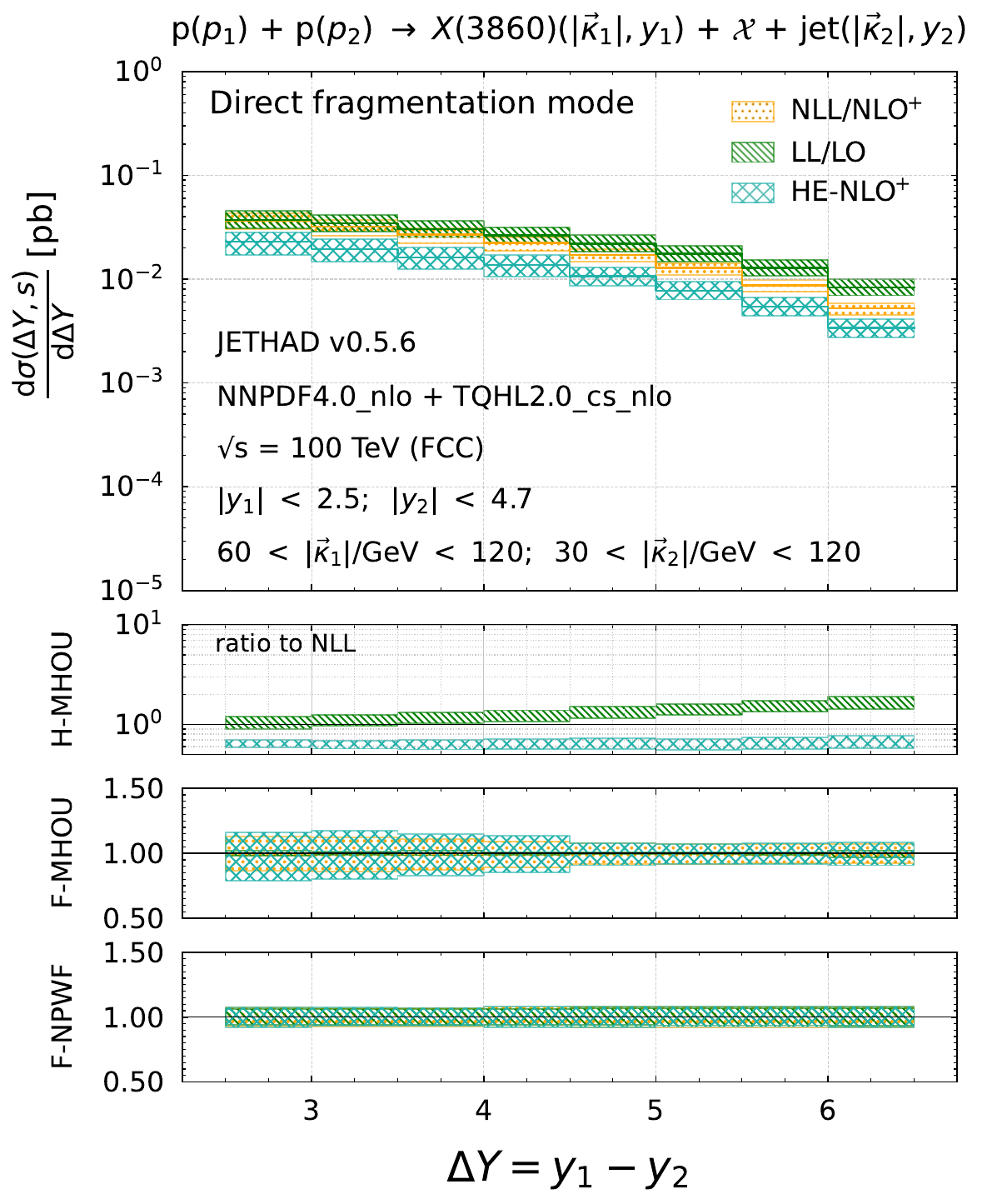}

\caption{Rapidity-differential rates for semi-inclusive $X(3860)$ plus jet production at the 13~TeV HL-LHC (left) and the 100~TeV nominal FCC (right).
Predictions are given at $\NLLp$, $\LL$, and $\HENLOp$ accuracy.
The upper panels report the total uncertainty bands, obtained by combining H-MHOU, F-MHOU, F-NPWF, and numerical integration uncertainties.
The lower panels display, from top to bottom: $(i)$ the ratios of the $\LL$ and $\HENLOp$ predictions to the $\NLLp$ result, including H-MHOU variations only; $(ii)$ the F-MHOU uncertainty band; and $(iii)$ the F-NPWF uncertainty band, both normalized to their respective central predictions.}

\label{fig:I_X36}
\end{figure*}

\begin{figure*}[!t]
\centering

   \hspace{0.00cm}
   \includegraphics[scale=0.395,clip]{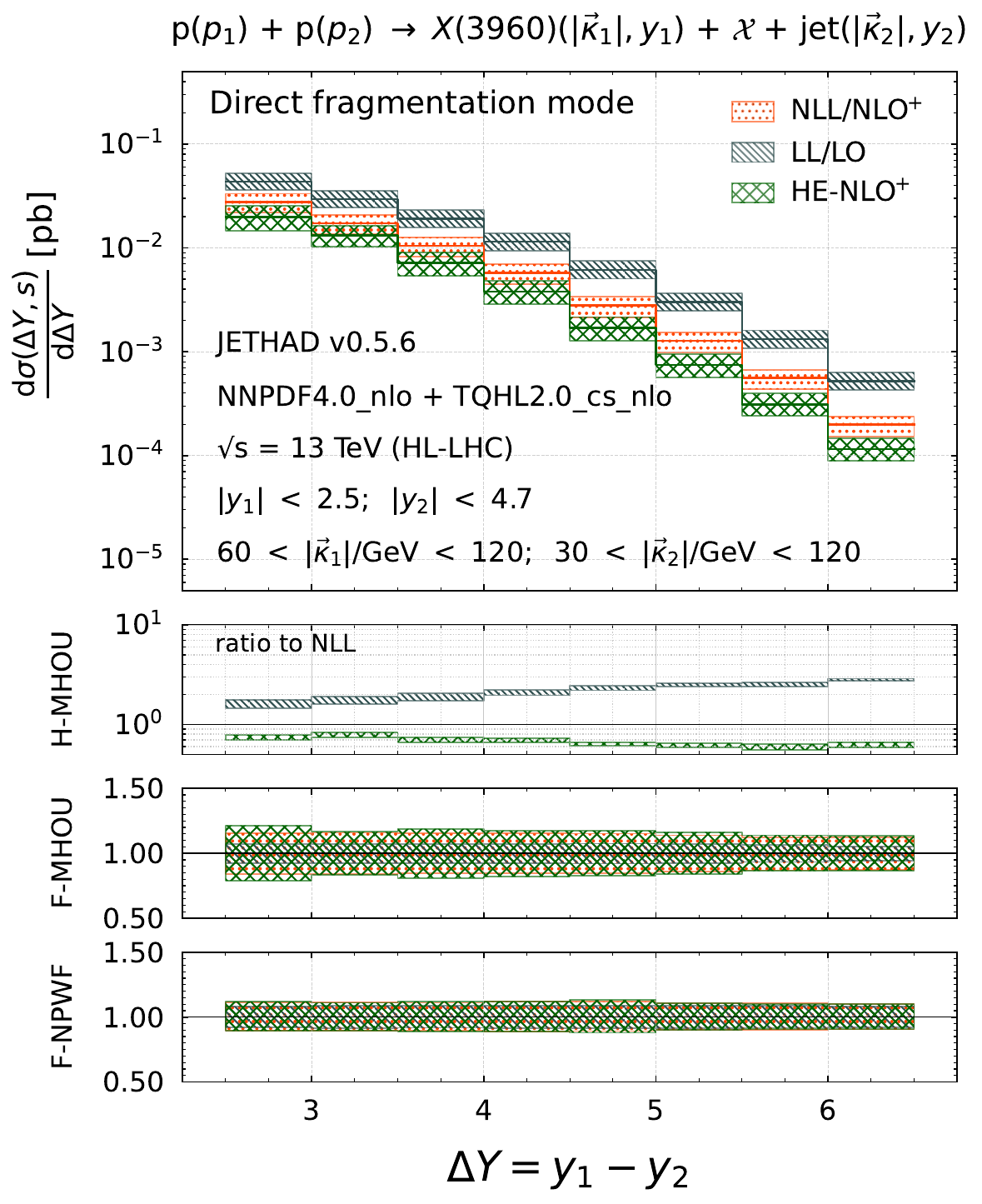}
   \hspace{0.30cm}
   \includegraphics[scale=0.395,clip]{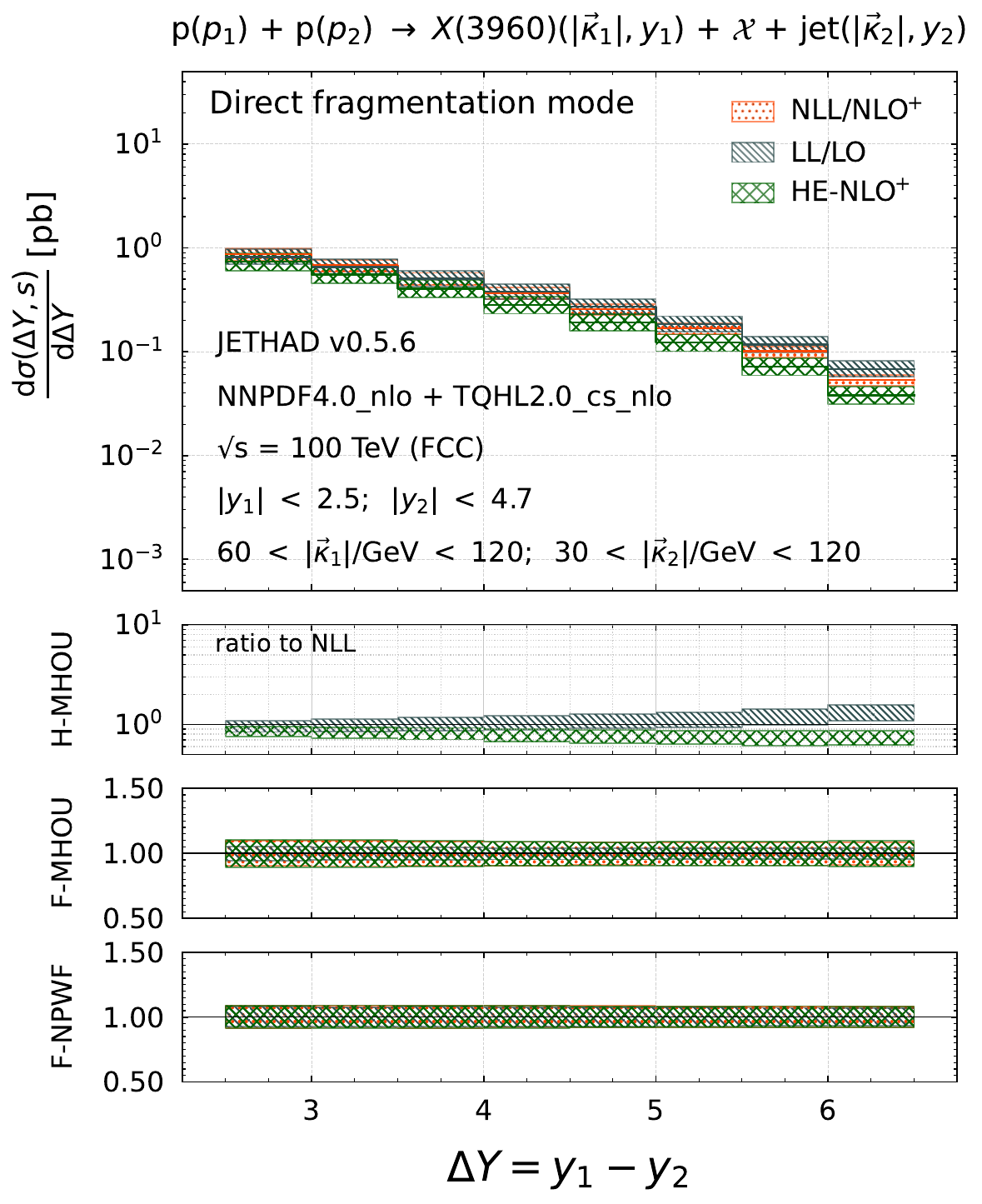}

\caption{Rapidity-differential rates for semi-inclusive $X(3960)$ plus jet production at the 13~TeV HL-LHC (left) and the 100~TeV nominal FCC (right).
Predictions are given at $\NLLp$, $\LL$, and $\HENLOp$ accuracy.
The upper panels report the total uncertainty bands, obtained by combining H-MHOU, F-MHOU, F-NPWF, and numerical integration uncertainties.
The lower panels display, from top to bottom: $(i)$ the ratios of the $\LL$ and $\HENLOp$ predictions to the $\NLLp$ result, including H-MHOU variations only; $(ii)$ the F-MHOU uncertainty band; and $(iii)$ the F-NPWF uncertainty band, both normalized to their respective central predictions.}

\label{fig:I_X39}
\end{figure*}

\begin{figure*}[!t]
\centering

   \hspace{0.00cm}
   \includegraphics[scale=0.395,clip]{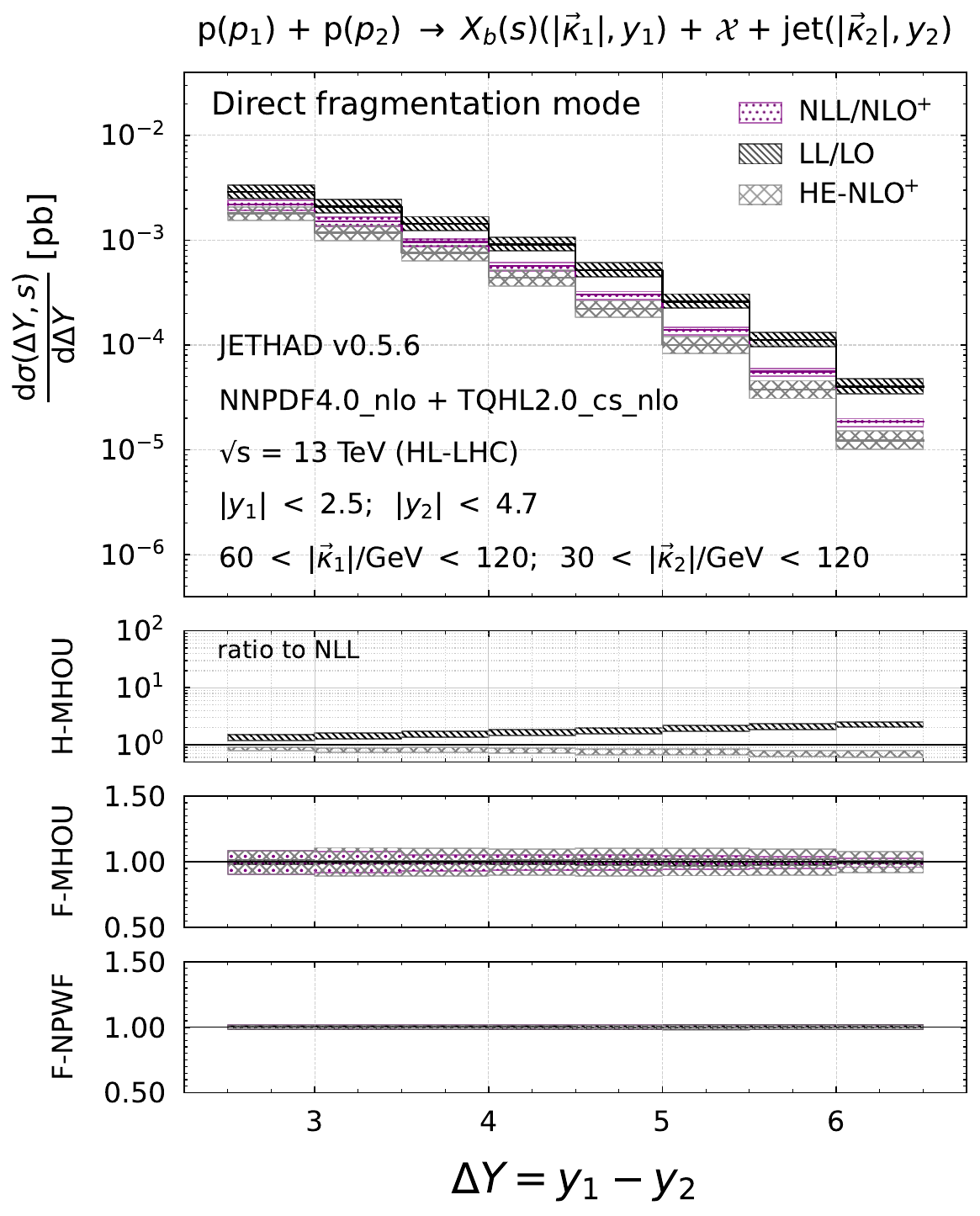}
   \hspace{0.30cm}
   \includegraphics[scale=0.395,clip]{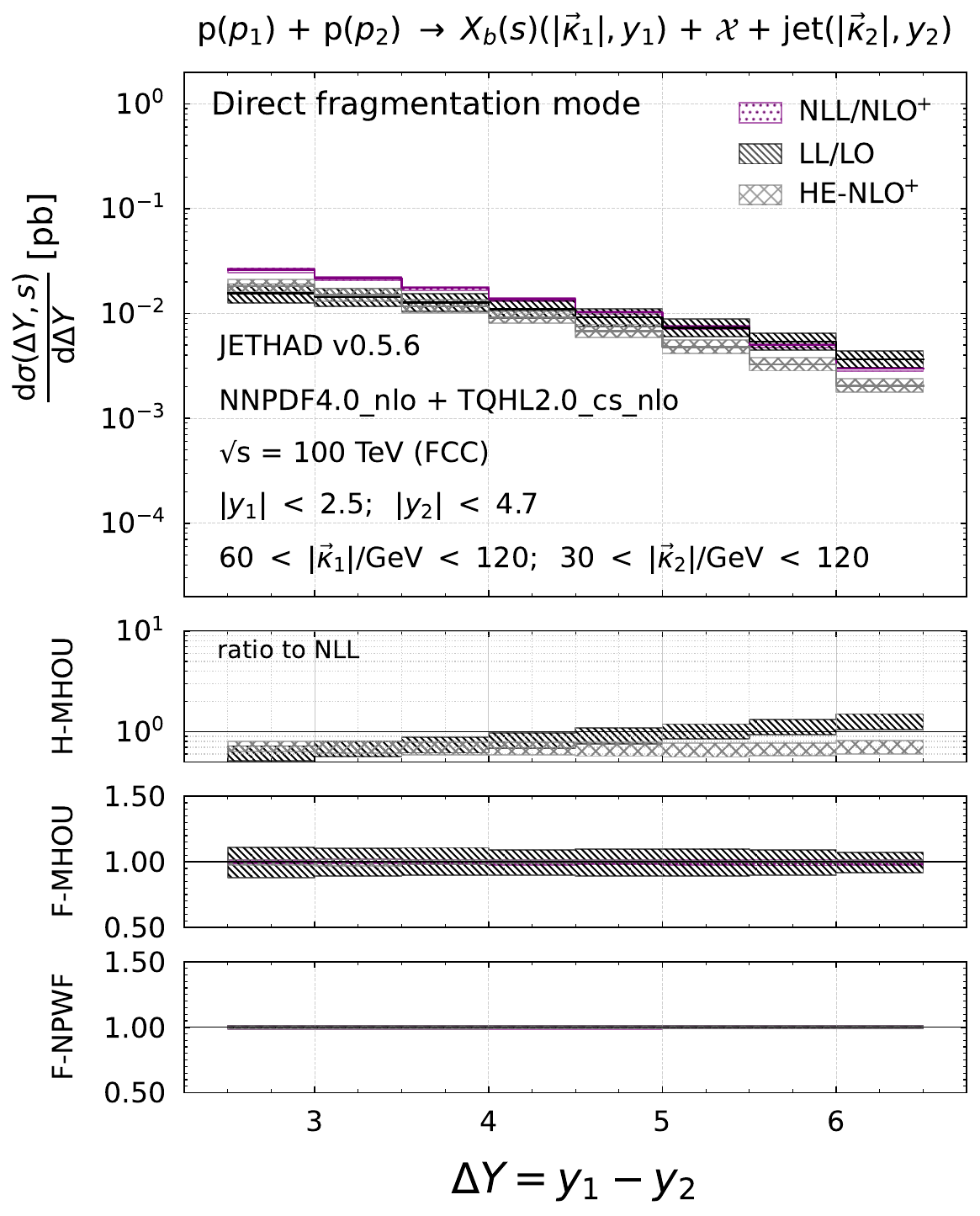}

\caption{Rapidity-differential rates for semi-inclusive $X_b(s)$ plus jet production at the 13~TeV HL-LHC (left) and the 100~TeV nominal FCC (right).
Predictions are given at $\NLLp$, $\LL$, and $\HENLOp$ accuracy.
The upper panels report the total uncertainty bands, obtained by combining H-MHOU, F-MHOU, F-NPWF, and numerical integration uncertainties.
The lower panels display, from top to bottom: $(i)$ the ratios of the $\LL$ and $\HENLOp$ predictions to the $\NLLp$ result, including H-MHOU variations only; $(ii)$ the F-MHOU uncertainty band; and $(iii)$ the F-NPWF uncertainty band, both normalized to their respective central predictions.}

\label{fig:I_Xb7}
\end{figure*}

\textbf{Figures~\ref{fig:I_X36}, \ref{fig:I_X39}, and~\ref{fig:I_Xb7}} present the rapidity-differential rates for the three hidden-heavy scalar tetraquark states considered in this work.
Results are shown for both the 13~TeV HL-LHC and the 100~TeV nominal FCC at $\NLLp$, $\LL$, and $\HENLOp$ accuracy. 
Besides the central predictions, the figures provide a complete decomposition of the theoretical uncertainty budget. 
The upper panels display the total uncertainty bands, whereas the lower panels separately quantify the H-MHOU, F-MHOU, and F-NPWF contributions, thereby allowing the relative importance of the different uncertainty sources to be assessed.

A common feature emerging from Figure~\ref{fig:I_X36}~to~\ref{fig:I_Xb7} is the monotonic suppression of the rapidity-differential rates as the tetraquark-jet rapidity interval increases.
This behavior reflects the competition between two opposite mechanisms.
On the one hand, the high-energy evolution enhances the cross section through the resummation of high-energy logarithms, whose impact becomes increasingly important at large rapidity separations.
On the other hand, the convolution with proton PDFs and {\tt TQHL2.0} FFs progressively reduces the available longitudinal phase space as $\DY$ grows.
Within the kinematic domain explored in this work, the phase-space suppression dominates over the high-energy-resummation enhancement, yielding smoothly decreasing rapidity spectra for all hidden-heavy scalar tetraquark states.

A substantial increase in the overall normalization is observed when moving from the HL-LHC to the nominal FCC.
For all three tetraquark species, the predicted cross sections increase by roughly one order of magnitude throughout most of the explored rapidity range, while preserving the same qualitative dependence on $\DY$.
The enhanced partonic luminosities available at $\sqrt{s}=100$~TeV significantly enlarge the accessible semi-hard phase space, leading not only to larger production rates but also to a wider kinematic region where high-energy dynamics can be investigated.
These features further reinforce the role of future hadron colliders as precision laboratories for semi-inclusive studies of exotic heavy-hadron production.

The comparison among the three hidden-heavy scalar tetraquark states reveals a clear dependence of the production rates on the flavor content of the produced system.
Among the considered states, $X(3960)$ exhibits the largest cross sections over the entire explored rapidity range, whereas the $X(3860)$ and especially the $X_b(s)$ state exhibit smaller production rates.
Although the overall normalizations differ substantially, all three states display remarkably similar $\DY$ dependence.
This behavior indicates that the rapidity spectra are largely shaped by the same underlying high-energy dynamics, while the overall production rates are mainly controlled by the interplay between the FFs, heavy-flavor kinematics, and the corresponding partonic luminosities.

The first ancillary panels quantify the impact of high-energy resummation by comparing the $\LL$ and $\HENLOp$ predictions with the $\NLLp$ baseline.
A consistent perturbative hierarchy is observed for all collider energies and tetraquark states.
The $\LL$ predictions systematically exceed the corresponding $\NLLp$ results, showing that next-to-leading logarithmic corrections provide a substantial stabilization of the resummed series.
By contrast, the $\HENLOp$ predictions remain considerably closer to the $\NLLp$ reference throughout the explored rapidity range, confirming the internal consistency of the hybrid factorization framework and indicating that the dominant high-energy effects are already captured by the matched $\NLLp$ description.

The second and third ancillary panels isolate the fragmentation-related uncertainty sources introduced in the {\tt TQHL2.0} sets.
Both F-MHOU and F-NPWF uncertainty bands remain relatively narrow over the full rapidity interval and display only a weak dependence on $\DY$, indicating that the perturbative evolution and the non-perturbative modeling of the FFs are both under good theoretical control.
Their nearly flat behavior across the explored rapidity interval indicates that these uncertainty sources mainly affect the overall normalization rather than the shape of the distributions.
A clear hierarchy among uncertainty sources emerges.
The dominant contribution to the total uncertainty originates from H-MHOUs, whereas F-MHOUs induce only moderate variations and F-NPWF effects remain comparatively small.
Consequently, the uncertainty envelopes displayed in the upper panels are driven primarily by the perturbative high-energy sector, while fragmentation-related effects provide subleading corrections to the overall theoretical error budget.

Overall, the {\tt TQHL2.0} predictions exhibit a remarkably stable phenomenological pattern across the three hidden-heavy scalar tetraquark states and both collider energies.
The rapidity spectra are primarily driven by the high-energy perturbative dynamics, while remaining only mildly affected by fragmentation-related uncertainties.
These results therefore establish the phenomenological baseline for the {\tt TQHL2.0} functions. 
The following subsection exploits this phenomenological baseline to compare the direct and diquark fragmentation modes on equal footing, thereby quantifying the sensitivity of rapidity observables to the underlying microscopic formation mechanism. 
This comparison provides the first phenomenological assessment of the multimodal fragmentation paradigm introduced in the previous sections.

\subsection{Sensitivity to microscopic formation mechanisms}
\label{ssec:I-comp}

The phenomenological baseline established in the previous subsection naturally enables a direct assessment of the sensitivity of rapidity observables to the microscopic formation mechanism underlying hidden-heavy scalar tetraquark production. 
Within the multimodal {\tt TQHL2.0} description, the same physical state can be generated through alternative initial-scale fragmentation configurations while undergoing an identical perturbative QCD evolution.
This feature makes it possible to assess, within a common perturbative environment, the sensitivity of collider predictions to the distinct non-perturbative formation dynamics encoded in the direct and diquark fragmentation modes.

To quantify this sensitivity, we consider the ratio of the rapidity-differential rates defined in Equation~\ref{obs:I}, evaluated at fixed rapidity interval $\DY$ and center-of-mass energy $\sqrt{s}$ for the two fragmentation modes. 
Because both calculations share the same hard-scattering dynamics, parton distributions, kinematic selections, and heavy-flavor evolution, the ratio largely reduces common perturbative, kinematic, and luminosity effects. 
It therefore provides a particularly sensitive observable for assessing the phenomenological consequences of the alternative microscopic formation scenarios encoded in the initial-scale FFs.
In this sense, the comparison offers a quantitative probe of how different model-driven fragmentation inputs propagate to collider observables within the multimodal construction introduced in Section~\ref{sec:FFs}.

The same kinematic selections and rapidity acceptance adopted in the previous subsection are employed throughout this analysis. 
Likewise, the rapidity-differential rates are evaluated in uniform bins of width $\DY = 0.5$, ensuring a consistent comparison between the direct and diquark fragmentation modes.

Preliminary numerical studies show that the direct-to-diquark ratios obtained at $\HENLOp$ accuracy are very similar to their $\NLLp$ counterparts. 
Therefore, the following discussion is restricted to the $\NLLp$ case, which already provides a representative characterization of the sensitivity to the underlying microscopic formation mechanism.

\begin{figure*}[!t]
\centering

   \hspace{0.00cm}
   \includegraphics[scale=0.395,clip]{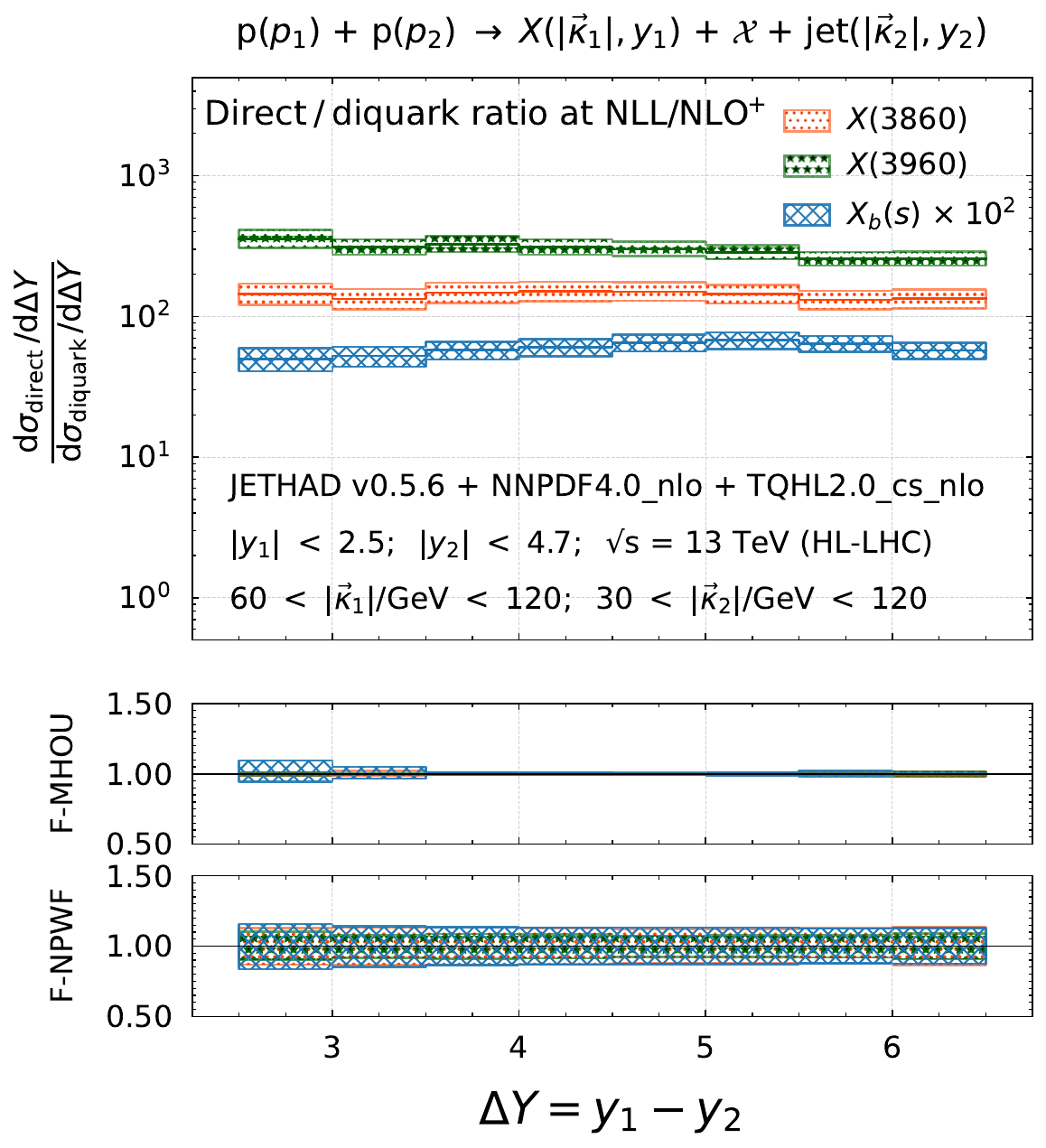}
   \hspace{0.30cm}
   \includegraphics[scale=0.395,clip]{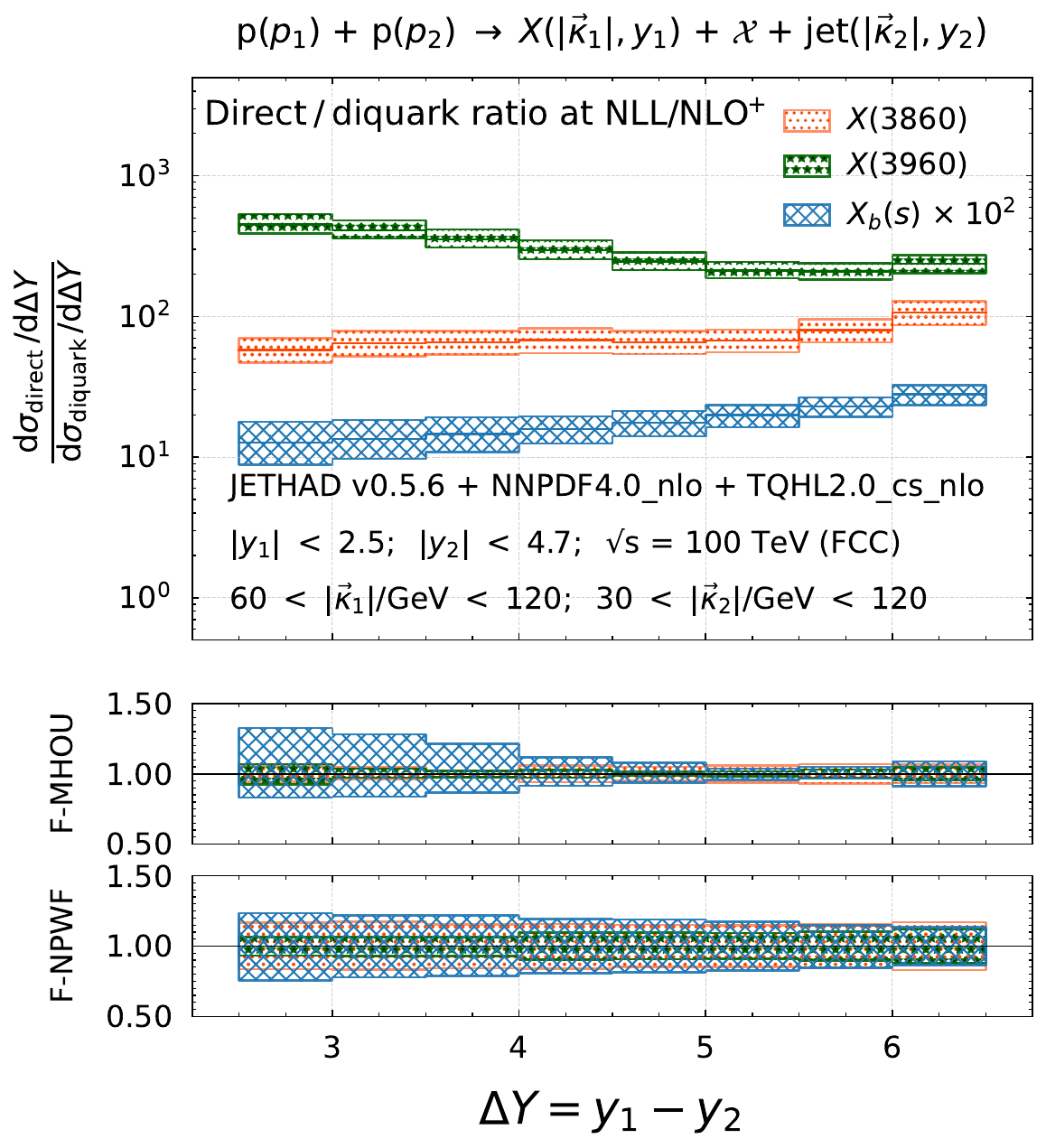}

\caption{Direct-to-diquark ratios of the rapidity-differential rates for $X(3860)$, $X(3960)$, and $X_b(s)$ production in association with a light jet at $\NLLp$ accuracy.
Results are shown for the 13~TeV HL-LHC (left) and the 100~TeV nominal FCC (right).
The ratios provide enhanced sensitivity to the microscopic formation scenario while reducing common perturbative, kinematic, and parton-luminosity effects.
The upper panels display the central ratios together with the total uncertainty bands, obtained by combining H-MHOU, F-MHOU, F-NPWF, and numerical-integration uncertainties.
The two lower ancillary panels show the F-MHOU and F-NPWF uncertainty bands, respectively, both normalized to their respective central predictions.}

\label{fig:I_R-mdl_NLL}
\end{figure*}

\textbf{Figure~\ref{fig:I_R-mdl_NLL}} presents the direct-to-diquark ratios of the rapidity-differential rates at $\NLLp$ accuracy for the 13~TeV HL-LHC (left) and the 100~TeV nominal FCC (right).
The upper panels display the central ratios together with the corresponding total uncertainty bands, which include the effects of hard-scale variations (H-MHOUs) together with the fragmentation-related F-MHOUs and F-NPWF uncertainties. 
The ancillary panels separately display the latter two contributions in order to highlight the genuine fragmentation-induced effects.
These ratios provide a particularly sensitive probe of the dependence on the microscopic formation scenario, while substantially reducing the impact of the common normalization effects discussed in the previous subsection.

Since the considered theoretical variations do not represent statistical uncertainties but alternative realizations of the theoretical prediction, the uncertainty bands for the direct-to-diquark ratio are not obtained through analytical error propagation.
The ratio is recomputed for each theoretical variation, including hard-scale variations and FF replicas, and the uncertainty band is subsequently constructed from the resulting ensemble of ratios. 
This procedure preserves the full correlation between numerator and denominator and naturally accounts for the partial cancellation of common theoretical systematics.

Figure~\ref{fig:I_R-mdl_NLL} reflects the markedly different
direct-to-diquark hierarchies already emerging at the FF level in
Figures~\ref{fig:FFs-z_X36}--\ref{fig:FFs-z_Xb7}.
For the hidden-charm states, the constituent-charm FF in the direct
mode is substantially larger than its scalar-diquark counterpart.
This hierarchy is inherited by the gluon FF generated through
perturbative evolution, with the direct gluon-fragmentation channel
remaining significantly enhanced over the scalar-diquark one.
Accordingly, the $X(3860)$ and $X(3960)$ channels exhibit
direct-to-diquark ratios well above unity, with the largest separation
observed for the $X(3960)$ state.

A qualitatively different pattern emerges for $X_b(s)$.
At the level of the constituent-bottom input, the direct and
scalar-diquark FFs are of comparable order of magnitude.
Furthermore, the sequential nature of the scalar-diquark mechanism
leads to a softer longitudinal-momentum distribution, shifted toward
lower $z$ with respect to the direct configuration.
After perturbative evolution, this different initial-scale pattern
results in a gluon FF that is larger in the scalar-diquark mode than
in the direct one over the phenomenologically relevant
longitudinal-momentum region.

This inversion acquires enhanced phenomenological relevance in proton-proton collisions, where the evolved gluon FF enters the hadronic prediction through convolution with the gluon distribution of the proton.
The large gluon partonic luminosity in the kinematic region explored here enhances the phenomenological weight of this channel, thereby allowing the hierarchy already present in the evolved gluon FFs to be efficiently transmitted to the rapidity-differential rates.
This explains why the scalar-diquark mode becomes larger than the direct one for $X_b(s)$ within the adopted setup.
We stress that the $X_b(s)$ curves in Figure~\ref{fig:I_R-mdl_NLL} are multiplied by a factor $10^2$ for visualization purposes; the corresponding physical direct-to-diquark ratios therefore lie below unity.
This inversion should not be interpreted as a universal preference for scalar-diquark over direct production, but rather as a state-dependent consequence of the fragmentation inputs adopted in the present model and of their subsequent perturbative evolution.

The dependence on the collider energy remains comparatively mild. 
The transition from the HL-LHC to the FCC modifies the absolute magnitude of the ratios only moderately while preserving the same ordering among the three hidden-heavy tetraquark states. 
This behavior indicates that the sensitivity to the microscopic formation scenario is primarily driven by the fragmentation dynamics encoded in the adopted initial-scale FFs rather than by the available center-of-mass energy.

The ancillary panels provide additional insight into the origin of the residual theoretical uncertainties. 
Since the numerator and denominator of the direct-to-diquark ratio share the same perturbative hard-scattering factor, proton PDFs, and heavy-flavor evolution, fragmentation-scale variations induce a substantial cancellation of the corresponding F-MHOU uncertainties. This cancellation is particularly effective for the hidden-charm states and remains significant over the entire rapidity range. 
By contrast, the F-NPWF uncertainties originate from genuinely different nonperturbative wave-function models entering the direct and scalar-diquark initial conditions. 
Their effects therefore cancel less efficiently, leading to the broader uncertainty bands observed in the lower ancillary panels.
These bands quantify the variations included in the present uncertainty prescription and should not be interpreted as exhausting the model dependence associated with the non-perturbative normalization of the two formation scenarios.
A dedicated study of the dependence on the effective diquark scale $\Lambda_{\mathcal D}$, which controls the normalization of the diquark contribution and thereby affects the relative normalization of the two fragmentation mechanisms, is presented in Appendix~\ref{app:hadronic-parameters}.

A partial exception is observed for the $X_b(s)$ channel at the FCC, where the F-MHOU band becomes visibly larger. 
This behavior is consistent with the qualitatively different balance between the direct and scalar-diquark fragmentation channels in the hidden-bottom sector. 
Since their constituent-bottom inputs are of comparable magnitude and their subsequent evolution leads to a reversed hierarchy in the gluon channel, perturbative variations can more efficiently modify their relative balance than in the strongly hierarchical hidden-charm cases. 
The corresponding cancellation in the ratio is therefore less effective, resulting in the larger residual F-MHOU uncertainty.

Taken together, these results show that direct-to-diquark ratios constitute particularly sensitive observables for assessing the phenomenological consequences of alternative microscopic formation scenarios.
Owing to the strong cancellation of common perturbative, kinematic, and luminosity effects, their residual dependence is predominantly controlled by the state-driven fragmentation inputs encoded in the {\tt TQHL2.0} sets.
Rather than providing a model-independent discrimination between formation mechanisms, these ratios quantify how distinct microscopic hypotheses, implemented as alternative model-driven fragmentation inputs and evolved within the same perturbative environment, propagate to measurable collider observables. They therefore provide a promising phenomenological probe for future experimental investigations of hidden-heavy scalar tetraquark formation and, once suitable data become available, for constraining the corresponding non-perturbative fragmentation inputs.

\section{Conclusions}
\label{sec:conclusions}

We have presented {\tt TQHL2.0}, a new generation of multimodal, collinear FFs for hidden-heavy scalar tetraquarks based on the leading-power fragmentation formalism and consistently evolved within the {\tt HF-NRevo} evolution setup. 
Building upon the previous {\tt TQHL1.1} release, the present construction introduces a state-driven description of hidden-heavy tetraquark production, where alternative microscopic formation mechanisms are associated with the internal structure of the produced hadron and can be investigated within a common perturbative QCD environment.

A central element of the present work is the construction of a unified multimodal fragmentation description based on two complementary production mechanisms. 
The direct mode describes the fragmentation of a heavy quark into a compact hidden-heavy tetraquark through a Suzuki-inspired approach, whereas the scalar-diquark mode implements a sequential fragmentation mechanism driven by the formation of an intermediate heavy-light scalar diquark. 
Both mechanisms are formulated using a common phenomenological strategy and consistently embedded into the same heavy-flavor evolution setup, allowing for direct comparisons between different microscopic pictures of tetraquark formation.

The resulting FFs have been employed to investigate rapidity-dependent hidden-heavy scalar tetraquark-plus-jet production at the HL-LHC and the FCC within the HyF formalism~\cite{Celiberto:2015yba,Celiberto:2017ptm,Celiberto:2020wpk}, as implemented in the {\psymJethad} computational framework~\cite{Celiberto:2020wpk,Celiberto:2022rfj}.

The phenomenological description has been further extended by introducing, for the first time in this class of hidden-heavy systems, a systematic treatment of both perturbative and nonperturbative fragmentation uncertainties. 
Perturbative F-MHOUs are estimated through variations of the initial renormalization and factorization scales, while F-NPWF effects are quantified through controlled variations of the intrinsic transverse-momentum parameter entering the nonperturbative wave-function model. 
The resulting replica construction provides a unified uncertainty-aware determination of the {\tt TQHL2.0} FFs.

The state-by-state analysis performed for the representative scalar tetraquarks $X(3860)$, $X(3960)$, and $X_b(s)$ shows that, within the model inputs adopted here, the relative importance of the direct and scalar-diquark fragmentation mechanisms depends sensitively on the internal quark composition of the produced hadron. 
While the direct mechanism dominates the hidden-charm sector, the scalar-diquark contribution becomes significantly more competitive for hidden-bottom tetraquarks. 
This behavior naturally propagates to hadronic observables, where rapidity-differential production ratios remain sensitive to alternative microscopic formation scenarios after perturbative evolution and convolution with the proton structure. 
These results illustrate how distinct model-driven fragmentation inputs can lead to quantitatively different collider predictions and therefore provide a basis for their future phenomenological assessment once suitable experimental data become available.

Several natural extensions of the {\tt TQHL2.0} program can now be envisaged.
On the theoretical side, the multimodal construction can be straightforwardly extended to additional hidden-heavy scalar tetraquark candidates as new experimental information on their spectroscopy becomes available.
A more challenging, yet phenomenologically essential, development concerns the construction of multimodal FFs for hidden-heavy axial-vector tetraquarks, most notably the $X(3872)$.
Owing to its unique experimental status and the rapidly growing body of precision measurements, this state will provide a particularly stringent benchmark for confronting multimodal fragmentation models with collider data.
Beyond compact multiquark configurations, future developments may also explore the extension of the state-driven fragmentation picture to tetraquark candidates with predominantly hadronic molecular components~\cite{Bignamini:2009sk,Artoisenet:2009wk,Sabelli:2011ada}, thereby broadening the applicability of the present approach to alternative realizations of exotic hadron structure.

An important longer-term objective is to evolve this model-driven strategy toward data-constrained multimodal FF determinations.
The experimental information required for such an analysis is not yet available for the scalar states considered here.
The $X(3860)$ has been observed in the exclusive process $e^+e^-\to J/\psi D\bar D$, while the $X(3960)$ has been identified through an amplitude analysis of the $B^+\to D_s^+D_s^-K^+$ decay~\cite{Belle:2017egg,LHCb:2022aki}.
These measurements provide important information on the spectroscopy of the corresponding states, but do not yet supply the prompt high-transverse-momentum differential cross sections required for a fragmentation-based determination.

The situation is already more advanced for the $X(3872)$.
CMS and ATLAS have measured its prompt production differentially in transverse momentum in proton-proton
collisions~\cite{CMS:2013fpt,ATLAS:2016kwu}, providing precisely the type of experimental information that can eventually be exploited to constrain model-driven fragmentation inputs.
Such measurements motivate a future transition from the present model-driven construction toward data-constrained multimodal FF determinations, in which the nonperturbative parameters and the relative phenomenological weight of alternative formation modes could be constrained directly by collider data.
In this perspective, the {\tt TQHL2.0} sets should be regarded as model-driven boundary conditions for such a future program rather than as data-extracted FFs: their present role is to translate explicit microscopic formation hypotheses into quantitative, evolution-ready fragmentation inputs and corresponding collider predictions.

Beyond hadron colliders, the present approach naturally lends itself to future studies at forthcoming lepton-hadron facilities. 
In particular, the Electron-Ion Collider (EIC)~\cite{AbdulKhalek:2021gbh,Khalek:2022bzd,Abir:2023fpo} offers a unique environment in which heavy-flavor fragmentation can be investigated with unprecedented precision and reduced hadronic backgrounds. 
The extension of the {\tt TQHL2.0} formalism to semi-inclusive electron-proton collisions therefore represents a promising opportunity to connect exotic-hadron spectroscopy, heavy-flavor fragmentation, and hadron structure within a common precision-QCD description.

Together, the results presented in this work show that multimodal fragmentation provides a flexible and systematically improvable approach to the phenomenology of hidden-heavy tetraquarks. 
They further illustrate that alternative microscopic formation hypotheses can leave distinct signatures in the resulting state-dependent fragmentation patterns and collider observables. 
We expect that this state-driven fragmentation strategy will provide a valuable theoretical basis for the interpretation of future measurements at the HL-LHC, the FCC, the EIC, and other next-generation experimental facilities.

\section*{Acknowledgements}
The author thanks M.~Bonvini, M.~Cacciari, A.~Papa, and A.~Pilloni for insightful discussions. 
This work was supported by the Atracción de Talento Grant No.~2022-T1/TIC-24176 from the Comunidad de Madrid (Spain).

\section*{Conflict of Interest}
\label{sec:conflict_interest}

The author declares no conflict of interest.

\section*{Data availability}
\label{sec:data_availability}

The {\tt TQHL2.0} collinear FFs~\cite{Celiberto:2026_TQHL20} for hidden-heavy scalar tetraquarks are publicly available at
\url{https://github.com/FGCeliberto/Collinear_FFs/}. They are distributed in LHAPDF format together with the full replica set.

\begin{appendices}

\counterwithin{equation}{section}
\counterwithin{figure}{section}
\counterwithin{table}{section}

\section{Analytical fragmentation functions}
\label{app:analytic_FFs}

This appendix collects the analytical ingredients entering the direct-fragmentation component of the {\tt TQHL2.0} sets introduced in Section~\ref{ssec:FFs-Q-comp}. 
For completeness, the explicit expressions of the initial-scale FFs together with all the analytical functions entering its definition, including the normalization factors, auxiliary functions, and coefficient functions, are reported below.

\subsection{Direct-fragmentation input}
\label{app:direct-FF}

Starting from the direct-like initial-scale FF given in Equation~\eqref{XQq_FF_initial-scale_Q_drt}, we provide below the explicit expressions of its normalization factor, auxiliary functions, and dimensionless coefficient functions.

The normalization factor entering Equation~\eqref{XQq_FF_initial-scale_Q_drt} is given by
\begin{equation}
 \label{XQq_FF_initial-scale_Q_N_drt}
 {\mathcal N^{(Q)}_{\rm [direct]}} \, = \,
 \left\{
 128 \, \pi^2 \,
 f^{(X)}_{\rm [direct]} \,
 C_F \,
 \left[\alpha_s\!\left(2\mu_X+m_Q\right)\right]^2
 \right\}^{2}
 \,,
\end{equation}
where
\begin{equation}
 \label{XQq_mu_X_drt}
 \mu_X = m_Q + m_{q}
 \,.
\end{equation}
Here, $f^{(X)}_{\rm [direct]}$ denotes the effective non-perturbative normalization parameter associated with the compact tetraquark wave function in the Suzuki-inspired fragmentation framework. 
The color factor is $C_F=(N_c^2-1)/(2N_c)$, whereas $m_c=1.5$~GeV and $m_b=4.9$~GeV denote the charm- and bottom-quark masses, respectively.
Then, $q=u,d,s$ labels the light-flavor constituent of the hidden-heavy tetraquark.

The auxiliary function appearing in the denominator of Equation~\eqref{XQq_FF_initial-scale_Q_drt} is defined as
\begin{equation}
 \label{XQq_FF_initial-scale_Q_Xi_drt}
 \Xi^{(Q,q)}_{\rm [direct]}(z) \,=\,
 \frac{{\mathcal F}_{\rm [direct]}^{(Q,q)}(z)}
 {\mu_X^2 \, m_Q^5 \, m_{q}}
 \;,
\end{equation}
with
\begin{equation}
\begin{split}
 \label{XQq_FF_initial-scale_Q_F_drt}
 {\mathcal F}_{\rm [direct]}^{(Q,q)}(z)
 &\,=\,
 \left\{
 \left[(2-z)m_Q+2m_{q}\right]^2
 + z^2 \vqTTa
 \right\}
 \\[0.10cm]
 &\times
 \left\{
 \left[(2-z)m_Q+(1-z)m_{q}\right]^2
 + z^2 \vqTTa
 \right\}^{2}
 \\[0.15cm]
 &\times
 \left\{
 4(1-z)\mu_X^2
 + z^2\left(m_Q^2+\vqTTa\right)
 \right\}
 \,.
\end{split}
\end{equation}
The normalization adopted in Equation~\eqref{XQq_FF_initial-scale_Q_Xi_drt} ensures that all coefficient functions
$\rho_{l,\,{\rm [direct]}}^{(Q,q)}(z)$ are dimensionless.

The longitudinal dependence of the direct-fragmentation input is entirely
encoded in the coefficient functions
$\rho_{l,\,{\rm [direct]}}^{(Q,q)}(z)$ entering
Equation~\eqref{XQq_FF_initial-scale_Q_drt}. Their explicit expressions are
reported below, where the compact notation
${\cal R}_{q/Q}\equiv m_q/m_Q$ has been introduced:

\begin{equation}
\begin{split}
 \label{XQq_FF_initial-scale_Q_rho_0_drt}
 \rho_{0,\,{\rm [direct]}}^{(Q,q)}(z)
 &\,=\,
 32\, {\cal R}_{q/Q}^6\, (2 - 3 z + z^3)
 -
 64\, {\cal R}_{q/Q}^5\, (6 - 10 z + 3 z^2 + z^3)
 \\[0.15cm]
 &\,+\,
 8\, {\cal R}_{q/Q}^4\, (-120 + 236 z - 158 z^2
 +
 42 z^3 - 6 z^4 + z^5)
 \\[0.15cm]
 &\,+\,
 16\, {\cal R}_{q/Q}^3\, (-80 + 192 z - 196 z^2
 +
 98 z^3 - 24 z^4 + 3 z^5)
 \\[0.15cm]
 &\,-\,
 2\, {\cal R}_{q/Q}^2\, (480 - 1424 z + 1872 z^2
 -
 1232 z^3 + 422 z^4 - 71 z^5 + 6 z^6)
 \\[0.15cm]
 &\,-\,
 4\, {\cal R}_{q/Q}\, (96 - 352 z + 544 z^2
 -
 424 z^3 + 182 z^4 - 40 z^5 + 3 z^6)
 \\[0.15cm]
 &\,-\,
 (4 - 2 z + z^2) (4 - 8 z + 3 z^2)^2
 \;,
\end{split}
\end{equation}

\begin{equation}
\begin{split}
 \label{XQq_FF_initial-scale_Q_rho_1_drt}
 \rho_{1,\,{\rm [direct]}}^{(Q,q)}(z)
 &\,=\,
 -8\, {\cal R}_{q/Q}^4\, (-6 + 6 z - 6 z^2 + z^3)
 -
 16\, {\cal R}_{q/Q}^3\, (-12 + 14 z - 12 z^2 + 3 z^3)
 \\[0.15cm]
 &\,+\,
 4\, {\cal R}_{q/Q}^2\, (72 - 112 z + 102 z^2 - 37 z^3 + 6 z^4)
 \\[0.15cm]
 &\,+\,
 8\, {\cal R}_{q/Q}\, (24 - 52 z + 54 z^2 - 22 z^3 + 3 z^4)
 \\[0.15cm]
 &\,+\,
 48 - 144 z + 168 z^2 - 84 z^3 + 19 z^4
 \;,
\end{split}
\end{equation}

\begin{equation}
\begin{split}
 \label{XQq_FF_initial-scale_Q_rho_2_drt}
 \rho_{2,\,{\rm [direct]}}^{(Q,q)}(z)
 &\,=\,
 6\, {\cal R}_{q/Q}^2\, (2 - z + 2 z^2)
 +
 4\, {\cal R}_{q/Q}\, (6 - 4 z + 3 z^2)
 +
 12 - 18 z + 11 z^2
 \;,
\end{split}
\end{equation}
and
\begin{equation}
\begin{split}
 \label{XQq_FF_initial-scale_Q_rho_3_drt}
 \rho_{3,\,{\rm [direct]}}^{(Q,q)}(z)
 \,=\,
 1
 \;.
\end{split}
\end{equation}

This implementation extends the original direct-fragmentation model of Reference~\cite{Nejad:2021mmp} through two methodological improvements. 
These comprise a revised determination of the overall normalization factor ${\mathcal N}^{(Q)}_{\rm [direct]}$ and an improved phenomenological prescription for the average transverse-momentum parameter $\vqTTa$.

As mentioned in Setion~\ref{ssec:FFs-Q-comp}, the 
parameter $\vqTTa$ governs the intrinsic transverse-momentum profile entering the fragmentation non-perturbative wave-function (F-NPWF) component. 
In the collinear formulation, it replaces the explicit transverse-momentum dependence through an average squared momentum and therefore acts as an effective phenomenological parameter. 
Its value cannot be predicted within the model itself and must instead be constrained through physically motivated considerations. 
As discussed in Reference~\cite{GomshiNobary:1994eq}, increasing $\vqTTa$ progressively shifts the FF peak toward smaller values of $z$, while simultaneously reducing the normalization of its bulk contribution.

The original calculation of Reference~\cite{Nejad:2021mmp} employed the choice $\vqTTa=1~{\rm GeV}^2$, interpreted as an upper estimate of the average squared transverse momentum. 
In the present analysis, we follow the phenomenological strategy first introduced for all-heavy tetraquark fragmentation in Reference~\cite{Celiberto:2024mab} and subsequently extended to hidden-heavy tetraquarks in the {\tt TQHL1.1} case~\cite{Celiberto:2024beg}. 
In those studies, $\vqTTa$ was constrained through a numerical scan requiring the heavy-quark fragmentation input to remain concentrated at moderate-to-large longitudinal momentum fractions, namely $\langle z\rangle\gtrsim0.4$.

This criterion is supported by the characteristic large-$z$ behavior of heavy-flavor fragmentation established in former, seminal studies~\cite{Suzuki:1977km,Bjorken:1977md,Kinoshita:1985mh,Peterson:1982ak,Cacciari:1993mq,Cacciari:1996wr,Cacciari:1998it}. 
For a singly heavy meson ${\cal M}_{Q,q}$ with lowest Fock configuration $|Q\bar q\rangle$, the heavy and light constituents are expected to move approximately with the same velocity, $v_Q\simeq v_q\equiv v$. 
Their momenta can therefore be written as $k_Q=z\kappa=m_Qv$ and $k_q=\Lambda_qv$, where $\Lambda_q$ denotes a hadronic scale of order $\LQCD$. Since the meson mass is dominated by the heavy-quark contribution, $m\simeq m_Q$, momentum conservation yields
\begin{equation}
 m_Qv
 \simeq
 zm_Qv+\Lambda_qv
 \;,
\end{equation}
from which one obtains the well-known estimate
\begin{equation}
 \langle z\rangle_Q
 \simeq
 1-\frac{\Lambda_q}{m_Q}
 \;.
\end{equation}
Heavy-quark fragmentation is therefore naturally enhanced at large longitudinal momentum fractions. 
This endpoint behavior also explains the pronounced sensitivity of heavy-flavor fragmentation to soft threshold logarithms.

The extension of these arguments to exotic multiquark systems is less straightforward. 
In all-heavy bound states, such as quarkonia and $\TQQ$ tetraquarks, the absence of light constituents prevents the identification of a unique soft hadronic scale governing the fragmentation dynamics, while the interplay among multiple heavy constituents makes the longitudinal momentum distribution unlikely to be determined from simple kinematic considerations alone.

Hidden-heavy tetraquarks represent an intermediate scenario. 
Their lowest Fock configuration simultaneously contains a heavy-quark pair, $Q\bar Q$, and a light-flavor pair, $q\bar q$. 
The presence of light constituents naturally favors a fragmentation pattern concentrated at moderate-to-large longitudinal momentum fractions, while the additional heavy pair introduces nontrivial binding effects that cannot be inferred from the heavy-light meson case alone. 
Consequently, the value of $\vqTTa$ is determined phenomenologically through the numerical strategy described above, leading to the central choice
\begin{equation}
 \label{eq:vqTTa_XQq}
 \vqTTa_{\QXQq}=4~{\rm GeV}^2
 \;.
\end{equation}
This value defines the central F-NPWF input adopted throughout the present analysis. 
It encodes the intrinsic transverse-momentum spread entering the F-NPWF component rather than a fundamental non-perturbative scale, while the corresponding F-NPWF uncertainty is quantified through the dedicated analysis presented in this work. 
At the same time, it preserves the expected moderate-to-large-$z$ behavior of the heavy-quark fragmentation input, consistent with the physical picture emerging from heavy-flavor fragmentation.

The phenomenological determination of the effective normalization parameter $f^{(X)}_{\rm [direct]}$, as well as of the remaining hadronic parameters adopted throughout the two initial-scale fragmentation mechanisms, is presented in Appendix~\ref{app:hadronic-parameters}.

\subsection{Diquark-fragmentation input}
\label{app:diquark-FF}

Starting from the scalar-diquark initial-scale FF introduced in Equation~\eqref{XQq_FF_initial-scale_Q_sdq}, we present below the explicit analytical expressions entering its perturbative and non-perturbative components.

The perturbative contribution describing the production of the intermediate scalar diquark follows the Suzuki-based construction of Reference~\cite{MoosaviNejad:2017rvi} and can be conveniently written as
\begin{equation}
\label{XQq_FF_initial-scale_Q-to-D_sdq}
 D_Q^{\mathcal D}(\xi)
 =
 {\mathcal N^{(Q\to{\cal D})}_{\rm [diquark]}}\,
 \frac{\xi(1-\xi)^3}
 {\left[\Xi^{(Q,q)}_{\rm [diquark]}(\xi)\right]^2}
 \sum_{l=0}^{2}
 \xi^{2l}\,
 \rho_{l,\,{\rm [diquark]}}^{(Q,q)}(\xi)
 \left\{ \frac{\vqTTa}{m_Q^2} \right\}^{\!l}
\;.
\end{equation}
Here, $\xi$ denotes the longitudinal momentum fraction carried by the intermediate scalar diquark with respect to the fragmenting heavy quark, corresponding to the variable $z/y$ in Equation~\eqref{XQq_FF_initial-scale_Q_sdq}.
Furthermore, one has
\begin{equation}
\label{XQq_FF_initial-scale_Q-to-D_N_sdq}
{\mathcal N^{(Q\to{\cal D})}_{\rm [diquark]}}
=
\frac{2}{3}
\left[
 \pi\,
 f_{\mathcal D}\,
 C_F\,
 \alpha_s(3\mu_X+m_q)
\right]^2
\;.
\end{equation}
Here, $\mu_X=m_Q+m_{q}$, as defined in Section~\ref{ssec:FFs-Q-comp}, whereas $f_{\mathcal D}$ is the effective non-perturbative normalization parameter associated with the formation of the compact scalar diquark. 
The constituent approximation
\begin{equation}
 \label{mD}
 m_{\mathcal D}\equiv m_{\bar{\mathcal D}}
 =
 m_Q+m_{q}\;,
\end{equation}
is adopted throughout, consistent with the Suzuki prescription. Unless otherwise stated, the remaining conventions, including the definition of $C_F$ and the heavy-quark masses, coincide with those introduced in Section~\ref{ssec:FFs-Q-comp} and Appendix~\ref{app:direct-FF}.

The auxiliary function entering Equation~\eqref{XQq_FF_initial-scale_Q-to-D_sdq} is defined as
\begin{equation}
 \label{XQq_FF_initial-scale_Q-to-D_Xi_sdq}
 \Xi^{(Q,q)}_{\rm [diquark]}(\xi) \,=\,
 \frac{{\mathcal F}_{\rm [diquark]}^{(Q,q)}(\xi)}
 {m_Q^5 \, m_{q}}
 \;,
\end{equation}
where
\begin{equation}
\begin{split}
\label{XQq_FF_initial-scale_Q-to-D_F_sdq}
 {\mathcal F}_{\rm [diquark]}^{(Q,q)}(\xi)
\,&=\,
 \left\{
 (\xi-1)\left(m_{\mathcal D}^2-\xi m_Q^2\right)
 -\xi\left(m_{q}^2+\xi\vqTTa\right)
 \right\}
 \\[0.15cm]
 \,&\times\,
 \left\{
 \xi^2\vqTTa
 +\left[m_{\mathcal D}(\xi-1)-\xi m_{q}\right]^2
 \right\}
\;.
\end{split}
\end{equation}

The normalization adopted in Equation~\eqref{XQq_FF_initial-scale_Q-to-D_Xi_sdq} ensures that all coefficient functions $\rho_{l,\,{\rm [diquark]}}^{(Q,q)}(\xi)$ are dimensionless. 
Their explicit expressions are
\begin{equation}
\begin{split}
\label{Xbc_FF_initial-scale_Q-to-D_rho0_sdq}
 \rho_{0,\,{\rm [diquark]}}^{(Q,q)}(\xi)
 &\,=\,
 \frac{{\cal R}_{Q/q}}{m_Q^4}
 \,
 \bigg \{
 (1-\xi)^2
 m_{\mathcal D}^{4}
 -
 2\xi(1-\xi) \,
 m_{\mathcal D}^{3}
 \left[
 (1-\xi)m_Q-m_{q}
 \right]
\\[0.10cm]
 &\,+\,
 \xi^2 \,
 m_{\mathcal D}^2
 \left[
 3(1-\xi)^2m_Q^2
 +3m_{q}^2
 -8(1-\xi)m_Qm_{q}
 \right]
\\[0.10cm]
 &\,+\,
 2\xi^3 \, 
 m_{\mathcal D}
 m_Q
 m_{q}
 \left[
 (1-\xi)m_Q-m_{q}
 \right]
 +
 \xi^4 \,
 m_Q^2m_{q}^2
 \bigg \}
 \;,
\end{split}
\end{equation}
\begin{equation}
\begin{split}
\label{Xbc_FF_initial-scale_Q-to-D_rho1_sdq}
 \rho_{1,\,{\rm [diquark]}}^{(Q,q)}(\xi)
 &\,=\,
 \frac{{\cal R}_{Q/q}}{m_Q^2}
 \,
 \bigg \{
 m_{\mathcal D}^2
 \left(
 2+3\xi^2-2\xi
 \right)
 -
 2\xi m_{\mathcal D}
 \left[
 m_Q-(1-\xi)m_{q}
 \right]
\\[0.10cm]
 &\,+\,
 \xi^2
 \left(
 m_Q^2+m_{q}^2
 \right)
 \bigg \}
 \;,
\end{split}
\end{equation}
and
\begin{equation}
\label{Xbc_FF_initial-scale_Q-to-D_rho2_sdq}
 \rho_{2,\,{\rm [diquark]}}^{(Q,q)}(\xi)
 =
 {\cal R}_{Q/q}
 \;,
\end{equation}
\\[0.10cm]
where ${\cal R}_{Q/q} \equiv m_Q/m_{q} = \left({\cal R}_{q/Q}\right)^{-1}$\,.

The second ingredient entering Equation~\eqref{XQq_FF_initial-scale_Q_sdq} describes the fragmentation of the intermediate scalar diquark into the physical hidden-heavy tetraquark. Following the scalar-diquark construction of Reference~\cite{MoosaviNejad:2025leh}, the corresponding LO contribution is written as
\begin{equation}
\label{XQq_FF_initial-scale_D-to-X_sdq}
 D_{\mathcal D}^{X}(\zeta)
 =
 \frac{{\mathcal N^{({\mathcal D}\to{X})}_{\rm [diquark]}}
 \,
 \Lambda_{\mathcal D}^{4}\,
 m_{X}^{2}
 \,
 \,\zeta(1-\zeta)^2
 \left[\zeta^2\vqTTa
 +m_{\mathcal D}^2(\zeta+2)^2\right]}
 {\left[\zeta^2\vqTTa
 +(\zeta-2)^2m_{\mathcal D}^2\right]
 \left[\zeta^2\!\left(m_{\mathcal D}^2
 +\vqTTa\right)
 +(1-\zeta)m_{X}^2\right]^2}
 \;,
\end{equation}

where $m_{X}$ denotes the tetraquark mass. 
Throughout the present work, the constituent approximation is adopted for the intermediate diquark and tetraquark masses, while the F-NPWF parameter $\vqTTa$ is consistently treated according to the prescription introduced in Section~\ref{ssec:FFs-Q-comp} and Appendix~\ref{app:direct-FF}.

The corresponding normalization factor reads
\begin{equation}
\label{XQq_FF_initial-scale_D-to-X_N_sdq}
 {\mathcal N^{({\mathcal D}\to{X})}_{\rm [diquark]}}
 =
 \left[
 \frac{\pi}{4\sqrt{2}}\,
 \alpha_s(m_{X})\,
 C_F\,
 m_{\mathcal D}\,
 f^{(X)}_{\rm [diquark]}
 \right]^2
 \;,
\end{equation}
where $f_{\rm [diquark]}^{(X)}$ denotes the effective non-perturbative normalization parameter associated with the tetraquark wave function in the sequential scalar-diquark mechanism, whereas $\Lambda_{\mathcal D}$ is the effective scale entering the scalar-diquark form factor.

The present implementation extends the original scalar-diquark construction of Reference~\cite{MoosaviNejad:2025leh} through an explicit separation of the perturbative and non-perturbative contributions entering Equation~\eqref{XQq_FF_initial-scale_Q_sdq}, together with a revised phenomenological treatment of the corresponding normalization factors and the F-NPWF parameter $\vqTTa$. 
In particular, the same F-NPWF prescription adopted for the direct-fragmentation mechanism is consistently employed throughout the scalar-diquark channel, providing a unified description of intrinsic transverse-momentum effects across the two initial-scale fragmentation modes implemented in the {\tt TQHL2.0} FFs.

The phenomenological determination of the hadronic parameters adopted throughout the two initial-scale fragmentation mechanisms is presented in the following subsection.

\subsection{Hadronic parameters}
\label{app:hadronic-parameters}

The normalization factors introduced in Equations~\eqref{XQq_FF_initial-scale_Q_N_drt}, \eqref{XQq_FF_initial-scale_Q-to-D_N_sdq}, and \eqref{XQq_FF_initial-scale_D-to-X_N_sdq} depend on a small set of phenomenological hadronic parameters encoding the non-perturbative dynamics of the direct-fragmentation and scalar-diquark mechanisms. 
These comprise the effective normalization parameters $f_{\rm [direct]}^{(X)}$, $f_{\mathcal D}$, and $f_{\rm [diquark]}^{(X)}$, together with the scalar-diquark form-factor scale $\Lambda_{\mathcal D}$. 
Their determination is discussed below.

The only external hadronic inputs entering the present construction are the heavy-light meson decay constants  $f_{\mathcal M}$. 
Here, $\mathcal M$ denotes the physical heavy-light meson sharing the same valence-quark content as the scalar diquark $\mathcal D$ entering the corresponding fragmentation channel. 
We therefore employ the representative values
\begin{equation}
\label{eq:f_mesons}
 \left(
 f_B,\,
 f_D,\,
 f_{B_s},\,
 f_{D_s},\,
 f_{B_c}
 \right)
 \,=\,
 \left(
 0.20,\,
 0.21,\,
 0.24,\,
 0.25,\,
 0.50
 \right)
 ~\mathrm{GeV}\;,
\end{equation}
consistent with modern lattice-QCD and QCD sum-rule determinations~\cite{Gelhausen:2013wia,Colquhoun:2015oha,Baker:2013mwa,FlavourLatticeAveragingGroupFLAG:2024oxs}. 
These quantities do not enter the FFs directly, but provide the phenomenological input required to determine the effective scalar-diquark normalization parameter.
The latter is defined through
\begin{equation}
\label{eq:fD_prescription}
f_{\mathcal D}
=
\frac{m_{\mathcal D}\,f_{\mathcal M}}
{2\sqrt2}
\;,
\end{equation}
which phenomenologically relates the heavy-light meson and scalar-diquark normalization scales.
In the numerical implementation, we follow the prescription adopted in Reference~\cite{MoosaviNejad:2025leh}, while the explicit factor $m_{\mathcal D}$ is retained here to make the dimensionality of the normalization factors manifest.

The effective normalization parameter governing the direct-fragmentation mechanism is not introduced as an independent phenomenological input. 
Instead, we adopt
\begin{equation}
\label{eq:fX_direct_prescription}
f_{\rm [direct]}^{(X)}
=
\kappa_Qf_{\mathcal D}\;,
\qquad
\kappa_Q\simeq1
\;,
\end{equation}
thereby relating the normalization of the direct channel to the same hadronic scale controlling scalar-diquark production and reducing the number of independent phenomenological inputs entering the model.

The effective normalization parameter associated with the non-perturbative transition [$\mathcal D\to X$] is denoted by $f_{\rm [diquark]}^{(X)}$. 
For the non-strange hidden-heavy tetraquarks, we directly adopt the available QCD sum-rule determinations~\cite{Agaev:2018vag,Agaev:2018khe}. The corresponding strange-sector normalization is obtained through the phenomenological scaling relation
\begin{equation}
\label{eq:fX_diquark_strange}
 f_{{\rm [diquark]},Qs}^{(X)}
 =
 f_{{\rm [diquark]},Qu}^{(X)}
 \left[
 \frac{f_{{\mathcal M}(Qs)}}
      {f_{{\mathcal M}(Qu)}}
 \right]^2
 \;,
\end{equation}
which effectively incorporates the leading $SU(3)$-flavor breaking effects through the corresponding heavy-light meson decay constants.

The remaining hadronic parameter is the effective scalar-diquark form-factor scale $\Lambda_{\mathcal D}$, which controls finite-size effects in the sequential fragmentation mechanism. 
In the notation of Reference~\cite{MoosaviNejad:2025leh}, this parameter corresponds to the quantity $Q_S$. 
Since no dedicated determination is presently available for the hidden-heavy systems considered here, we adopt the benchmark value
\begin{equation}
\label{eq:LambdaD_prescription}
\Lambda_{\mathcal D} \equiv \Lambda_{\mathcal D}^{\rm ref} =15~{\rm GeV}
\;.
\end{equation}
Given the presently limited phenomenological information on $\Lambda_{\mathcal D}$, this value should be regarded as a reference choice rather than as a data-constrained determination.
To assess the associated normalization dependence, we consider the representative variation
\begin{equation}
\label{eq:LambdaD_variation}
10~{\rm GeV}
\leq
\Lambda_{\mathcal D}
\leq
20~{\rm GeV}\;.
\end{equation}
The dependence of the scalar-diquark contribution on this parameter is particularly transparent.
From Equation~\eqref{XQq_FF_initial-scale_D-to-X_sdq}, the $[{\cal D}\to X]$ fragmentation component is proportional to $\Lambda_{\mathcal D}^{4}$.
Since the effective heavy-quark-to-tetraquark FF is obtained through the convolution $D_Q^{\mathcal D}\otimes D_{\mathcal D}^{X}$, and $\Lambda_{\mathcal D}$ does not enter the first $[Q\to{\cal D}]$ fragmentation step, the complete scalar-diquark initial condition obeys the simple rescaling relation
\begin{equation}
\label{eq:LambdaD_rescaling_FF}
D_{Q,\,[{\rm diquark}]}^{X}
(z,\mu_{F,0};\Lambda_{\mathcal D})
=
\left(
\frac{\Lambda_{\mathcal D}}
     {\Lambda_{\mathcal D}^{\rm ref}}
\right)^4
D_{Q,\,[{\rm diquark}]}^{X}
(z,\mu_{F,0};\Lambda_{\mathcal D}^{\rm ref})
\;.
\end{equation}
Thus, variations of $\Lambda_{\mathcal D}$ affect the overall normalization of the scalar-diquark FF while leaving its characteristic $z$ dependence unchanged.
Moreover, owing to the linearity of DGLAP evolution, the same multiplicative rescaling is inherited by all partonic FF components radiatively generated from this initial condition at higher factorization scales.

For the interval in Equation~\eqref{eq:LambdaD_variation}, the normalization factor relative to the reference choice is
\begin{equation}
\label{eq:LambdaD_rescaling_range}
K_{\Lambda_{\mathcal D}}
\equiv
\left(
\frac{\Lambda_{\mathcal D}}
     {15~{\rm GeV}}
\right)^4
\in
\left[
\left(\frac{10}{15}\right)^4,
\left(\frac{20}{15}\right)^4
\right]
\simeq
[0.20,\,3.16]
\;.
\end{equation}
The same rescaling applies to the scalar-diquark contribution to the hadronic cross section, since the latter depends linearly on the tetraquark FF.
Consequently, the direct-to-diquark ratio introduced in Section~\ref{ssec:I-comp} obeys
\begin{equation}
\label{eq:LambdaD_rescaling_ratio}
R_{\rm direct/diquark}(\Lambda_{\mathcal D})
=
\left(
\frac{\Lambda_{\mathcal D}^{\rm ref}}
     {\Lambda_{\mathcal D}}
\right)^4
R_{\rm direct/diquark}(\Lambda_{\mathcal D}^{\rm ref})
\;.
\end{equation}
This relation makes explicit that $\Lambda_{\mathcal D}$ controls the relative normalization of the two formation scenarios without modifying their characteristic longitudinal-momentum profiles.
For the hidden-charm states, where the direct contribution exceeds the scalar-diquark one by a large margin at the reference point, the variation in Equation~\eqref{eq:LambdaD_variation} substantially changes their quantitative separation while preserving the direct-dominated hierarchy over the kinematic range considered here.
For the hidden-bottom $X_b(s)$ state, where the two mechanisms are substantially more competitive, the relative hierarchy is much more sensitive to $\Lambda_{\mathcal D}$ and can be inverted within the representative interval considered above.
This sensitivity emphasizes that the direct-to-diquark ratios should not be interpreted as model-independent discriminants of the microscopic formation mechanism, but rather as observables that quantify how alternative model-driven fragmentation inputs propagate to collider predictions.

\section{Replica construction of the {\tt TQHL2.0} functions}
\label{app:replica_structure}

The {\tt TQHL2.0} ensemble is organized into two complementary sectors corresponding to the direct and diquark fragmentation modes.
Replicas $0$--$8$ are associated with the direct configuration, while replicas $9$--$17$ describe the diquark-driven mechanism.

Within each sector, the replica construction combines perturbative and non-perturbative sources of uncertainty.
Perturbative effects are encoded through variations of the characteristic energy scale entering the fragmentation process (F-MHOUs), implemented via the rescaling factor $\kappa_\mu$.
For each perturbative setup, an additional variation is performed on the parameter $\vqTTa$, which controls the transverse-momentum distribution entering the non-perturbative wave-function profile (F-NPWF).
The values
\begin{equation}
\label{eq:vqTTa_variation}
 \vqTTa = 3.5,\;4.0,\;4.5~{\rm GeV}^2
\end{equation}
are employed to estimate the corresponding non-perturbative uncertainty.

Each replica therefore corresponds to a unique combination of perturbative and non-perturbative inputs.
The reference configuration is defined by the central-scale choice $\kappa_\mu = 1$ together with $\vqTTa = 4.0~{\rm GeV}^2$.
A complete mapping between replica identifiers and parameter settings is provided in Table~\ref{tab:TQHL20_replicas}.

\begin{table}[t]
\centering
\begin{tabular}{|c|c|r|r|}
\toprule
Replica ID & Mode & $\kappa_{\mu}$ & $\vqTTa$ [GeV$^2$] \\
\midrule
0  & direct  & 1   & 4.0 \\
1  & direct  & 1   & 3.5 \\
2  & direct  & 1   & 4.5 \\
3  & direct  & 0.5 & 4.0 \\
4  & direct  & 0.5 & 3.5 \\
5  & direct  & 0.5 & 4.5 \\
6  & direct  & 2   & 4.0 \\
7  & direct  & 2   & 3.5 \\
8  & direct  & 2   & 4.5 \\
9  & diquark & 1   & 4.0 \\
10 & diquark & 1   & 3.5 \\
11 & diquark & 1   & 4.5 \\
12 & diquark & 0.5 & 4.0 \\
13 & diquark & 0.5 & 3.5 \\
14 & diquark & 0.5 & 4.5 \\
15 & diquark & 2   & 4.0 \\
16 & diquark & 2   & 3.5 \\
17 & diquark & 2   & 4.5 \\
\bottomrule
\end{tabular}
\caption{Organization of the {\tt TQHL2.0} replica ensemble.
The parameter $\kappa_\mu$ controls perturbative scale variations (F-MHOUs), while $\vqTTa$ governs the non-perturbative wave-function profile (F-NPWF).}
\label{tab:TQHL20_replicas}
\end{table}

\end{appendices}

\medskip

%

\printbibliography

\end{document}